\documentclass[%
 reprint,
preprintnumbers,
nofootinbib,
 amsmath,amssymb,
 aps,
]{revtex4-2}

\usepackage{feynmp}
\usepackage{graphicx}
\usepackage{dcolumn}
\usepackage{bm}
\usepackage[compat=1.1.0]{tikz-feynman}
\usepackage{feynmp-auto}
\usepackage{cancel}
\usepackage{fontawesome5}
\usepackage[hidelinks]{hyperref}

\usepackage[acronym]{glossaries}
\glsdisablehyper
\makeglossaries

\NewDocumentCommand{\package}{m o}{%
  \IfNoValueTF{#2}{}{\href{#2}{\faCode}}~%
  \texttt{#1}\;%
}
\newcommand{\DPhase}{\package{DPhase}[https://github.com/charlottemyers/DPhase]}

\newcommand{\slashed}[1]{\bcancel{#1}}

\begin{document}

\title{Phase-space relic density for a secluded dark sector with no large mass hierarchy}

\author{Charlotte Myers}
\email{c\_myers@mit.edu}
\author{Tracy R.~Slatyer}%
 \email{tslatyer@mit.edu}
\affiliation{%
 Center for Theoretical Physics -- a Leinweber Institute, Massachusetts Institute of Technology,  Cambridge, Massachusetts 02139, U.S.A
}%

\date{\today}

\begin{abstract}
Scenarios where the dark matter (DM) couples to the Standard Model through a lighter vector mediator have garnered considerable theoretical and experimental interest, but wide regions of the parameter space remain unconstrained, especially where the DM and mediator masses are both heavier than $\sim10$ GeV. One important question is which regions in parameter space can accommodate the observed relic density; this question has not yet been studied in detail numerically for the case where the dark photon is only moderately lighter than the DM. In this work we close this gap for the case of a minimal model consisting of a Dirac fermion DM candidate $\chi$ coupled to a massive dark photon $Z_D$ through a dark $U(1)$, with kinetic mixing $\epsilon$ providing the sole connection to the Standard Model, and $0.1 \leq m_{Z_D}/m_\chi  < 1$. 
We compute the relic abundance
with \DPhase, our publicly available solver for the  full phase-space Boltzmann equations, evolving the phase-space distributions for both the DM and the mediator with no assumption that either remains thermally distributed. For $m_\chi = 10$--$100$~GeV, we map the couplings that reproduce the observed abundance and show that several production mechanisms operate along the relic contour, spanning direct freeze-in to secluded freeze-out. We find that the momentum distributions moderately depart from thermal across parts of this parameter space, and that treatments evolving only the number density and a shared dark sector temperature can underestimate the abundance by up to $30\%$ in the transitional regime between freeze-in and freeze-out. We assess the cosmologically viable parameter space against constraints from direct detection, the CMB, and BBN. While current terrestrial experiments have little sensitivity to the freeze-in regime, cosmological constraints exclude portions of both the freeze-in and freeze-out branches, with the latter most strongly constrained at low DM masses.

\end{abstract}

\preprint{MIT-CTP/6142}

\maketitle

\section{\label{sec:intro} Introduction}

A wide body of astrophysical and cosmological evidence points to the existence of dark matter as a dominant component of the matter content of the universe (see e.g.~reviews in \cite{ Bertone_2005, cirelli2025darkmatter}). While the gravitational signatures of dark matter are well-established (e.g.~\cite{1970ApJ...159..379R, Planck:2018vyg}), its particle nature remains unknown. Among the strongest observational constraints on dark matter's microscopic properties is the relic abundance, measured by the Planck satellite to be $\Omega_\mathrm{DM} h^2 = 0.120 \pm 0.001$~\cite{Planck:2018vyg}. Any viable candidate must be produced in the early universe in precisely the amount consistent with this value, making the relic density calculation a central quantitative bridge between particle models and cosmological data.

Among the proposed extensions of the Standard Model (SM) that provide dark matter candidates, models featuring a dark photon -- a dark $U(1)$ gauge boson that kinetically mixes with the SM hypercharge with a small mixing parameter $\epsilon$ -- have attracted sustained interest (as reviewed in e.g.~\cite{Fabbrichesi_2021, Caputo:2026pdw}). The dark photon may itself serve as the dark matter, or it may provide a ``portal'' interaction between the dark matter and the SM, with the dark matter charged under the dark $U(1)$ with gauge coupling $g_D$; in this work we focus on the latter scenario. Such dark photon mediator models offer a minimal and predictive framework, with phenomenology controlled by a small number of parameters. An experimental program spanning collider searches, beam dump experiments, and direct detection experiments is actively targeting this scenario across a wide range of dark photon masses and couplings \cite{Battaglieri:2017aum, cirelli2025darkmatter, Fabbrichesi_2021, Graham_2021, Caputo:2026pdw, Krnjaic:2022ozp, Gori:2022vri, Boveia:2022syt}. 

Much of the previous work on scenarios with dark photon mediators has focused on the case where the dark photon mass $m_{Z_D}$ is larger than twice the dark matter mass $m_\chi$. In this regime, dark matter annihilation to on-shell mediators is kinematically forbidden, while the dark photon can decay invisibly to $\chi \bar{\chi}$. These decays can be probed via accelerator missing-energy searches  \cite{Graham_2021}. A commonly used community benchmark takes $m_{Z_D} = 3 m_\chi$  \cite{Alexander:2016aln, Battaglieri:2017aum, Krnjaic:2022ozp,Gori:2022vri}.

In the further limit $m_{Z_D} \gg m_\chi$, the dark photon need not be retained as a propagating degree of freedom at all. %
The momentum transfer in  annihilation (scattering) is set by the DM mass (momentum), $|q^2| \leq m_\chi^2 \ll m_{Z_D}^2$, so the mediator propagator reduces to $-1/m_{Z_D}^2$ and $Z_D$ exchange collapses to a contact interaction between the dark and visible currents, with strength  $G_{\rm eff} \sim g_D\, \epsilon e / m_{Z_D}^2$. %
The mediator mass and couplings then enter only through this combination, and the phenomenology reduces to that of an effective four-fermion operator \cite{Goodman:2010ku, Busoni:2013lha}. This effective coupling controls both the relic density and the direct-detection signal, and can be constrained by accelerator missing-energy searches when the contact approximation applies \cite{Goodman:2010ku, Busoni:2013lha}.

When $m_{\chi} < m_{Z_D} < 2 m_\chi$, the dark photon cannot decay to a pair of dark matter particles, and dark matter annihilation to dark photons remains kinematically forbidden. The relic density calculation in this case has been studied in some detail \cite{Fitzpatrick_2022,Fitzpatrick:2021cij}, including in the case where small couplings to the SM prevent equilibration between the dark and SM sectors.

In the case where instead $m_{Z_D} < m_\chi$, dark matter annihilation to dark photons (which subsequently decay to the SM through their kinetic mixing) can generically dominate over direct annihilation to SM particles if the mixing $\epsilon$ is sufficiently small. Recent studies of the relic density calculation for this ``secluded'' scenario have focused on regions of parameter space in which the dark photon is much lighter than the dark matter ($m_{Z_D} \leq m_\chi/10$) \cite{alenezi2026discoveryprospectsminimaldark}. In this regime, the dark photon remains relativistic throughout freeze-out and can be treated as a thermal bath characterized by a single dark-sector temperature. This greatly simplifies the relic density calculation: the dark photon distribution is fully determined by that temperature, and the relic abundance can be obtained from an integrated Boltzmann equation plus an energy-transfer equation between the two sectors \cite{Chu_2012, Feng_2008, alenezi2026discoveryprospectsminimaldark}.

In this work we consider the part of the secluded parameter space where this simplification does {\it not} apply, $m_\chi/10 \le m_{Z_D} < m_\chi$. In this regime, the transition from relativistic to non-relativistic behavior happens at a similar time for both dark-sector species, and must be taken into account in the relic density calculation. A further complication is that direct dark photon production from the SM bath cannot be neglected. For $m_{Z_D} \leq m_\chi/10$, in-medium corrections suppress dark photon production from the SM bath strongly enough that the channel is often dropped from the calculation \cite{alenezi2026discoveryprospectsminimaldark}. In our range, the in-medium suppression occurs only temporarily at high temperatures (and is generically paired with a resonant enhancement to production), so we must track both species separately and model their direct production from the bath explicitly.

The absolute mass scale, independent of the mass ratio, also informs our choice
of parameter space. Sub-GeV dark sectors  ($m_\chi,\, m_{Z_D} \lesssim 1$ GeV) have been studied extensively as targets for light dark matter direct detection and for accelerator experiments, and are correspondingly well-constrained: beam dumps and fixed-target experiments have excluded wide ranges of that parameter space \cite{Graham_2021, batell2022exploringdarksectorportals}. We instead focus on heavier dark sectors  $1\ \mathrm{GeV} < m_{Z_D} < 100$ GeV, where production rates at fixed-target facilities fall off steeply and substantial open parameter space remains.

This mass range is also of phenomenological interest. If the galactic center excess (GCE) observed by Fermi-LAT is interpreted as dark matter annihilation  (an interpretation which remains debated), the preferred dark matter mass falls in the tens of GeV (with direct annihilation to $b\bar{b}$ fits favoring $m_\chi \sim 30\text{--}60$ GeV) with a cross section close to the thermal value (e.g.~\cite{GCE_ref_2016,Calore:2014xka, DiMauro:2026fnp}). Secluded models modify this picture: because the annihilation proceeds through a cascade, the resulting photon spectrum is broadened relative to direct annihilation, shifting the preferred DM mass upwards. Elor et al.~find that hierarchical cascades favor $m_\chi \sim 20\text{--}150$ GeV across a range of final states \cite{Elor_2015_GCE}. The specific dark photon model we consider has been studied for the GCE and has been found to be capable of producing a consistent spectrum for $m_\chi \sim 10-100$ GeV \cite{Martin:2014sxa,
Berlin:2014pya, Hooper:2019xss, Hu:2025thq}. Our mass range therefore sits squarely within the window where a secluded dark photon could account for the excess while reproducing the observed relic abundance. Evading limits on the dark photon mediator in this scenario typically requires a mediator that is not too light relative to the dark matter (e.g.~\cite{Hu:2025thq}).

Earlier studies of the relic density for similar dark sectors have often made the assumption that the dark matter, dark photons, and Standard Model all remain in thermal equilibrium up to the point of freeze-out (e.g.~\cite{Evans:2017kti, Hu:2025thq, DiMauro:2025jsb}), albeit checking the validity of this assumption and using this as a boundary on the parameter space of interest. Other papers have taken the more sophisticated but still potentially incomplete approach of assuming the dark sector (dark matter + dark photons) evolves with a thermal phase-space distribution and a common temperature which can differ from the temperature of the SM bath (e.g.~\cite{Fitzpatrick_2022, Hooper:2026qrl, Clery:2026fhj,alenezi2026discoveryprospectsminimaldark}). Other analyses have worked out the full evolution of the dark photon bath, in particular for the freeze-in regime where the sectors never attain thermal equilibrium, but with a focus on lighter dark photon masses in the sub-GeV range (e.g.~\cite{Xu:2025wlq, Caputo:2025avc, Dvorkin:2019zdi}).

Generally, the approach of evolving only the number density and a shared temperature holds when the assumption of local thermal equilibrium is valid \cite{Binder2017}. However, several recent studies have demonstrated that this assumption fails in a variety of dark sector models, leading to errors in the predicted relic abundance that can reach nearly an order of magnitude \cite{Du_2022, Binder2017, Ala-Mattinen:2022nuj, PhysRevD.109.035006}. The remedy to these errors is to track the full phase-space distribution of both species, which has now been implemented for a range of dark matter models \cite{Binder_2021, Du_2022,Ala-Mattinen:2022nuj,Chatterjee:2025vdz, Beauchesne:2024zsq, Yoon:2026rce, Chatterjee:2026mkh}. 

Motivated by these findings, we adopt a full phase-space treatment of the dark photon portal model: we evolve the
momentum distributions $f_\chi(p)$ and $f_{Z_D}(p)$ on a discretized grid, imposing no assumptions on their functional form. This allows us to capture non-equilibrium dynamics and spectral distortions--- effects that are inaccessible in the standard formalism. The similarity of the dark matter and dark photon masses means that kinematically suppressed channels, which are sensitive to the tails of the phase-space distribution, can be important, further motivating this momentum-resolved calculation. This approach allows us to  fully map out the transition from freeze-in to freeze-out for our parameter space, which has previously been outlined analytically in the literature \cite{Hambye_2019} but not calculated in detail to our knowledge.

The remainder of this paper is organized as follows. In Sec.~\ref{sec:model}, we introduce the model and the relevant couplings, and then outline the processes that govern the dark sector evolution. We also introduce a simplified version of the in-medium corrections to the couplings, which we later detail in App.~\ref{app:in-medium}. In Sec.~\ref{sec:strat}, we review the levels of approximation available for solving the Boltzmann equation, motivate the full phase-space treatment, and detail its numerical implementation. In Sec.~\ref{sec:solutions}, we present our numerical results, mapping the couplings that reproduce the observed relic abundance across the ($\alpha_D$, $\epsilon$) plane and identifying the production mechanisms that dominate each region. We then compare our results to those obtained from the integrated treatment and quantify by how much the two approaches diverge. In Sec.~\ref{sec:experiment}, we situate the cosmologically viable parameter space within the current experimental landscape. We conclude in Sec.~\ref{sec:conclusion}. Details of the cross sections and couplings are provided in the appendices. The code, \DPhase, is publicly available on GitHub.

\section{\label{sec:model} Model}

We consider a minimal extension of the Standard Model consisting of a Dirac fermion $\chi$ charged under an additional $U(1)_D$ gauge symmetry with gauge boson $\hat{V}_\mu$, in analogy to the SM hypercharge gauge boson $\hat{B}_\mu$. The relevant terms in the Lagrangian before electroweak symmetry
breaking (EWSB) are \cite{alenezi2026discoveryprospectsminimaldark}
\begin{equation}
\begin{split}
\mathcal{L} \supset\;
  &-\frac{1}{4}\hat{B}_{\mu\nu}\hat{B}^{\mu\nu}
   -\frac{1}{4}\hat{V}_{\mu\nu}\hat{V}^{\mu\nu}
   +\frac{\epsilon}{2}\hat{B}_{\mu\nu}\hat{V}^{\mu\nu}\\
  &+\frac{1}{2}m_{V}^{2}\,\hat{V}_\mu\hat{V}^{\mu}
   +\bar{\chi}\left(i\slashed{D}_D-m_\chi\right)\chi ,
\end{split}
\label{eq:lagrangian}
\end{equation}
where $\epsilon$ is the kinetic mixing parameter and $D_{D,\mu}=\partial_\mu-i\hat{g}_D Q_D\hat{V}_\mu$ is the dark covariant derivative. Hatted fields denote gauge eigenstates with non-canonical kinetic terms. We take $Q_D=1$ for $\chi$; SM fermions are neutral under $U(1)_D$. We treat $\epsilon$ as a free parameter; depending on the UV completion of this effective Lagrangian, the kinetic mixing can take a wide range of values \cite{Gherghetta:2019coi}. Very small values for $\epsilon$ may require that the mixing is generated at high loop order, and there is a proposed lower bound from purely gravitational interactions which may be as large as $\epsilon \sim 10^{-13}$ \cite{Gherghetta:2019coi}; we will find that our preferred values of $\epsilon$ are always above this limit. Similarly, we treat the dark gauge coupling $\hat{g}_D$ as a free parameter to be constrained experimentally, although we note that very tiny values of $\hat{g}_D$ could potentially have other theoretical implications under the Weak Gravity Conjecture (e.g.~\cite{Arkani-Hamed:2006emk,Reece:2018zvv,Benakli:2020vng}). %

After canonical normalization (see Sec.~\ref{sec:model:kinetic}), the dark gauge coupling becomes $g_D \equiv \hat{g}_D/\sqrt{1 - \epsilon^2}$. We quote results in terms of $\alpha_D \equiv g_D^2/4\pi$ throughout. We note that our $\epsilon$ is hypercharge-normalized; much of the dark-photon literature instead employs the photon-normalized parameter $\epsilon_\gamma \equiv c_W\epsilon$, where $c_W\equiv\cos\theta_W$ and $s_W \equiv \sin\theta_W$ with $\theta_W$ the weak mixing angle. Then the  kinetic-mixing operator is written as $\epsilon_\gamma\hat{B}_{\mu\nu}\hat{V}^{\mu\nu}/(2c_W)$ \cite{Curtin_2015, Battaglieri:2017aum}, such that in the limit where  $m_V\ll m_Z$, the coupling of the dark photon to the EM current is $\epsilon_\gamma e=\epsilon c_W e$.

We remain agnostic about the mass generation mechanism for the dark sector: the dark photon could acquire its mass either through a St\"uckelberg mechanism \cite{Ruegg:2003ps} or via spontaneous symmetry breaking with a dark Higgs $h_D$ \cite{Curtin_2015}. In the latter case, we assume that $m_{h_D}$ is large enough that its abundance is suppressed throughout the evolution, so that channels such as $\chi\bar\chi \to h_D h_D$ are inaccessible and the dark sector is described by $\chi$ and $Z_D$ alone \cite{Caputo:2025avc}.

After EWSB, the neutral gauge sector contains three fields -- the photon $A_\mu$, the $Z$ boson $Z_\mu$, and the dark photon $Z_{D\mu}$ -- which mix through both kinetic and mass terms. Diagonalization proceeds in two steps: kinetic and mass diagonalization (see e.g. Ref.~\cite{alenezi2026discoveryprospectsminimaldark} for a more detailed treatment).

\subsection{Kinetic diagonalization \label{sec:model:kinetic}}

The kinetic mixing in Eq.~\eqref{eq:lagrangian} cannot be removed by a rotation, and we instead perform the non-orthogonal field redefinition to obtain the physical gauge bosons $X$ and $B$:

\begin{equation}
\begin{pmatrix} X \\ B \end{pmatrix}
=
\begin{pmatrix}
\sqrt{1-\epsilon^{2}} & 0 \\
-\epsilon & 1
\end{pmatrix}
\begin{pmatrix} \hat{V} \\ \hat{B} \end{pmatrix},
\label{eq:kinetic_diag}
\end{equation}
after which the kinetic terms are diagonalized. Inverting Eq.~\eqref{eq:kinetic_diag} gives:  
\begin{equation}
\hat{V}_\mu = \sqrt{1+\eta^{2}}\,X_\mu ,
\qquad
\hat{B}_\mu = B_\mu + \eta X_\mu ,
\label{eq:inverse}
\end{equation}
where $\eta = \epsilon / \sqrt{1 - \epsilon^2}$. The second relation drives all subsequent mixing: any field coupling to hypercharge acquires a coupling to $X_\mu$ with strength $\eta$.

\subsection{Mass diagonalization}

 After the field redefinition of Eq.~\eqref{eq:inverse}, the explicit dark mass term becomes: 
\begin{equation}
\mathcal{L}_{\rm m,D}
= \frac{1}{2}m_{V}^{2}\left(1 + \eta^{2}\right)X_\mu X^{\mu}
\simeq \frac{1}{2}m_{Z_0}^{2}\,\delta^{2}\,X_\mu X^{\mu},
\end{equation}
where $\delta \equiv m_V/m_{Z_0}$, and $m_{Z_0}$ is the $Z$-boson mass in the absence of mixing with the hidden sector. The $\eta^2$ correction has been dropped: it renormalizes $\delta^2$ by a relative $\mathcal{O}(\epsilon^{2}) \lesssim 10^{-8}$ across our parameter space, far below any other approximation in this work. 

EWSB contributes through the Higgs kinetic term.
Writing its neutral component in terms of $\hat{B}_\mu$ and substituting
Eq.~\eqref{eq:inverse},

\begin{equation}
\mathcal{L}_{m,\text{EW}} = \frac{m_{Z_0}^2}{2} \left( Z_{0\mu} - \eta s_W X_\mu \right)^2,
\end{equation}

where $Z_{0\mu}\equiv c_W W^{3}_\mu-s_W B_\mu$ is the SM $Z$ boson before mixing and $m_{Z_0}$ its mass. Combining the two sources: 
\begin{equation}
\mathcal{L}_{\rm m}
\supset
\frac{m_{Z_0}^{2}}{2}
\begin{pmatrix} Z_0^{\mu} & X^{\mu}\end{pmatrix}
\begin{pmatrix}
1 & -\eta s_W \\[2pt]
-\eta s_W & \delta^{2}+\eta^{2}s_W^{2}
\end{pmatrix}
\begin{pmatrix} Z_{0\mu} \\[2pt] X_{\mu}\end{pmatrix}.
\label{eq:massmatrix}
\end{equation}
The photon $A_\mu = s_W W^{3}_\mu + c_W B_\mu$ does not appear in either contribution and remains massless, as required by unbroken electromagnetism; the $W^{\pm}$ are likewise spectators since they do not mix with the neutral sector. 

Having canonically normalized the kinetic terms, Eq.~\eqref{eq:massmatrix}  is diagonalized by a single rotation through an angle $\alpha$,

\begin{equation}
\tan 2\alpha
= \frac{2\,\eta\,s_W}{1 -\delta^{2}-\eta^{2}s_W^{2}} .
\label{eq:mixing_angle}
\end{equation}

The resulting eigenvalues are 
\begin{equation}
\begin{aligned}
m^{2}_{Z,Z_D}
= \frac{m_{Z_0}^{2}}{2}
\Bigg[
&1+\delta^{2}+\eta^{2}s_W^{2} \\
&\pm \sqrt{
\left(1+\eta^{2}s_W^{2}-\delta^{2}\right)^{2}
+4\eta^{2}s_W^{2}\delta^{2}}
\Bigg],
\end{aligned}
\end{equation}
where for $m_V < m_{Z_0}$ the upper (lower) sign corresponds to  $Z$ ($Z_D$). The mass eigenstates are
\begin{align}
A_\mu    &= s_W W^{3}_\mu + c_W B_\mu, \nonumber\\
Z_\mu    &= \cos\alpha\left[c_W W^{3}_\mu - s_W B_\mu\right] - \sin\alpha\,X_\mu, \label{eq:mass_eigenstates} \\
Z_{D\mu} &= \sin\alpha\left[c_W W^{3}_\mu - s_W B_\mu\right] + \cos\alpha\,X_\mu. \nonumber
\end{align}

The mixing angle $\alpha$ controls the strength of $Z_D$--$Z$ mixing. It is small when $m_{Z_D} \ll m_Z$ (where $\alpha \approx \epsilon s_W$) but becomes large as $m_{Z_D}$ approaches $m_Z$. Since we consider dark photon masses up to $90$~GeV, we retain the full mixing.

\subsection{Chiral couplings \label{sec:model:vector_couplings}}

Expressing the covariant derivative in the mass basis and using $Q_Y=Q-T^{3}$, we obtain the couplings: 
\begin{equation}
\begin{aligned}
g_{Af}       &= \; e\,Q, \\
g_{Z f}       &= \; \frac{g}{c_W}\left[\cos\alpha\left(T^{3}-Qs_W^{2}\right)
     -\eta\,s_W\sin\alpha Q_Y\right], \\
g_{Z_D f}    &= \; \frac{g}{c_W}\left[\sin\alpha\left(T^{3}-Qs_W^{2}\right) +\eta\,s_W\cos\alpha Q_Y \right], \\
g_{Z \chi} &= \; -g_D\sin\alpha, \\
g_{Z_D \chi} &= \; g_D\cos\alpha .
\end{aligned}
\label{eq:vector_couplings}
\end{equation}

The electromagnetic coupling is unmodified, since $A_\mu$ does not participate in the mixing. 
Note that $\alpha \to \eta s_W$ as $\eta,\delta \to 0$. In this limit (corresponding to a massless dark photon), the $Z_D$ coupling to SM fermions reduces to $\eta\,e\,c_W\,Q$, recovering the familiar dark photon coupling to the EM current.

The couplings derived above are the vacuum quantities. In the early universe, the photon propagates in a thermal plasma and acquires a self-energy $\pi_{T,L}$ (where $T$, $L$ label transverse and longitudinal modes respectively). Since $A_\mu$ and $Z_D$ couple to the same EM current, this modifies the effective mixing governing the production and decay of on-shell dark photons. The size of the correction is set by $\mathrm{Re}\,\pi/m_{Z_D}^2$: production is resonantly enhanced at the level crossing $\mathrm{Re}\,\pi_T = m_{Z_D}^2$ near $T_{\rm res} \simeq 3\ m_{Z_D}$, and suppressed at temperatures above $T_{\rm res}$ 
\cite{Redondo:2008ec, Caputo:2025avc}. We adopt a simplified version of these corrections, with the implementation and range of validity detailed in App.~\ref{app:in-medium_setup}. Unless otherwise noted, all results in this paper are computed in vacuum. We discuss the qualitative effect of including the in-medium corrections on our results in App.~\ref{app:in-medium:results}. We caution that we expect the approximations involved in this treatment to break down for dark photon masses approaching the $Z$ mass, but in this regime, treating the resonance behavior properly would also require modeling the electroweak transition, which we leave to future work.

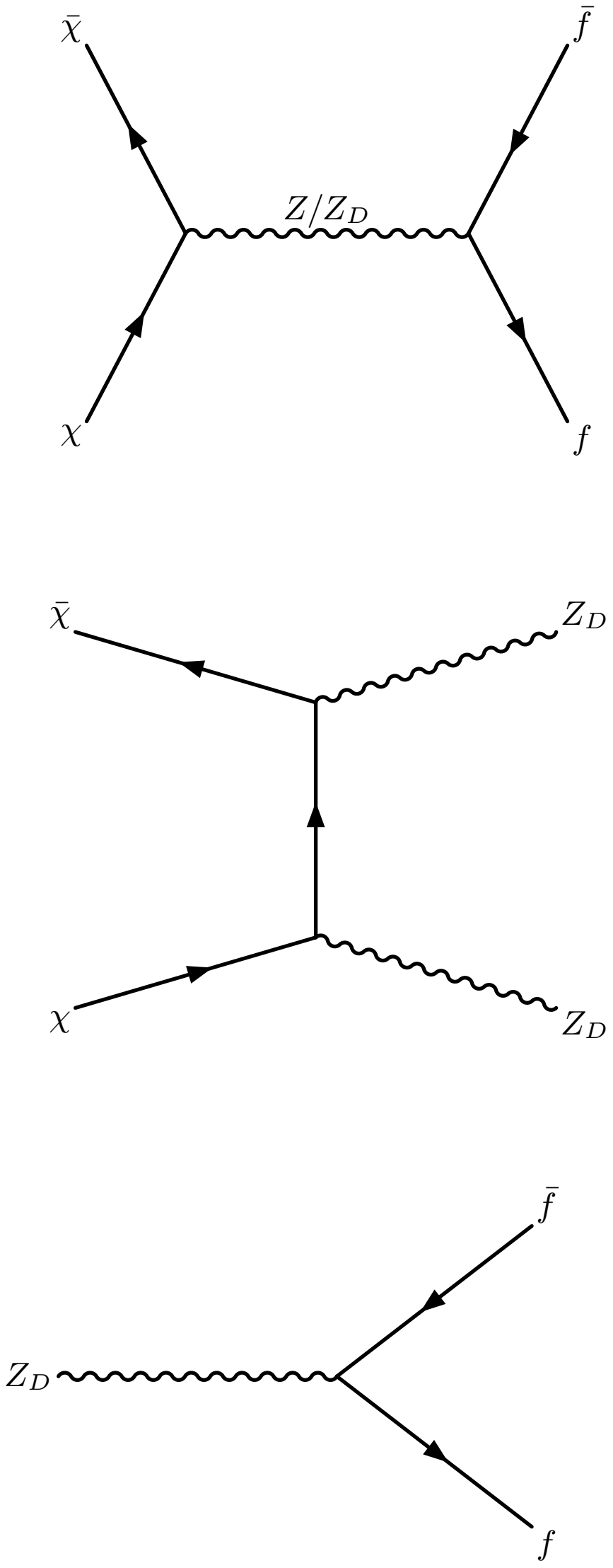
\begin{figure}
\centering
\begin{fmffile}{dark_sector_processes}

\fmfset{thick}{0.5pt}      
\fmfset{arrow_len}{2.5mm}  
\fmfset{arrow_ang}{20}     
\fmfset{wiggly_len}{2.5mm} 

\fmfframe(15,8)(15,8){%
\begin{fmfgraph*}(160,100)
  \fmfleft{i1,i2}
  \fmfright{o1,o2}
  \fmflabel{\(\chi\)}{i1}
  \fmflabel{\(\bar{\chi}\)}{i2}
  \fmflabel{\(f\)}{o1}
  \fmflabel{\(\bar{f}\)}{o2}
  \fmf{fermion}{i1,v1}
  \fmf{fermion}{v1,i2}
  \fmf{photon,label=\(Z/Z_D\),label.side=left,tension=0.7}{v1,v2}
  \fmf{fermion}{v2,o1}
  \fmf{fermion}{o2,v2}
\end{fmfgraph*}}

\vspace{4em}

\fmfframe(12,10)(18,10){%
\begin{fmfgraph*}(160,100)
  \fmfleft{i1,i2}
  \fmfright{o1,o2}
  \fmflabel{\(\chi\)}{i1}
  \fmflabel{\(\bar{\chi}\)}{i2}
  \fmflabel{\(Z_D\)}{o1}
  \fmflabel{\(Z_D\)}{o2}
  \fmf{fermion}{i1,v1}
  \fmf{fermion}{v2,i2}
  \fmf{fermion,tension=0.6}{v1,v2}
  \fmf{photon}{v1,o1}
  \fmf{photon}{v2,o2}
\end{fmfgraph*}}

\vspace{4em}

\fmfframe(12,10)(15,10){%
\begin{fmfgraph*}(140,80)
  \fmfleft{i1}
  \fmfright{o1,o2}
  \fmflabel{\(Z_D\)}{i1}
  \fmflabel{\(f\)}{o1}
  \fmflabel{\(\bar f\)}{o2}
  \fmf{photon,tension=1.4}{i1,v1}
  \fmf{fermion}{v1,o1}
  \fmf{fermion}{o2,v1}
\end{fmfgraph*}}

\end{fmffile}
\caption{\textbf{Feynman diagrams} of the relevant number-changing processes: DM annihilation to fermions ($\chi\bar{\chi} \rightarrow f\bar{f}$, top), dark sector annihilation ($\chi\bar{\chi} \rightarrow Z_D Z_D$, center), and dark photon decay ($Z_D \rightarrow f\bar{f}$, bottom). $\chi\bar{\chi} \rightarrow W^+W^-$ and the number-conserving scattering processes are not depicted.}
\label{fig:feynman}
\end{figure}

\begin{figure}
    \centering
    \includegraphics[width=1.05\linewidth]{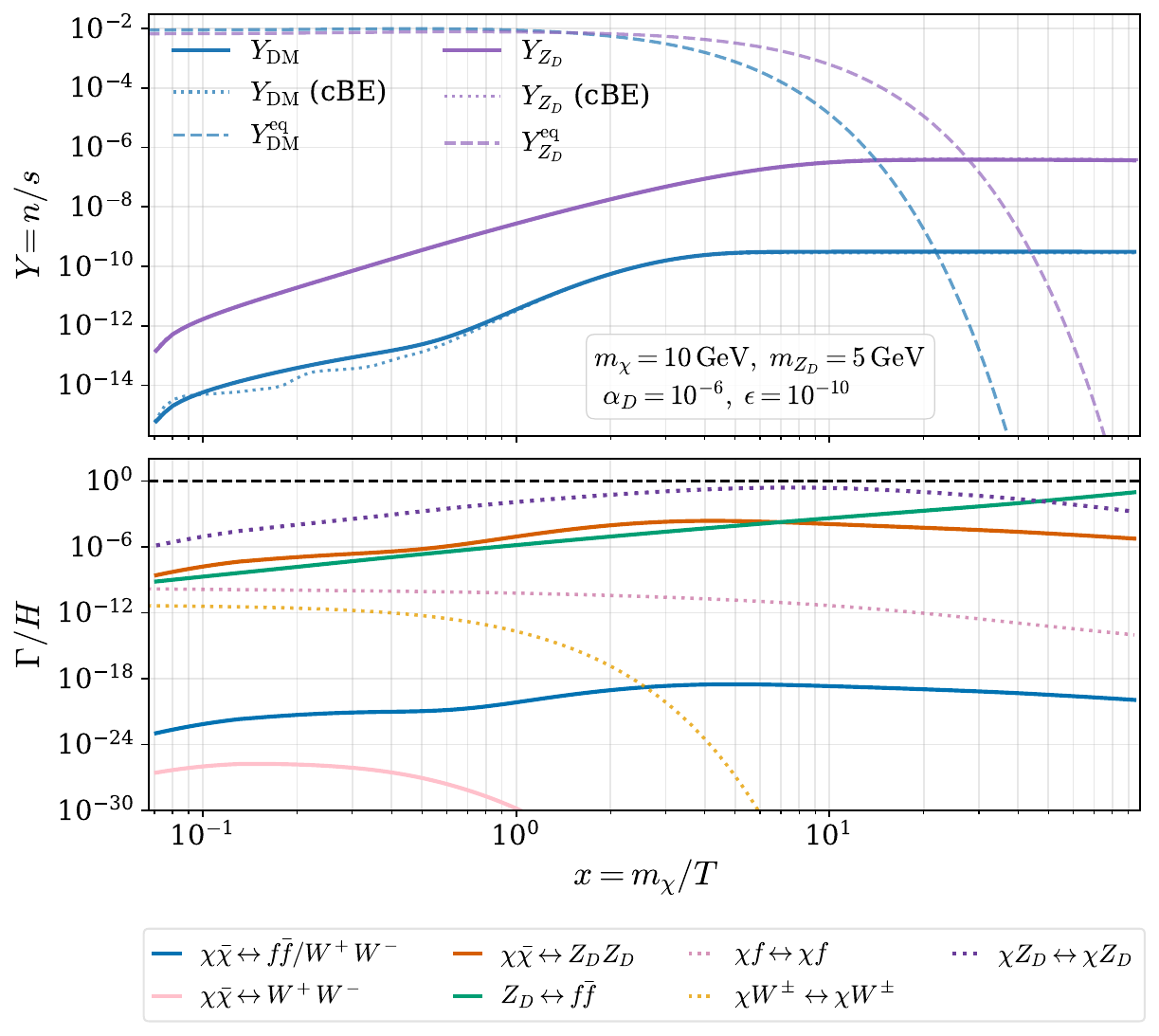}
    \caption{\textbf{Top:} Yields for both the dark photon $Z_D$ and the dark matter (with $Y_{\rm DM} = Y_{\chi} + Y_{\bar\chi}$) evolved to $x =100$ (solid lines), compared to the cBE results obtained by integrating only the number density and dark-sector temperature (dotted lines). We compare both the fBE and cBE results to the equilibrium yield at the SM temperature (dashed lines). This combination of masses $(m_\chi, m_{Z_D})$ = (10 GeV, 5 GeV) and couplings ($\alpha_D, \epsilon$) = ($10^{-6}, 10^{-10}$) is in the freeze-in regime, where the dark sector never equilibrates with the SM. \textbf{Bottom:} Reaction rates for number-changing and scattering processes, normalized by the Hubble rate. Rates are computed per particle: $\chi\bar\chi \leftrightarrow f\bar f / W^+ W^-$, $\chi\bar\chi \leftrightarrow Z_D Z_D$, $\chi Z_D \leftrightarrow \chi Z_D$ and $\chi W^\pm \leftrightarrow \chi W^\pm$ per $\chi$, and $Z_D  \leftrightarrow f\bar f$ per $Z_D$. The elastic coefficient for $\chi f \leftrightarrow \chi f$ is the Fokker--Planck momentum-transfer rate rather than a scattering rate.}
    \label{fig:yields_benchmark_fin}
\end{figure}

\begin{figure}
    \centering    \includegraphics[width=1.045\linewidth]{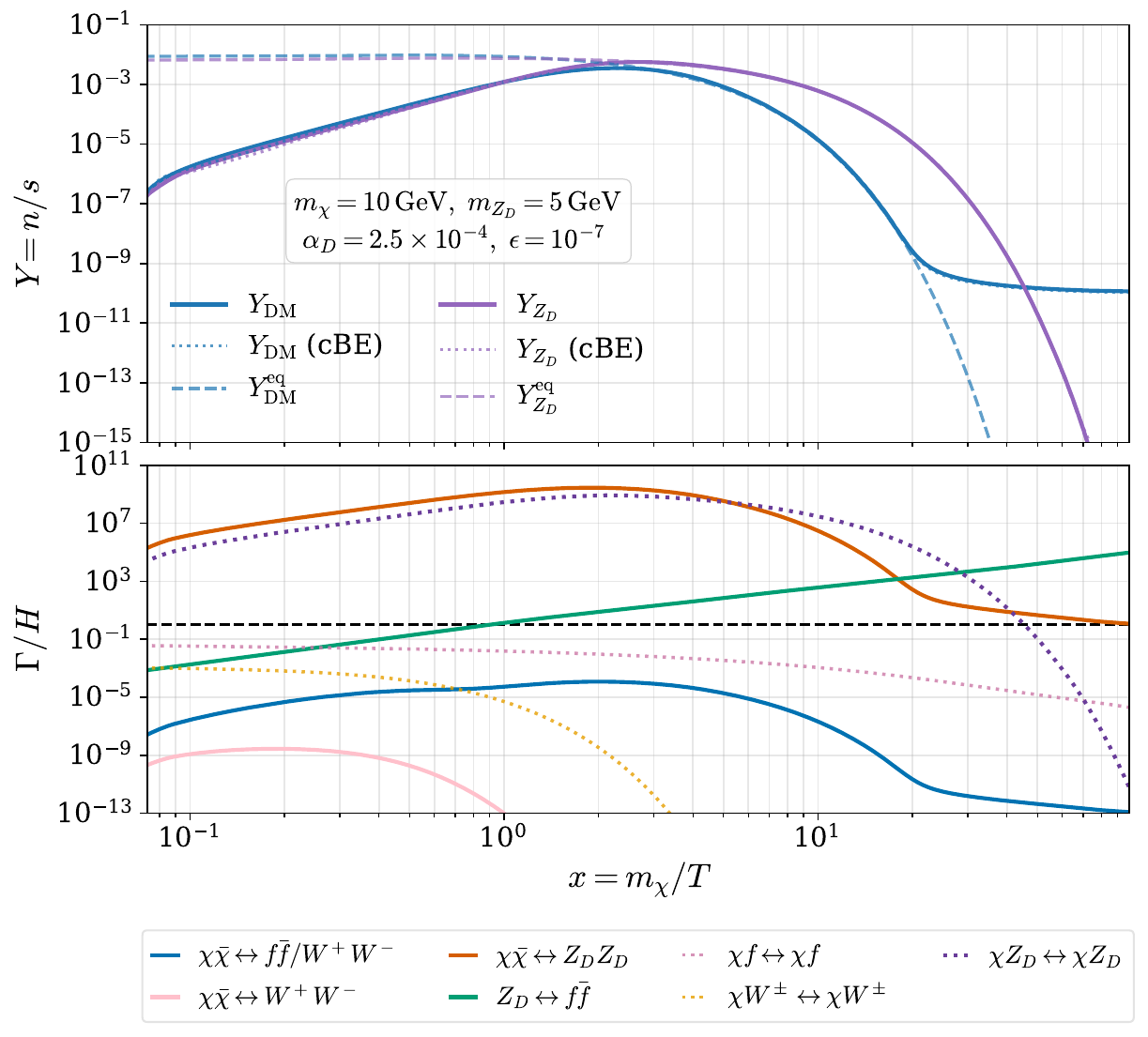}
    \caption{
    Same as Fig.~\ref{fig:yields_benchmark_fin}, but for a point in the freeze-out regime with $(m_\chi, m_{Z_D})$ = (10 GeV, 5 GeV) and $(\alpha_D, \epsilon) = (2.5 \times10^{-4}, 10^{-7})$. 
    }
    \label{fig:yields_benchmark_fout}
\end{figure}

\begin{figure}
    \centering    \includegraphics[width=1.0\linewidth]{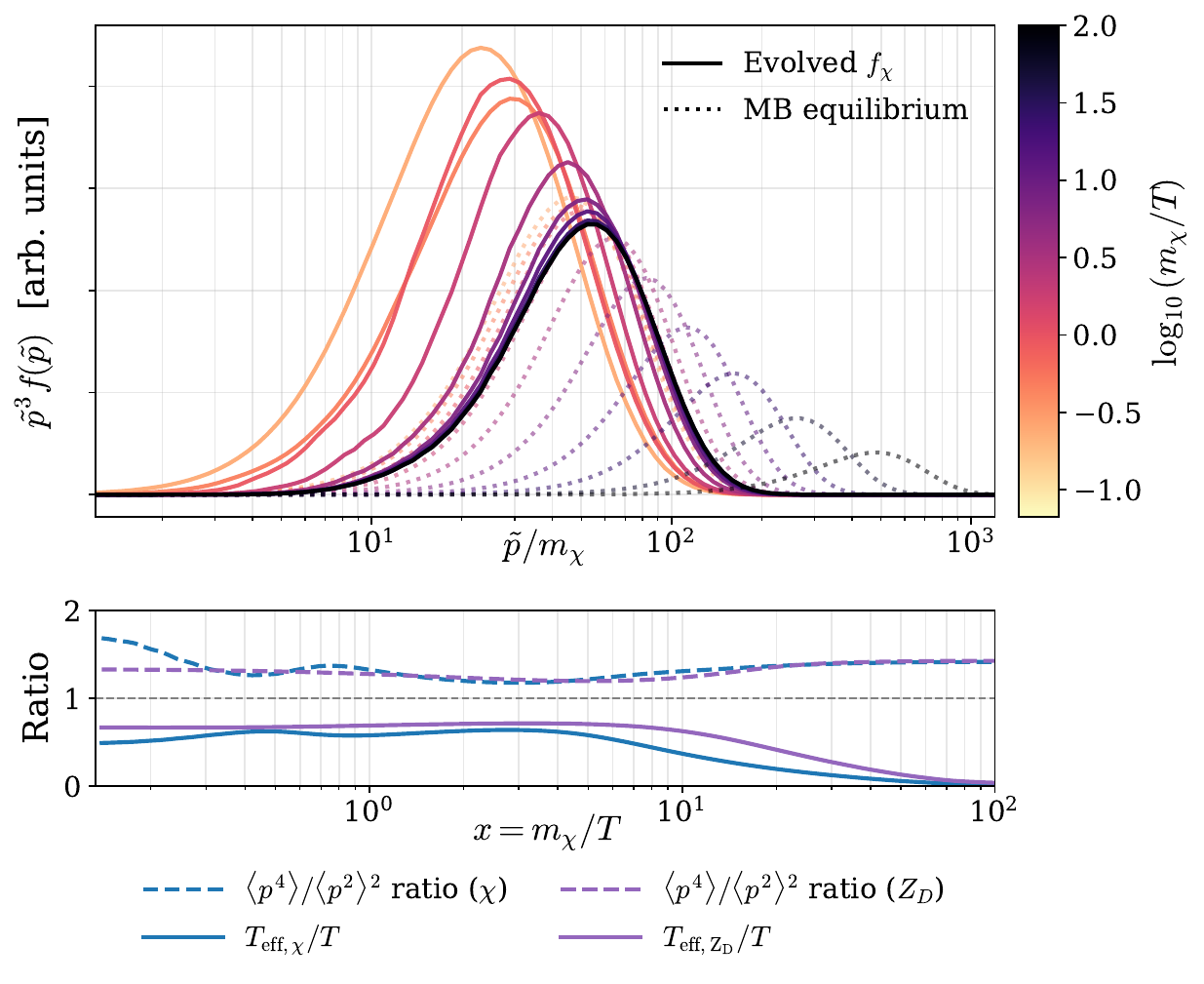}
   \caption{\textbf{Top:} Evolution of the $\chi$ momentum distribution at several snapshots for a representative freeze-in parameter point, $(m_\chi, m_{Z_D}) = (10~\mathrm{GeV}, 5~\mathrm{GeV})$ and $(\alpha_D, \epsilon) = (10^{-6}, 10^{-10})$. Solid curves show the evolved distribution $\tilde{p}^3 f_\chi(\tilde{p})$ and dotted curves the Maxwell--Boltzmann (MB) equilibrium at the SM temperature; curves are colored by $x = m_\chi/T$.
    \textbf{Bottom:} Effective temperature and deviation from a thermal shape for both dark sector species. Both are defined relative to the reference MB distribution  whose temperature and normalization are fixed by matching the mean energy per particle and the total number density of the true distribution; the effective temperature $T_{\mathrm{eff},i}$ is the temperature of this best-match $f^{\rm MB}$ for species $i$, and $T_{\mathrm{eff},i}/T$ quantifies kinetic decoupling. The non-thermality is measured by the kurtosis ratio
    $K \equiv \big(\langle p^4\rangle/\langle p^2\rangle^2\big)\big/\big(\langle p^4\rangle_{\rm MB}/\langle p^2\rangle_{\rm MB}^2\big)$;
    $K = 1$ corresponds to a thermal shape, while $K > 1$ ($<1$) indicates a distribution that is more (less) tail-heavy than thermal.}
    \label{fig:thermality_benchmark_freezein}
\end{figure}

\begin{figure}
    \centering
    \includegraphics[width=1.0\linewidth]{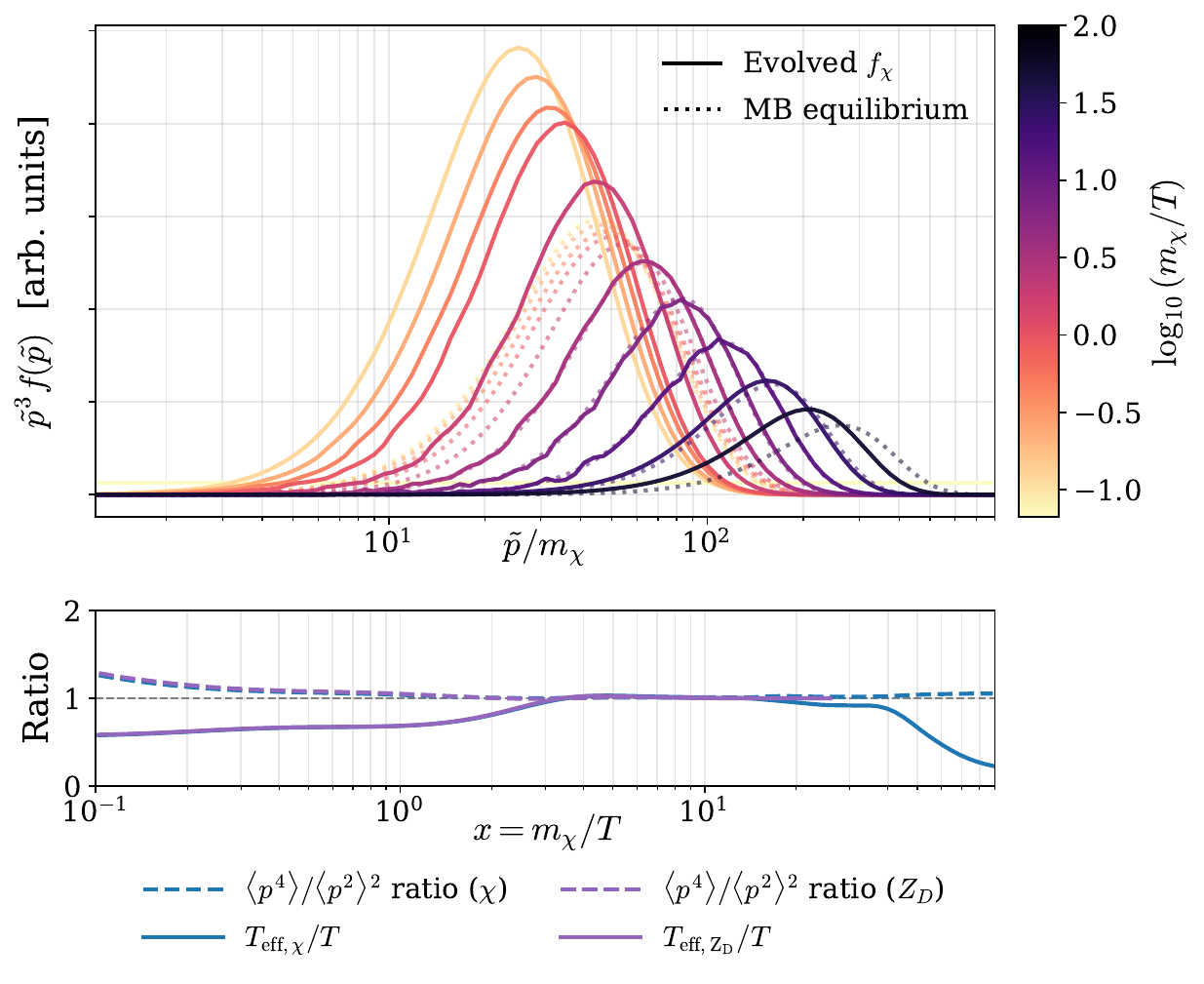}
    \caption{Same as Fig.~\ref{fig:thermality_benchmark_freezein}, but for a point in the freeze-out regime with $(m_\chi, m_{Z_D})$ = (10 GeV, 5 GeV) and $(\alpha_D, \epsilon) = (2.5 \times10^{-4}, 10^{-7})$. Note that the mild jaggedness in the late-time distributions is caused by an angular sampling effect in the kernel construction which has no effect on the final yield. The metrics for $Z_D$ in the bottom panel are truncated near $x= 25$; the $Z_D$ population rapidly decays away (see Fig.~\ref{fig:yields_benchmark_fout}), leading both metrics to become ill-defined.  
    }
    \label{fig:thermality_benchmark_freezeout}
\end{figure}

\subsection{\label{sec:processes} Relevant processes}

The phenomenology is controlled by four parameters: two masses $m_\chi$ and $m_{Z_D}$, which determine which processes are kinematically accessible, and two couplings $\alpha_D$ and $\epsilon$, which set their rates.
We focus on the regime where $ m_\chi/10 \leq m_{Z_D} < m_\chi$, to complement the recent work of Ref.~\cite{alenezi2026discoveryprospectsminimaldark} which treats the case of $m_{Z_D} < m_\chi/10$. Because the dark photon is lighter than the dark matter, it only decays visibly, while $\chi\bar\chi \to Z_D Z_D$ remains open throughout.

As discussed in Sec.~\ref{sec:levels}, we do not assume that the dark sector species are in thermal equilibrium, nor internally equilibrated, and instead choose to evolve the phase space distributions directly. Hence, in addition to the number-changing annihilation and decay processes (depicted in Fig.~\ref{fig:feynman}), we also consider the effects of two number-conserving scattering processes. The complete list of processes that we include is:

\begin{enumerate}
    \item \textbf{Annihilation to SM particles} ($\chi\bar{\chi} \leftrightarrow f\bar{f},\, W^+W^-$). Dark matter annihilates directly to SM fermions through $s$-channel exchange of $Z$ or $Z_D$. The inverse process $f\bar{f} \to \chi\bar{\chi}$ sources dark matter directly from the SM bath and dominates production at the smallest $\alpha_D$. In the forward direction, this channel is suppressed relative to $\chi\bar\chi \to Z_D Z_D$ by  $\alpha_{\rm EM}\epsilon^2/\alpha_D$, so it never becomes the dominant depletion mechanism in the parameter space we consider. We additionally include the electroweak channel $\chi\bar\chi \leftrightarrow W^+W^-$, which proceeds through the same $s$-channel $Z$ and $Z_D$ exchange via their $W^3_\mu$ components and the $SU(2)_L$ triple gauge boson vertex. The inverse process $W^+W^-\to \chi\bar\chi$ can source dark matter from the bath for any $m_\chi$ while $W$ bosons remain abundant (when $T \gtrsim m_W$). We find this channel to be subleading to the fermionic channels throughout our parameter space (typically at the percent level).  

     \item \textbf{Dark photon decay}  ($Z_D \leftrightarrow f\bar{f}$). $Z_D$ decays into pairs of SM fermions, with the available channels determined by $m_{Z_D}$. The inverse process $f\bar{f} \to Z_D$ draws energy from the SM thermal bath to produce dark photons, which can subsequently convert to dark matter via dark sector annihilation. Since $m_{Z_D}< 2m_W$ across our range of interest, decays to the electroweak boson final states ($Z_D \to W^+W^-$, $Zh$) are kinematically forbidden. Heavier dark photons lie outside the scope of this work: for $m_{Z_D} \gtrsim 2m_W \simeq 161$~GeV the dark photon is already non-relativistic at our initial temperature $T_0 = 150$~GeV, so its production would have to be followed from above the electroweak crossover. 
     
     \item \textbf{Dark sector annihilation} ($\chi\bar{\chi} \leftrightarrow Z_D Z_D$). $\chi$ and $\bar{\chi}$ annihilate to mediator pairs via $\chi\bar{\chi} \to Z_D Z_D$ (and the inverse $Z_D Z_D \to \chi\bar{\chi}$) with a rate set by the dark gauge coupling $\alpha_D$, driving the dark sector toward kinetic equilibrium at a common temperature.
    \item \textbf{Elastic DM-SM scattering} ($\chi f \leftrightarrow \chi f$, $\chi W^\pm \leftrightarrow \chi W^\pm$). These scattering processes, which proceed through $t$-channel $Z_D$ and $Z$ exchange (coupling to $W^\pm$ via the triple gauge boson vertex), transfer momentum between the dark and visible sectors. They do not affect the number density of any species, but can shift the momentum distribution, driving it toward kinetic equilibrium with the SM bath. Scattering off $W^\pm$ contributes primarily at early times, before their abundance becomes Boltzmann-suppressed. 
    \item \textbf{Dark Compton scattering} ($\chi   Z_D\leftrightarrow \chi Z_D$). Analogous to QED Compton scattering $A e \leftrightarrow A e$, but with a massive mediator, this process redistributes energy within the dark sector. For large $\alpha_D$, it can maintain kinetic equilibrium among dark sector particles even after chemical decoupling.
    \end{enumerate}

 In principle, other scattering processes are allowed, but are parametrically suppressed. For instance, we neglect $Z_D f \rightarrow A f$ and $Z_D A \rightarrow  f \bar{f}$, whose squared amplitudes are suppressed by an additional factor of $\alpha_\text{EM}$ relative to $Z_D \to f\bar f$ \footnote{While these are $2 \to 2$ scattering processes, each removes one $Z_D$ from the dark sector such that their net effects can be compared to depletion by $Z_D \to f\bar{f}$.}. We also neglect all processes which scale as $|\mathcal{M}|^2 \sim \epsilon^4$, e.g. $Z_D f \rightarrow Z_D f$, $Z_D A \rightarrow Z_D A$, and $\chi Z \rightarrow \chi Z$. On-shell $Z$ production and decay, $f\bar f \to Z \to \chi\bar\chi$, is not added as a separate channel; it is the resonant region of $\chi\bar\chi \to f\bar f$, already contained in the $s$-channel cross section through the Breit--Wigner propagator of Eq.~\eqref{eq:ann_fermions_M2}. 

 At the order retained here, $W^\pm$ are the only bosonic SM bath particles that contribute to elastic scattering with $\chi$. Their coupling to the neutral mass eigenstates arises from the $SU(2)_L$ triple gauge vertex, which permits $W^+W^-V$ vertices but no vertices involving three neutral gauge bosons at tree level. Hence, there is no $t$-channel amplitude for $\chi Z \to \chi Z$ or $\chi A \to \chi A$. What remains of $\chi Z \to \chi Z$ proceeds through $s$- and $u$-channel $\chi$ exchange with two $\chi\chi Z$ vertices, with rate $\mathcal{O}(\epsilon^4)$: two orders below the retained channels, and the same order as $Z_D f \to Z_D f$, which we also neglect. 
 
 Elastic scattering on the physical SM Higgs, $\chi h\to\chi h$, is also absent at tree level in the model considered here: there is no direct $\chi\chi h$ coupling, nor an $hhZ$ or $hhZ_D$ vertex. We do not include inelastic bath-conversion processes such as
$\chi h\leftrightarrow\chi Z$, which are allowed through the $hZZ$ and mixing-induced $hZZ_D$ couplings. Compared with $W^\pm$, the Higgs and $Z$ have fewer internal degrees of freedom and larger masses, suppressing their bath abundances. Together with our finding that $W^\pm$ scattering is subdominant to fermionic scattering, these considerations motivate neglecting the additional electroweak channels.

There are additional scattering processes which could contribute to the same order as the included processes; for instance, the dark Bhabha and dark M\o ller processes ($\chi \bar{\chi} \leftrightarrow \chi \bar{\chi}$ and $\chi \chi \leftrightarrow \chi \chi$, respectively), as both scale as $|\mathcal{M}|^2 \sim \alpha_D^2$ and are therefore of the same parametric order as dark sector annihilation. %
Their relevance requires both efficient scattering and appreciable departures from a thermal distribution. The first condition favors large $\alpha_D$, while the second fails at sufficiently large $\alpha_D$ and $\epsilon$, where number-changing processes already equilibrate the dark sector. We therefore assess these processes a posteriori: for each point in parameter space, we evolve the distributions without self-scattering and use them to identify where both criteria are met. We present the details of this assessment in App.~\ref{app:hs-self-scatterings}.

\subsection{\label{sec:dynamics} Dark sector dynamics}

The two couplings $\epsilon$ and $\alpha_D$ play complementary roles: $\epsilon$ sets how rapidly energy flows between the sectors, while $\alpha_D$ controls how rapidly dark-sector particles interact among themselves once present -- in particular, whether dark sector annihilation is fast enough to establish chemical equilibrium. %
The interplay of these two couplings gives rise to qualitatively distinct thermal histories. These histories were mapped analytically in  Ref.~\cite{Hambye_2019}; we briefly summarize the relevant histories for our parameter space below. 

Freeze-in occurs when the couplings are sufficiently weak that $\chi$ never reaches chemical equilibrium. Two production pathways operate within this regime. At the smallest $\alpha_D$, DM is produced directly from the SM bath via $f\bar f \to \chi\bar\chi$ (\textit{direct freeze-in}; regime Ia of Ref.~\cite{Hambye_2019}). %
At larger  $\alpha_D$, a two-stage process dominates: inverse decays $f \bar{f} \to Z_D$ build up the dark photon population, which then annihilates to DM via $Z_D Z_D \to \chi\bar\chi$ (\textit{sequential freeze-in}; regime II of Ref.~\cite{Hambye_2019}). This history is illustrated in Fig.~\ref{fig:yields_benchmark_fin}, where neither species reaches chemical equilibrium with the SM bath. In both cases, the DM yield grows monotonically until production becomes Boltzmann-suppressed at $T \lesssim m_\chi$. Because the population is assembled over an extended range of temperatures, the resulting momentum distribution is a superposition of contributions injected at different epochs rather than a single-temperature Maxwell--Boltzmann distribution.

In the limit of large $\alpha_D$, the dark-sector self-interaction rate greatly exceeds the Hubble rate at early times, and the dark sector self-thermalizes: the $\chi$ and $Z_D$ populations reach internal chemical and kinetic equilibrium at a dark-sector temperature that may coincide with the SM temperature for sufficiently large $\epsilon$. This is the \textit{freeze-out} regime (regimes IV and Va of Ref.~\cite{Hambye_2019}), in which the dark sector is approximately thermal during the epoch that determines the relic abundance, and depletion is controlled by the thermally averaged annihilation cross section $\langle \sigma v
\rangle_{\chi\bar\chi \to Z_D Z_D}$. %
Fig.~\ref{fig:yields_benchmark_fout} shows such a history, where $\chi$ equilibrates with the SM bath before freezing out.

Between these limits lies a transitional regime in which the dark sector partially thermalizes. The DM yield may approach or briefly track its equilibrium value before decoupling, but the momentum distribution is shaped by the competition between production, annihilation, and cosmological dilution. %
The location of a point in the $(\alpha_D, \epsilon)$ plane determines both how closely the distributions approach thermal equilibrium during their evolution and whether departures from a thermal shape affect the final abundance.

The richness of these histories, and the breakdown of local thermal equilibrium in some regions of parameter space, motivates a full phase-space treatment of the dark sector evolution, which we develop in the next section.

\section{\label{sec:strat} Phase space formalism and numerical strategy}

The dark sector dynamics described in the previous section can be modeled at varying levels of fidelity, depending on the assumptions one is willing to make about the phase space distributions. In this section, we describe these levels of approximation, motivate the phase-space treatment for our parameter space of interest, and then detail our numerical implementation. 

\subsection{Levels of approximation \label{sec:levels}}

The most widely adopted formalism evolves only the total number density $n_\chi$ via the integrated Boltzmann equation (nBE)~\cite{Gondolo:1990dk}. This assumes that each species maintains a Maxwell-Boltzmann distribution at the SM temperature $T$, with an overall normalization that is allowed to depart from its equilibrium value: $f_\chi(p) = (n_\chi / n_\chi^\mathrm{eq})\,e^{-E/T}$. The total abundance $n_\chi$ is free to deviate from $n_\chi^\mathrm{eq}$ -- indeed, this is exactly what happens at freeze-out -- but the spectral shape is fixed to be Maxwell-Boltzmann. Under this assumption, the collision integral factorizes as~\cite[Eq.~(13)]{Binder2017}: 

\begin{equation} \label{eq:nBE_factorization}
  g_\chi^2\int \frac{d^3p_1}{(2\pi)^3}\,\frac{d^3p_2}{(2\pi)^3} 
  \sigma v_\mathrm{M\o l}\,f_\chi(p_1)\,f_\chi(p_2)
  = n_\chi^2 \,\langle \sigma v \rangle(T),
\end{equation}
where $\,\langle \sigma v \rangle$ is the thermally-averaged cross section, and $g_\chi = 2$ is the number of internal degrees of freedom of $\chi$. In this case, the relic abundance is determined by a single ordinary differential equation for the yield $Y_\chi(T) = n_\chi(T)/ s(T)$, where $s(T)$ represents the entropy density associated with the SM degrees of freedom.  This treatment is valid when the dark sector remains in local thermal equilibrium with the SM bath throughout freeze-out \cite{Binder2017}.

A more refined approach evolves two moments of the distribution: the number density and a measure of the mean kinetic energy, effectively tracking the yield of each species and a dark-sector temperature $T_D$ ~\cite{alenezi2026discoveryprospectsminimaldark}. Following Ref.~\cite{Binder_2021}, we refer to this approach as the coupled Boltzmann equations (cBE). This captures scenarios where the dark sector thermalizes internally but at a temperature distinct from $T$. %
The factorization in Eq.~\eqref{eq:nBE_factorization} is then evaluated at temperature $T_D$ rather than $T$. However, the distribution is still assumed to have a thermal shape; only its normalization and temperature are free parameters. 

Both approaches break down when the momentum distribution departs from a Maxwell-Boltzmann form. As discussed in Sec.~\ref{sec:dynamics}, this generically occurs in the freeze-in regime, where the distribution arises from a superposition of production events at different temperatures. %
In these cases, the factorization in Eq.~\eqref{eq:nBE_factorization} no longer holds: the actual collision integral depends on the form of $f_\chi(p)$, not just its first two moments. %

We therefore adopt the most general approach-- the full Boltzmann equations (fBE)-- and evolve the full phase-space distributions $f_\chi(p)$ and $f_{Z_D}(p)$ on a discretized momentum grid, following the methodology of Ref.~\cite{Du_2022}. This approach effectively reduces the continuum Boltzmann equation to a coupled system of ordinary differential equations (ODEs) for the distribution function in discrete momentum bins. This approach captures non-equilibrium dynamics, momentum-dependent freeze-out, and spectral distortions from $2 \to 2$ processes -- effects that are invisible to the nBE or cBE frameworks.

The need to go beyond the integrated Boltzmann equation has motivated a growing body of work on phase-space methods for relic abundance calculations. Binder et~al.~\cite{Binder2017} demonstrated that early kinetic decoupling can invalidate the standard thermal averaging procedure, leading to order-of-magnitude errors in the predicted relic density even for models where chemical equilibrium is maintained. This was followed by the development of \textsc{Drake}~\cite{Binder_2021}, a numerical tool implementing momentum-resolved Boltzmann solvers. %
Du et~al.~\cite{Du_2022} developed a phase-space solver for general annihilations and decays, finding that freeze-in generically produces non-thermal and even multimodal distributions that number-density approaches fail to capture. More recently, Yoon \cite{Yoon:2026rce} introduced an efficient general-purpose phase-space solver capable of handling arbitrary $n_\mathrm{in} \to n_\mathrm{out}$ processes, building on earlier general frameworks for discretized Boltzmann evolution \citep{Hohenegger_2009}.  

These methods have been applied to a range of dark sector scenarios, including scalar singlet and sterile neutrino models~\cite{Ala-Mattinen:2022nuj}, secluded sectors with codecaying dark matter \cite{Beauchesne:2024zsq}, and multi-component dark sectors \cite{Chatterjee:2025vdz}. A common theme is that non-thermal distributions arise generically and can modify the predicted relic abundance at the tens-of-percent level or more, with the largest effects appearing near kinematic thresholds, in transitional regimes between freeze-in and freeze-out, and when inter-species momentum exchange is important. 

To capture these effects in our model, we evolve the full momentum distributions using the numerical framework developed below. In Sec.~\ref{sec:strat:boltzmann}, we introduce the comoving momentum coordinate and discretization scheme. We then construct the collision operators for number-changing processes in Secs.~\ref{sec:strat:ann}--\ref{sec:strat:HS} and number-conserving scattering in Secs.~\ref{sec:strat:elastic}--\ref{sec:strat:darkcompton}, discussing numerical stability throughout.

\subsection{\label{sec:strat:boltzmann} Boltzmann equation and equilibrium distributions}

Under assumptions of homogeneity and isotropy, the relativistic Boltzmann equation for a phase-space distribution $f$ at momentum $p$ and time $t$ reduces to \cite{Kolb:1990vq}
\begin{equation} \label{eq:boltz}
\frac{\partial f}{\partial t}
-
H\,p\,\frac{\partial f}{\partial p}
=
C[f],
\end{equation}
where $H = \dot{a}/a$ is the Hubble rate, with $a(t)$ the cosmological scale factor. The second term on the left-hand side accounts for the redshifting of physical momenta due to cosmic expansion, while the collision operator $C[f]$ describes changes in the distribution due to interactions.

Following the approach of Ref.~\cite{Du_2022}, we eliminate the Hubble term by transforming to comoving momentum coordinates $\tilde{p} \equiv a(t)\,p$. At fixed $\tilde{p}$, the physical momentum satisfies
$\partial p/\partial t|_{\tilde{p}} = -Hp$, so the chain rule gives
\begin{equation}
\left.\frac{\partial f}{\partial t}\right|_{\tilde{p}}
=
\left.\frac{\partial f}{\partial t}\right|_{p}
-
H\,p\,\frac{\partial f}{\partial p},
\end{equation}
which is precisely the left-hand side of Eq.~\eqref{eq:boltz}. The Boltzmann
equation therefore becomes
\begin{equation}
\frac{\partial f(\tilde{p},t)}{\partial t} = C[f](\tilde{p},t).
\end{equation}
In this coordinate system, the effects of cosmic expansion are absorbed into the definition of momentum, and the collision term alone drives the evolution.

We discretize the comoving momentum into $N_p$ logarithmically spaced bins between $\tilde{p}_{\rm min}$ and $\tilde{p}_{\rm max}$ to resolve the wide range of momenta relevant to the dynamics. We set the grid boundaries to $\tilde p_{\min} = 10^{-1}\,m_\chi$ and $\tilde p_{\max} = 100\,T_{0}$, where $T_{0}$ is the temperature at which the integration begins. The lower bound lies well below the momentum scale of any particle that contributes to the final abundance, while the upper bound comfortably exceeds the thermal tail at the initial time; together they ensure that no significant
population redshifts out of the resolved range over the full evolution.  Bin widths $\Delta(\ln \tilde p)_j$ enter the phase-space measure when moments of the distribution are computed. We use $N_p = 120$ bins throughout, and verify that increasing the resolution changes the final yield by less than $1\%$. %

Phase-space integrals are approximated using the midpoint rule on logarithmic bins:

\begin{equation}
\begin{split}
\int \frac{d^3 p}{(2\pi)^3} \, f(p)
&= \frac{1}{2\pi^2} \int_0^\infty p^3 \, d\ln p \, f(p) \\
&\approx \frac{1}{2\pi^2}
\sum_{j=1}^{N_p}
p_j^{\,3} \, \Delta(\ln p)_j \, f(p_j),
\end{split}
\end{equation}
where $\Delta(\ln p)_j$ is the logarithmic width of bin $j$. At each time (equivalently, at each SM temperature $T$), the physical momenta corresponding to the comoving grid points are recovered via $p_j(T) = \tilde{p}_j / a(T)$, where the scale factor is normalized to $a(T_{0}) = 1$ and evolves according to entropy conservation: $a(T) \propto g_{\star s}(T)^{-1/3} T^{-1}$. We obtain the estimate for $g_{\star s}(T)$ from Ref. \cite{Steigman_2012}.

We construct the collision operators $C[f]$ by discretizing the Boltzmann collision integrals on the momentum grid. We treat the SM bath as remaining in thermal equilibrium at temperature $T$ throughout the evolution. We follow Ref.~\cite{Binder2017} in approximating the equilibrium distributions as Maxwell--Boltzmann (MB) for number-changing processes, but retaining the full Fermi-Dirac (FD) or Bose-Einstein (BE) distributions of the SM scattering partners for elastic scattering processes. 

In principle the full quantum statistics could also be included in the number-changing processes (for the fBE case only; the cBE analysis uses MB distributions for all number-changing processes), and previous studies have found this can have non-negligible effects in the freeze-in regime (e.g.~\cite{Belanger:2018ccd,Heeba:2023bik}).  
Because the neglected corrections on the SM side scale as $e^{-E/T}$, they are negligible during freeze-out, and we expect them to be modest during freeze-in, as in our scenario we find production typically peaks at $x \gtrsim 1$ even in the freeze-in case. We expect quantum statistical corrections on the dark-sector side to be negligible throughout, since we have checked $f \ll 1$ in all regimes we consider. We leave a study of these quantum statistical effects for future work.

In the following subsections, we describe the construction of each collision operator in detail. The code implementing each operator, along with the general evolution framework, is available at \DPhase.

\subsection{\label{sec:strat:ann}Annihilation to SM particles}
Dark matter annihilates to SM final states through $s$-channel exchange of either neutral mass eigenstate. Two channels are open in the mass range we consider: $\chi\bar\chi \to f\bar f$ for all kinematically accessible fermions, and $\chi\bar\chi \to W^+W^-$. Both are built from the same collision operator, differing only in the cross section.

We assume no particle--antiparticle asymmetry in the dark sector, taking $f_\chi = f_{\bar\chi}$, so that a single distribution describes both species.
Although $\bar\chi$ is included as a separate species with its own degrees of freedom, we do not track its population explicitly; rather its evolution is controlled by the assumption that $f_\chi = f_{\bar\chi}$.
For the tagged species $\chi$, the rate of change of $f_\chi(p)$ due to annihilation is

\begin{equation} \label{eq:ann_operator}
\begin{split}
\frac{\partial f_\chi}{\partial t}\!(p_1)
&= \frac{g_\chi}{2\pi^2} \sum_X \int dp_2\, p_2^2\, K_X(p_1,p_2) \\
&\quad \times \Big[ f_\chi^{\rm eq}(p_1)\,f_\chi^{\rm eq}(p_2)
- f_\chi(p_1)\,f_\chi(p_2) \Big],
\end{split}
\end{equation}

where $X$ runs over the accessible final states, and $f_\chi^{\rm eq}(p)$ is the Maxwell--Boltzmann (MB) equilibrium distribution at the SM temperature $T$. 

The gain term $f_\chi^{\rm eq}(p_1)f_\chi^{\rm eq}(p_2)$ encodes the inverse process $X \to \chi\bar\chi$ under the assumption that the SM bath remains in thermal equilibrium. Time-reversal invariance of the squared amplitude ($|\mathcal{M}|^2_{\chi \bar{\chi} \to f \bar{f}}  = |\mathcal{M}|^2_{f \bar{f} \to \chi \bar{\chi}}$) then ensures that the forward and inverse rates share a common kernel that can be factored out ~\cite{Gondolo:1990dk}. %
As discussed previously, we neglect Pauli blocking of the final-state fermions and correspondingly treat the SM bath with MB statistics.  Hence, the collision term can be written purely in terms of $f_\chi$ and its equilibrium distribution at $T$.

The collision kernel is obtained by integrating the velocity-weighted cross section over the relative orientation $\mu = \cos\theta$ of the incoming momenta. 
\begin{equation} \label{eq:ann_kernel}
K_X(p_1,p_2) = \int_{-1}^{1} \frac{d\mu}{2}\,
v_{\rm M\o l}(s)\, \sigma_{\chi\bar\chi \to X}(s),
\end{equation}

with 
\begin{equation}
s = 2m_\chi^2 + 2\big(E_1 E_2 - p_1 p_2\, \mu\big),
\end{equation}
the Mandelstam invariant, and
\begin{equation}
v_{\rm M\o l}(s) = \frac{\sqrt{\lambda(s, m_\chi^2, m_\chi^2)}}{2 E_1 E_2}
= \frac{\sqrt{s^2 - 4 s m_\chi^2}}{2 E_1 E_2}
\end{equation}
the M\o ller velocity where $\lambda(a,b,c)$ is the K\"all\'en function. The angular integral in Eq.~\eqref{eq:ann_kernel} is evaluated via Gauss-Legendre quadrature over $N_\mu$ nodes.

We provide the expression for the cross section $\sigma_{\chi\bar\chi \to f\bar f}$ in App.~\ref{app:fermion_annihilation}.
The $W^+W^-$ channel becomes relevant for $m_\chi > m_W$ and therefore contributes only at the upper end of the mass range considered here. Its cross section is given in App.~\ref{app:W_processes}, and it enters Eqs.~\eqref{eq:ann_operator} and~\eqref{eq:ann_kernel} on the same footing as the fermionic channels. Across our parameter space we find the contribution from the $W$ channel to be subdominant relative to the fermion contributions, but we retain this channel for completeness.

\subsection{\label{sec:strat:decay}Dark photon decay}

The decay operator describes both the depletion of the $Z_D$ abundance through decay to SM fermions and the inverse process $f\bar{f} \to Z_D$. The fermions are assumed to remain in thermal equilibrium at the SM temperature $T$, while the $Z_D$ distribution is evolved explicitly. 

For each momentum bin $p_j$, with corresponding energy $E_{Z_D} = \sqrt{p_j^2 + m_{Z_D}^2}$, the collision operator is evaluated via Gauss--Legendre quadrature as a one-dimensional integral over the daughter-fermion energy $E_f$ \cite{Du_2022}: 
\begin{equation}
\begin{aligned}
\frac{d f_{Z_D}}{dt}(p_j)
&=
\frac{1}{16\pi E_{Z_D}\,p_j}
\int_{E_f^{\min}}^{E_f^{\max}}
dE_f\;
\overline{|\mathcal{M}|^2}_{\rm dec}
\\
&\qquad\times
\Big[
f_f(E_f)\,f_{\bar f}(E_{Z_D}-E_f) - f_{Z_D}(p_j)\,
\Big],
\end{aligned}
\end{equation}
where the antifermion energy is fixed by energy conservation
$E_{\bar f} = E_{Z_D} - E_f$, and $\overline{|\mathcal{M}|^2}_{\rm dec}$ is the polarization-averaged squared amplitude, related to the rest-frame width by $\Gamma_{Z_D\to f\bar f} = \overline{|\mathcal{M}|^2}_{\rm dec}\,\beta_f/(16\pi m_{Z_D})$ with $\beta_f = \sqrt{1 - 4m_f^2/m_{Z_D}^2}$. We provide the expression for the decay width in App.~\ref{app:Adecay}. %
The operator is summed over all kinematically accessible fermions with  $m_{Z_D} > 2m_f$.

The gain term $f_f f_{\bar f}$ encodes inverse decay from the thermal bath. By energy conservation the gain factor is independent of the integration variable, 
$f_f(E_f)f_{\bar f}(E_{Z_D}-E_f) =  e^{-E_{Z_D}/T}$, so the bracket reduces to $\big[e^{-E_{Z_D}/T} - f_{Z_D}(p_j)\big]$ and the operator relaxes to the correct equilibrium distribution by detailed balance.

The integration limits follow from boosting the two-body rest-frame kinematics to the lab frame. A dark photon of momentum $p_j$ has energy $E_{Z_D} = \sqrt{p_j^2 + m_{Z_D}^2}$, Lorentz factor  $\gamma = E_{{Z_D}}/m_{Z_D}$, and velocity $\beta = p_j / E_{Z_D}$, giving: 
\begin{align}
p_\star &= \tfrac{1}{2}\sqrt{m_{Z_D}^2 - 4 m_f^2}, \quad
E_f^{\min,\max} = \gamma\!\left(\tfrac{m_{Z_D}}{2} \mp \beta p_\star\right),
\end{align}

Note that when the bath is Boltzmann suppressed ($T \ll m_{Z_D}$), the gain term is negligible and the operator reduces to free decay $\dot f_{Z_D} = -(m_{Z_D}/E_{Z_D})\,\Gamma_{Z_D}\,f_{Z_D}$.

\begin{figure}
    \centering
    \includegraphics[width=1.03\linewidth]{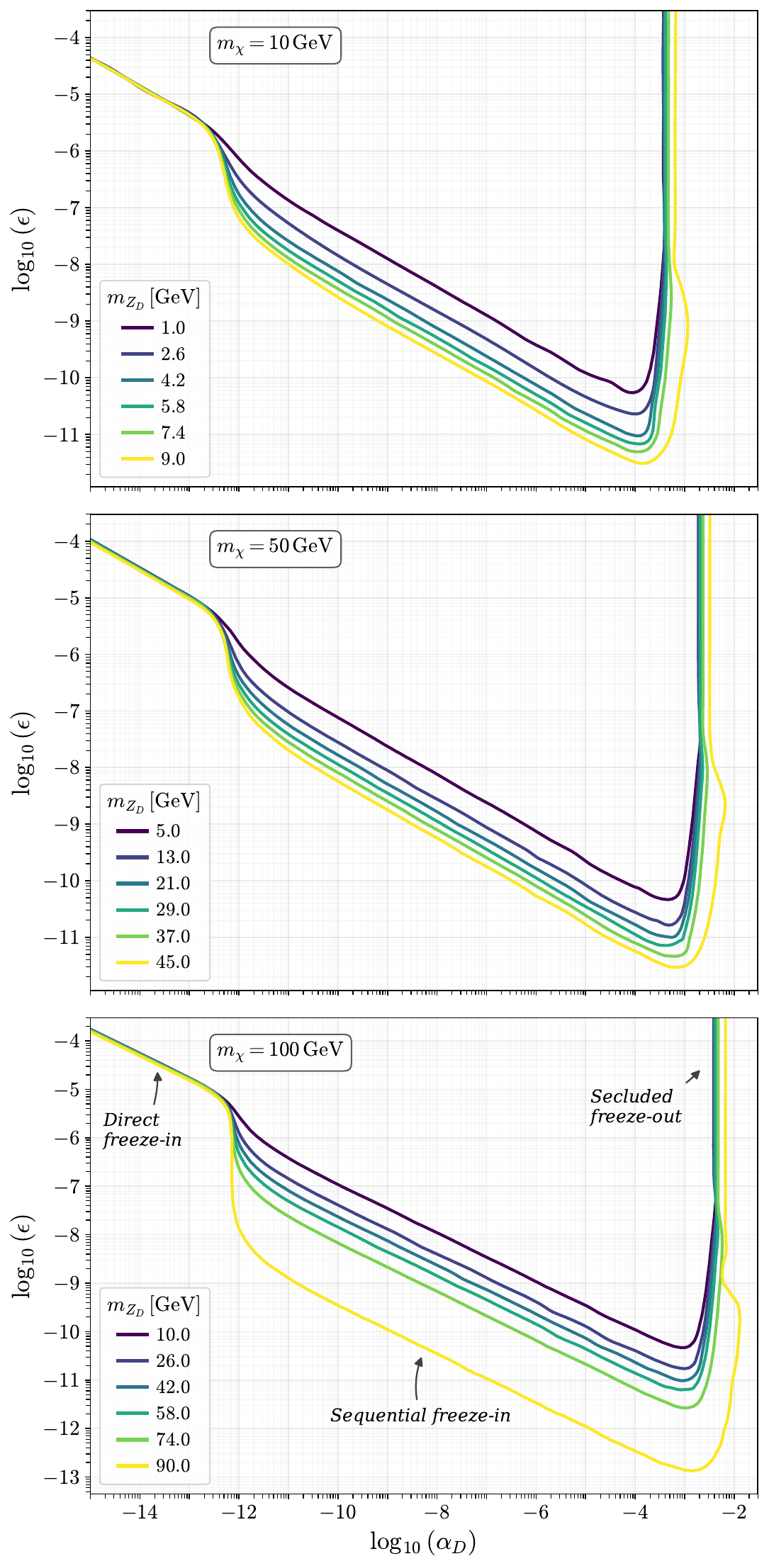}
    \caption{Contours in the ($\alpha_D$, $\epsilon$) plane that reproduce the observed relic abundance $\Omega h^2 = 0.12$ for three representative dark matter masses: $m_\chi = $ 10, 50, and  100 GeV (top to bottom). Each panel shows the contours for six mediator masses, with fixed mass hierarchies: $r \equiv m_{Z_D}/m_\chi \in \{0.1,\,0.26,\,0.42,\,0.58,\,
    0.74,\,0.90$\}.}
    \label{fig:contour}
\end{figure}

\begin{figure}
    \centering
    \includegraphics[width=1.03\linewidth]{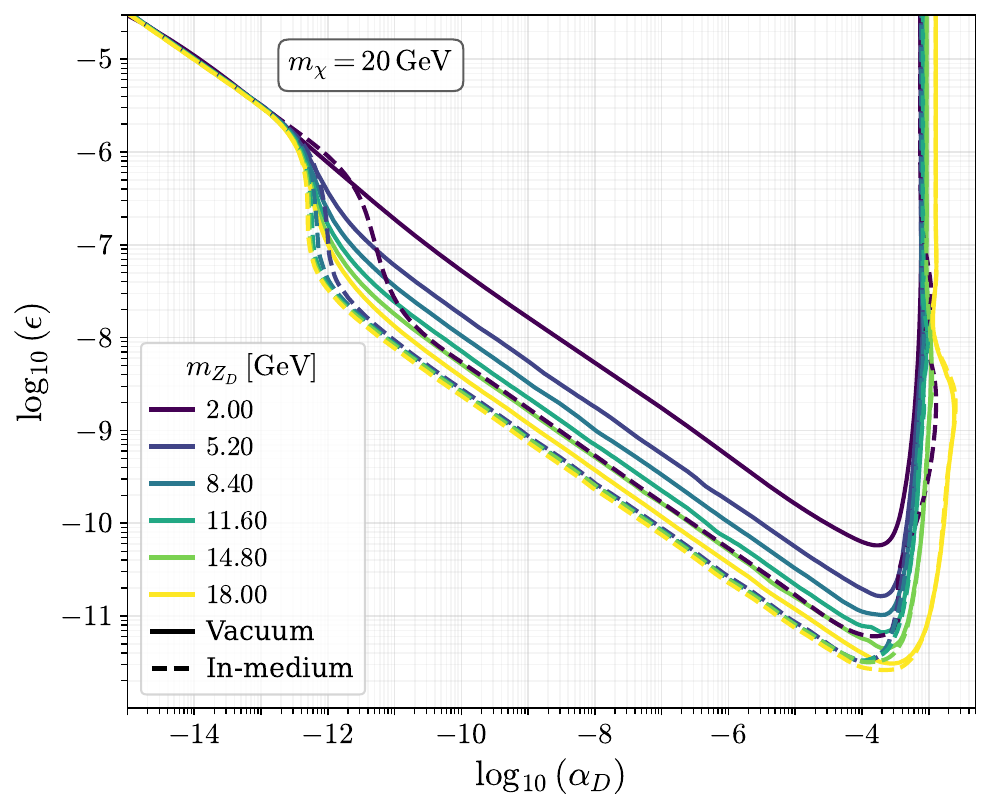}
    \caption{Contours that produce the observed relic abundance for $m_\chi = 20$~GeV, with six mediator mass ratios $m_{Z_D}/m_\chi \in \{0.1,\,0.26,\,0.42,\,0.58,\,
    0.74,\,0.90$\}. Dashed curves include in-medium corrections; solid curves show the vacuum results, as presented in Sec.~\ref{sec:solutions:contours}.
    }
    \label{fig:contour_shift_inmedium}
\end{figure}

\subsection{\label{sec:strat:HS} Dark sector annihilation}

Unlike annihilation to SM final states, which are assumed to remain in thermal equilibrium, both initial and final state distributions $f_\chi$ and $f_{Z_D}$ must be evolved self-consistently. 
The collision term takes the form
\begin{equation}
\frac{\partial f_\chi}{\partial t} = -\mathcal{L}_{\chi}[f_\chi, f_{Z_D}] + \mathcal{G}_{\chi}[f_\chi, f_{Z_D}],
\end{equation}
where $\mathcal{L}$ represents loss of $\chi$ pairs to $Z_D Z_D$ production and $\mathcal{G}$ represents gain from $Z_D Z_D$ annihilation. An analogous equation holds for $f_{Z_D}$ with loss and gain terms interchanged. %

\subsubsection{Loss operator}

The loss term for $\chi\bar{\chi} \to Z_D Z_D$ is computed analogously to the annihilation operator, built directly from the cross section:

\begin{equation}
\begin{aligned}
\mathcal{L}_{\chi}[f_\chi, f_{Z_D}](p_1) ={}& g_\chi \int \frac{d^3p_2}{(2\pi)^3} \, K_{\chi\bar{\chi}\to Z_D Z_D}(p_1, p_2) \\
&\times f_\chi(p_1) f_\chi(p_2),
\end{aligned}
\end{equation}
with kernel
\begin{equation}
K_{\chi\bar{\chi}\to Z_D Z_D}(p_1, p_2) = \int_{-1}^{1} \frac{d\mu}{2} \, v_{\rm M\o l}(s) \, \sigma_{\chi\bar\chi\to Z_D Z_D}(s),
\end{equation}
where $s = 2m_\chi^2 + 2(E_1 E_2 - p_1 p_2 \mu)$ and $v_{\rm M\o l}(s) = \sqrt{\lambda(s, m_\chi^2, m_\chi^2)}/(2 E_1 E_2)$ is the M\o ller velocity. We provide the cross section $\sigma_{\chi\bar\chi\to Z_D Z_D}(s)$ in App.~\ref{app:xxZ_DZ_D}. 

\subsubsection{Gain operator \label{sec:strat:HS:gain}}

The gain term $\mathcal{G}_{\bar{\chi}\chi\leftarrow Z_D Z_D}$ represents the inverse process $Z_D Z_D \to \chi\bar{\chi}$. 
Unlike the loss term, which collapses to a two-point kernel, the gain term must also specify where in momentum space the products land. Its continuum form is: 

\begin{equation}
\begin{aligned}
\mathcal{G}_{\chi}
    [f_\chi,f_{Z_D}](p)
={}&
\frac{g_{Z_D}^2}{2g_\chi}\int\frac{d^3p_j}{(2\pi)^3}\frac{d^3p_k}{(2\pi)^3}\,\\ 
&\times f_{Z_D}(p_j)\,f_{Z_D}(p_k)  \mathcal{P}(p \,|\, p_j,p_k) \\
&\times v_{\rm M\o l}(s)\,
\sigma_{Z_D Z_D \to \chi \bar\chi}(s)\,,
\end{aligned}
\end{equation}
where $\mathcal{P}(p \,|\, p_j,p_k)$ is the normalized distribution of the outgoing momentum. The factor of $1/2$ accounts for the identical incoming particles.

Evaluating $\mathcal{P}$ directly on a discrete grid is prohibitively expensive, as it requires a search over pairs of incoming $Z_D$ momenta satisfying energy--momentum conservation for each output bin. %
Instead, for each pair of grid momenta $(p_j, p_k)$ on the grid, we compute the allowed final-state $\chi$ momenta and deposit the resulting contribution onto the grid. 

Each quadrature event $(j,k,m,n)$ labels incoming dark photons in momentum
bins $j$ and $k$, the cosine $\mu_m$ of the angle between their momenta, and the cosine $\mu_n^*$ of the $\chi$ emission angle in the CM frame relative to the boost axis. %
The angular integrals are carried out by  Gauss--Legendre quadrature. The emission angle $\mu_n^*$ is weighted by the differential distribution $\overline{|\mathcal{M}|^2}(s,t)$ of App.~\ref{app:xxZ_DZ_D}, so that the CM angular structure of the process is resolved rather than assumed isotropic. Two distinct axes enter: the deposited energy depends on the angle relative to the boost direction $\vec P_{\rm tot}$, while $|\mathcal{M}|^2$ depends on the angle to the incoming $Z_D$ direction in the CM frame.  Since the deposit bin depends only on the former, we integrate over the azimuth about the boost axis at each node, so that the weight assigned to $\mu_n^*$ is the azimuthal average of $d\sigma/d\cos\theta^*$. These weights are normalized such that the total rate remains set by $\sigma(s)$, and only its distribution over outgoing momenta is affected. 

At CM energy $\sqrt{s}$ each outgoing $\chi$ carries $E^*=\tfrac12\sqrt{s}$ and $p^*_{\rm CM} = \tfrac12\sqrt{s-4m_\chi^2}$. 
The emitted $\chi$ then boosts to a lab-frame energy

\begin{equation}
E_\chi^{(j,k,m,n)} = \gamma\left(\tfrac12 \sqrt{s} + \beta\,p_{\rm CM}^*\,\mu_n^*\right),
\qquad p_\chi = \sqrt{E_\chi^2 - m_\chi^2},
\end{equation}

with $\beta = P_{\rm tot}/E_{\rm tot}$, $\gamma=(1-\beta^2)^{-1/2}$,
$E_{\rm tot}=E_{Z_D,j}+E_{Z_D,k}$ and $P_{\rm tot}^2 = p_j^2+p_k^2+2p_jp_k\mu_m$. Events with $s < 4m_\chi^2$ are kinematically forbidden. 

Each event is deposited into the two grid points neighboring it, $p_i \le p_\chi < p_{i+1}$, with fractions $d_i = 1-a$ and $d_{i+1} = a$, where
\begin{equation}
a^{(j,k,m,n)} = \frac{E_\chi^{(j,k,m,n)} - E_{\chi, i}}{E_{\chi, i + 1} - E_{\chi, i}} \in [0,1],
\quad E_{\chi, i} \equiv \sqrt{p_i^2 + m_\chi^2}.
\end{equation}

 The event weight is 
\begin{equation}
\begin{split}
w^{(j,k,m,n)} = \,&
\frac{p_j^3 p_k^3\,\Delta\ln p_j\,\Delta\ln p_k}{4\pi^4}\,
\frac{w_m}{2}\,\hat{w}_n^{*\,(j,k,m)} \\
&\times\, v_{\rm M\o l}(s_{jkm})\,
\sigma_{Z_DZ_D\to\chi\bar\chi}(s_{jkm}),
\end{split}
\end{equation}

where $s_{jkm} \equiv 2m_{Z_D}^2 + 2(E_jE_k - p_jp_k \mu_m)$ and $(\mu_m, w_m)$ are Gauss--Legendre nodes and weights on $[-1,1]$,  with the factor of $1/2$ normalizing $\int_{-1}^{1} d\mu/2 = 1$. $\hat{w}_n^{*}$ are the normalized angular weights described above satisfying $\sum_n \hat{w}_n^{*} = 1$. The prefactor is the phase-space volume of the two incoming bins. The discretized gain operator is then: 

\begin{equation}
\begin{split}
\mathcal{G}_{\chi}(p_i)
&= \frac{g_{Z_D}^2}{2g_\chi}\,\frac{1}{W_i}\sum_{j,k}\sum_{m,n}
   d_i^{(j,k,m,n)}\,w^{(j,k,m,n)}
\\
&\qquad\qquad {}\times f_{Z_D}(p_j)\,f_{Z_D}(p_k),
\end{split}
\end{equation}

where $W_i = p_i^3\,\Delta\ln p_i/2\pi^2$ converts the number density deposited in bin $i$ back into a phase-space density. Summing over $i$, the $d_i$ reduce to unity for each event, so the choice of $a$ only controls how the total number is distributed between neighboring bins. 

The forward operator $\mathcal{G}_{Z_DZ_D\leftarrow\chi\bar\chi}$ is built by the same construction with the roles of $\chi$ and $Z_D$ exchanged, and prefactor $g_\chi^2/g_{Z_D}$; the relative factor of two deposits both outgoing dark photons.

\subsubsection{Stiffness and rate capping \label{sec:strat:hs:rate}}

For sufficiently large $\alpha_D$, dark sector collision rates can exceed the Hubble rate by many orders of magnitude, making the ODE system stiff. To manage this stiffness while preserving the physical content of the collision operator, we implement a dynamic rate capping procedure. At each time step, we estimate the rate of the $\chi\bar\chi \to Z_D Z_D$ operator as the loss rate per particle $\Gamma_{\rm HS} = |\mathcal{L}_\chi|/f_\chi$, evaluated at the peak of $p^2 f_\chi$. We then define 

\begin{equation}
s_{\rm HS} \equiv \min\left[1,\ \frac{\kappa_{\max}}{\Gamma_{\rm HS}/H}\right],
\end{equation}
where $\kappa_{\rm max}$ is the maximum allowed $\Gamma_{\rm HS}/H$ ($100$ for all results in this work), and replace $\left( -\mathcal{L}_\chi + \mathcal{G}_\chi \right) \rightarrow s_{\rm HS}(T) \left( -\mathcal{L}_\chi + \mathcal{G}_\chi \right) $. Since the gain and loss terms are scaled by the same factor, the operator's equilibrium is unchanged. 

In practice, this procedure limits the fastest dark sector relaxation rates to $\mathcal O(\kappa_{\rm max} H)$, allowing stable integration without altering the thermal history. We have verified that the final relic abundance is insensitive to $\kappa_{\rm max}$ for $\kappa_{\rm max} \gtrsim 100$.

\subsection{\label{sec:strat:elastic}Elastic DM-SM scattering}

Elastic scattering with SM particles leaves $n_\chi$ unchanged but drives $f_\chi$ toward kinetic equilibrium with the SM bath. If kinetic decoupling precedes chemical freeze-out, departures from kinetic equilibrium can affect the final relic abundance, motivating the fBE treatment. %
We include $t$-channel scattering $\chi B \to \chi B$ mediated by both neutral mass eigenstates, where $B$ runs over the SM fermions and the $W^\pm$ bosons. %

We treat the bath partners in two classes. For partners much lighter than the dark matter, the momentum transferred per collision is small compared to the $\chi$ momentum, and the collision integral reduces to a Fokker--Planck operator (Sec.~\ref{sec:strat:elastic:fp}). For partners with masses comparable to or larger than $m_\chi$, namely the $W^\pm$ and the top quark, this expansion fails, and we instead evaluate the full collision operator (Sec.~\ref{sec:strat:elastic:full}).

\subsubsection{\label{sec:strat:elastic:fp}Light scattering partners}

Species with $m_f \gtrsim T$ are Boltzmann suppressed in the bath, so the scattering rate off fermions is dominated by the relativistic component of the bath, with typical energies of order $T$. A single collision therefore transfers momentum of order $T$ to a dark matter particle carrying $p \sim \sqrt{m_\chi T}$ once it is non-relativistic. Hence, relaxing the $\chi$ momentum distribution requires of order $m_\chi/T$ collisions, and the momentum transfer rate is suppressed by this factor relative to the scattering rate.

 In this small momentum-transfer regime, the full scattering integral reduces to a differential (Fokker-Planck) operator in momentum space. Following Ref.~\cite{Binder2017}, the elastic collision term for a semi-relativistic $\chi$ distribution is: 

\begin{equation} \label{eq:fp_operator}
\begin{split}
\frac{\partial f_\chi}{\partial t}
= \frac{\gamma(T)}{2}\,
\Bigg[ \, T E\, \frac{\partial^2 f_\chi}{\partial p^2} 
+ \left( p + \frac{2 T E}{p} + \frac{T p}{E}\right)
\frac{\partial f_\chi}{\partial p}
+ 3 f_\chi \Bigg],
\end{split}
\end{equation}

where $E = \sqrt{p^2 + m_\chi^2}$ and $\gamma(T)$ is the momentum exchange rate defined below. This operator has the relativistic equilibrium distribution $f_\chi \propto e^{-E/T}$ as its fixed point: when $\chi$ is thermally distributed at the SM temperature the bracket vanishes and elastic scattering produces no net evolution, as required.

$\gamma_f(T)$ represents the thermally averaged momentum-transfer rate for a single fermion. Integrating Eq.~6 of Ref.~\cite{Binder2017} by parts, with the boundary term vanishing since $k_{\rm cm} \to 0$ at $\omega = m_f$:

\begin{equation} \label{eq:gamma_T}
\begin{split}
\gamma_f(T) = \frac{1}{48\pi^3 g_\chi\, m_\chi^3\, T}
 \!\int_{m_f}^{\infty} \!\! d\omega\;
g_{\rm FD}(\omega) \\ \big[1 - g_{\rm FD}(\omega)\big]\,
k_{\rm cm}^4(\omega)\,\langle |\mathcal{M}|^2 \rangle_{t, f},
\end{split}
\end{equation}
which is identical to the expression of Ref.~\cite{Binder2017}; the integrated form trades the derivative of the distribution for a smooth weight that is better suited to quadrature. The momentum-transfer-weighted amplitude $\langle |\mathcal{M}|^2 \rangle_{t, f}$ is provided in App.~\ref{app:elastic}, and the FD distribution $g_{\rm FD}(\omega) \equiv (e^{\omega/T} + 1)^{-1}$ is retained exactly. %

The total momentum exchange rate is obtained as the sum: 
\begin{equation} \label{eq:gamma_T_sum}
\begin{split}
\gamma(T) = 
\sum_f 2 \gamma_f(T)
\end{split}
\end{equation}
where $f$ only runs over the fermions $\{e, \mu, \tau, u, d, c, s, b, \nu_e,\nu_\mu, \nu_\tau\}$ \footnote{We treat the SM bath as free quarks and leptons at all temperatures and do not model hadronic degrees of freedom. Below the QCD crossover, $T \lesssim 150$~MeV, the physical scattering partners are hadrons rather than free quarks, so $\gamma(T)$ is not fully reliable there. This affects only our lightest $m_\chi$: $T = 150$~MeV corresponds to $x \simeq 70$ for $m_\chi = 10$~GeV, whereas for all $m_\chi > 15$~GeV, the integration terminates above the crossover (as we extend integration only to $x = 100$). The SM energy and entropy densities are taken from tabulated results which treat the crossover correctly \cite{Steigman_2012}. } and the factor of two accounts for the corresponding anti-fermions.

\subsubsection{\label{sec:strat:elastic:full}Heavy scattering partners}

For the $W^\pm$ bosons and the top quark, the momentum transferred in a single collision is comparable to the dark matter momentum itself, so the
small-transfer expansion underlying Eq.~\eqref{eq:fp_operator} is not justified.
For these partners we evaluate the full $2\to2$ collision term,
\begin{equation}
\label{eq:full_elastic}
\begin{aligned}
\frac{\partial f_\chi}{\partial t}
={}& \frac{1}{2 E\, g_\chi}
\int d\Pi_k\, d\Pi_{p'}\, d\Pi_{k'}
\\
&\times (2\pi)^4 \delta^4(p+k-p'-k')
\,|\mathcal{M}_{\chi B}|^2
\\
&\times \Bigl[
f_\chi(p')\, f_B(k') \bigl(1 \pm f_B(k)\bigr)
\\
&\qquad
- f_\chi(p)\, f_B(k) \bigl(1 \pm f_B(k')\bigr)
\Bigr].
\end{aligned}
\end{equation}
where $d\Pi_q \equiv d^3q/[(2\pi)^3\, 2E_q]$, and ${|\mathcal{M}_{\chi B}|^2}$ is summed over all spins, polarizations, and colors, $f_B$ is the equilibrium BE ($W^\pm$) or FD (top) distribution at the SM temperature, and the upper (lower) sign applies to bosons (fermions). We sum over $W^+$ and $W^-$, and over $t$ and $\bar t$. The $\chi W$ amplitude follows from the annihilation amplitude by crossing, and we provide the matrix elements for both processes in Sec.~\ref{app:W_processes}. 

Since the bath is held in equilibrium, Eq.~\eqref{eq:full_elastic} is linear in $f_\chi$, and at each temperature it reduces to a matrix acting on the binned distribution. We discretize it with the same event-based quadrature as the gain operator for dark sector annihilation; see Sec.~\ref{sec:strat:HS} for details. 

For the heaviest dark matter masses in our range, $W^\pm$ and the top together account for roughly $10-20\%$ of the total momentum exchange near $T \sim 100$--$150$~GeV. For lighter $m_\chi$, the contribution is typically less than $ 1\%$ of the total scattering rate (see the bottom panels of Fig.~\ref{fig:yields_benchmark_fin} and Fig.~\ref{fig:yields_benchmark_fout}) and is confined to the earliest part of the evolution before the heavy targets become Boltzmann suppressed.

\subsection{\label{sec:strat:darkcompton}Dark Compton scattering}

Dark Compton scattering is an elastic $2\to2$ process that conserves the number of each dark-sector species separately while redistributing momentum between them. %
Unlike scattering off of SM particles (see Sec.~\ref{sec:strat:elastic}), however, the scattering partner $Z_D$ is itself out of equilibrium and is evolved explicitly, so the operator must be constructed as a genuine $2\to2$ redistribution in momentum space. 

We write the collision operator in gain--loss form for each species
\begin{equation}
\frac{\partial f_a}{\partial t}
= -\mathcal{L}_a[f_\chi,f_{Z_D}] + \mathcal{G}_a[f_\chi,f_{Z_D}],
\qquad a\in\{\chi,Z_D\},
\end{equation}
with $\int d^3p\,(\partial f_a/\partial t)=0$ by construction. 

The kernel is built from the full matrix element $|\mathcal{M}|^2(s,t)$ (provided in App.~\ref{app:darkcompton}) and
\begin{equation}
\begin{aligned}
\sigma(s) &= \frac{1}{16\pi\,\lambda(s,m_\chi^2,m_{Z_D}^2)}
\int_{t_{\min}}^{0} dt\,|\mathcal{M}|^2(s,t),\\
t_{\min} &= -\frac{\lambda(s,m_\chi^2,m_{Z_D}^2)}{s}.
\end{aligned}
\end{equation}

In practice, this operator uses the same numerical backbone as the dark sector annihilation operator detailed in Sec.~\ref{sec:strat:HS:gain}. The practical difference is bookkeeping: the dark Compton deposits scattering weight into coupled $\chi$ and $Z_D$ momentum bins while enforcing separate number conservation for each species. For large $\alpha_D$, this operator can also be stiff, so we apply the same dynamic rate-capping strategy used for dark sector annihilation (see Sec.~\ref{sec:strat:hs:rate}).

\section{\label{sec:solutions} Numerical solutions}

We now present the relic abundance predictions obtained with the methods of Sec.~\ref{sec:strat}. After describing the numerical setup and initial conditions, we map the relic abundance contours across the $(\alpha_D, \epsilon)$ plane and identify the production mechanisms operating along them, then compare the successive levels of approximation.

\begin{figure}
    \centering
    \includegraphics[width=1.05\linewidth]{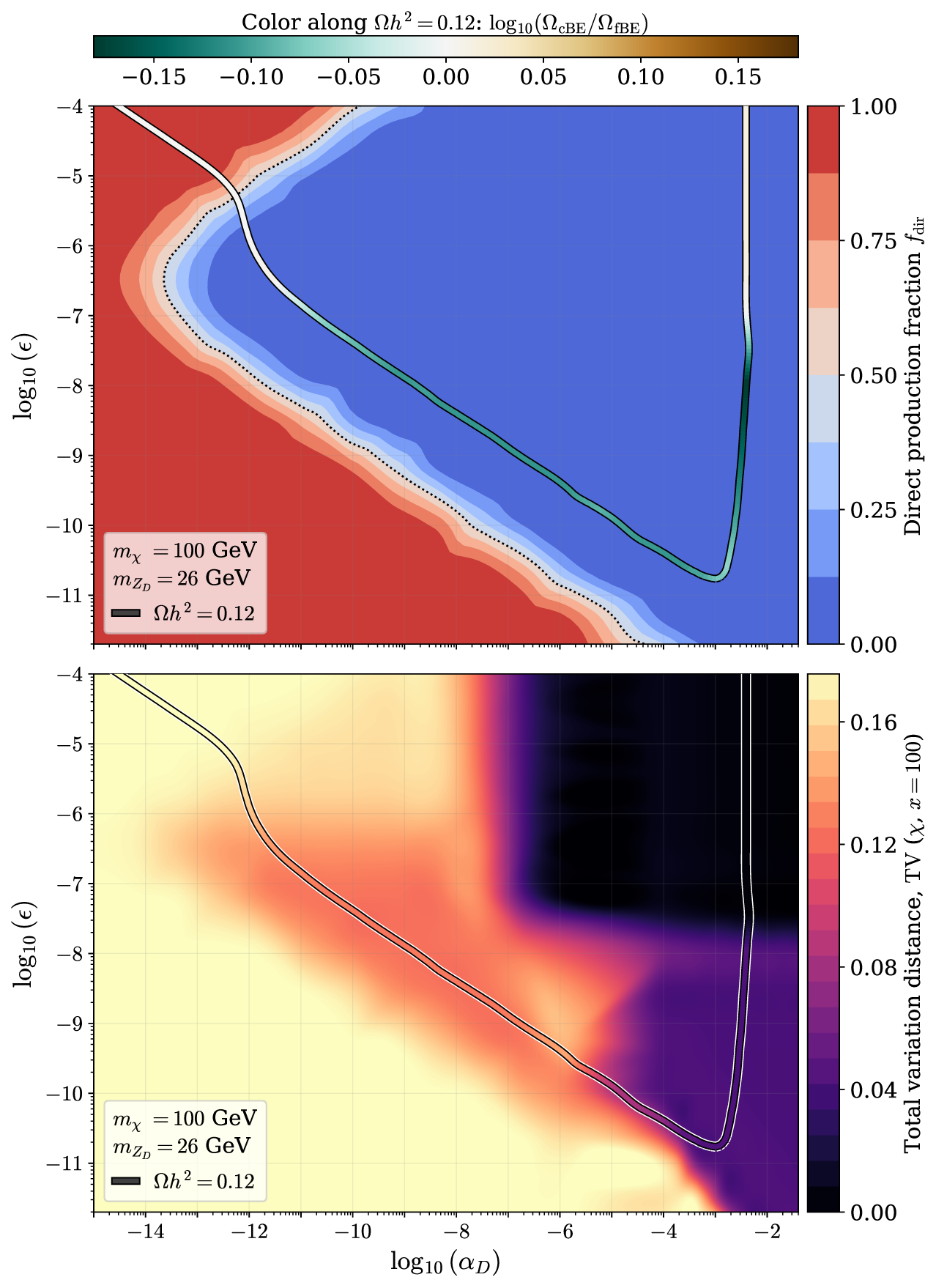}
    \caption{
\textbf{Top}: Direct versus sequential production regime map and cBE/fBE relic-abundance discrepancy in the $(\alpha_D, \epsilon)$ plane, for $m_\chi = $\,100\,GeV and $m_{Z_D} = $\,26\,GeV. %
The background heatmap shows the direct-production fraction $f_{\rm dir}$: the fraction of the total $\chi\bar\chi$ production rate arising from the direct channel $f\bar f \to \chi\bar\chi$ relative to the sequential channel which consists of inverse decays $f\bar{f} \to Z_D$ followed by $Z_D Z_D \to \chi\bar\chi$. $f_{\rm dir}=1$ (red) corresponds to purely direct production and $f_{\rm dir}=0$ (blue) to purely sequential production.
The thick contour traces the observed relic-abundance target $\Omega h^2 = 0.12$, computed with the full fBE treatment. Its color encodes the discrepancy $\log_{10}(\Omega_{\rm cBE} / \Omega_{\rm fBE} )$ between this fBE result and the abundance obtained from the two-moment Boltzmann-equation (cBE) treatment. Brown shading indicates the cBE treatment over-predicts the relic abundance relative to the fBE result, while green shading indicates under-prediction.
\textbf{Bottom}: Non-thermality of the final phase-space distribution $f_\chi$ (at $x = 100$) across the same plane, quantified by the total variation (TV) distance as defined in Sec.~\ref{sec:solutions:comparison}. 
}
    \label{fig:production_regime}
\end{figure}
\subsection{\label{sec:solutions:setup} Setup and initial conditions}
We initialize the dark sector as empty, with $f_\chi(p) = f_{Z_D}(p) = 0$. In the freeze-out regime, this choice is inconsequential: the large reaction rates rapidly drive the dark sector to chemical equilibrium, erasing memory of the initial conditions. %
In the freeze-in regime, a negligible initial dark-sector abundance is a standard assumption, requiring reheating to populate the SM sector preferentially over the dark sector \cite{Hall_2010}. This is generically realized when the inflaton couples directly to SM fields but has no renormalizable coupling to the dark sector \cite{Clery:2026fhj, Adshead_2016}. 

We begin the integration at $T_0 = 150$~GeV, below the electroweak crossover \cite{D_Onofrio_2014}, so that the broken phase treatment of Sec.~\ref{sec:model} applies throughout. We discuss the choice of initial temperature in App.~\ref{app:initial_temp_sensitivity}, where we have verified that raising $T_0$ changes the final yield by less than $\sim 7\%$ at our most UV-sensitive benchmark. Above the EW crossover, the dark photon mixes with $B_\mu$ rather than $A_\mu$, and the SM fermions are massless, so a treatment of that regime would require the symmetric phase couplings \cite{Heeba:2019jho}. 

The integration extends to $x \equiv m_\chi/T = 100$ for all parameter points, spanning the full range from when $\chi$ is relativistic to well after the relic density stabilizes. We have verified that extending to larger $x$ has negligible effect on the final yield. Assuming $f_\chi = f_{\bar{\chi}}$, we evolve only the $\chi$ distribution explicitly, with total DM yield $Y_{\rm DM} = 2 Y_{\rm \chi }$. The dark photons decay long before the present epoch, so the relic density consists entirely of $\chi$ and $\bar\chi$. We compare this density with the Planck measurement: $\Omega h^2 = 0.120 \pm 0.001$ \cite{Planck:2018vyg}.

\subsection{\label{sec:solutions:contours} Relic abundance contours}
In Fig.~\ref{fig:contour}, we show the combinations of $\alpha_D$ and $\epsilon$ that reproduce the observed relic abundance for three values of $m_\chi$ between 10 and 100~GeV. In each panel the six contours correspond to the same set of mass ratios, $r \equiv m_{Z_D}/m_\chi = 0.1,\,0.26,\,0.42,\,0.58,\,
0.74,\,0.90$, so that a comparison between panels isolates the dependence on the overall mass scale. The contour structure is qualitatively similar for most masses, confirming that $m_\chi$ sets the overall energy scale without altering the available production regimes. All the contours in this section are computed with vacuum couplings; we show how the in-medium corrections affect the results in Fig.~\ref{fig:contour_shift_inmedium}, and discuss this comparison further in App.~\ref{app:in-medium:results}.  

\subsubsection{Freeze-in \label{sec:solutions:contours:fin}}
At the lowest $\alpha_D$, direct freeze-in from the SM bath dominates $\chi$ production, as described in Sec.~\ref{sec:dynamics}. This corresponds to the region with $f_{\rm dir}\simeq1$ in  Fig.~\ref{fig:production_regime}, where $f\bar f\to\chi\bar\chi$ generates the entire $\chi$ population. %
Since the production cross section scales as $\epsilon^2\alpha_D$, the observed relic abundance fixes the combination $u\equiv\epsilon^2\alpha_D$ to an approximately constant value $u_\star$ along this branch. The contours therefore follow $\log\epsilon=-\tfrac12\log\alpha_D+\tfrac12\log u_\star$. The value of $u_\star$ is primarily controlled by $m_\chi$; $m_{Z_D}$ enters only through the propagator, with a fairly mild dependence. For $r \equiv m_{Z_D} / m_\chi = 0.9$, we find $u_\star = 1.9 \times 10^{-24}$ for $m_\chi = 10$~GeV,  $9.1 \times 10^{-24}$ for $m_\chi = 50$~GeV, and $2.4 \times 10^{-23}$ for $m_\chi = 100$~GeV. 

As $\alpha_D$ increases, $Z_D Z_D \to \chi \bar{\chi}$ becomes efficient, yielding the sequential freeze-in regime (see Sec.~\ref{sec:dynamics}). 
The transition appears in Fig.~\ref{fig:contour} as a steep, nearly vertical segment at fixed $\alpha_D$ (e.g. $\alpha_D \simeq  10^{-12}$ for $m_\chi = 100$~GeV). 
This feature corresponds to the turnover visible in Fig.~\ref{fig:production_regime} where $f_{\rm dir}$ falls to zero. For $\epsilon$ above the drop, inverse decays are fast enough to bring $Z_D$ into equilibrium with the SM bath, so $n_{Z_D} = n_{Z_D}^{\rm eq}$ independently of $\epsilon$ and the sequential production scales as $\alpha_D^2$ alone. The drop terminates at the value of $\epsilon$ below which the dark photons no longer equilibrate; there $n_{Z_D} \propto \epsilon^2$ is restored and the contour resumes slope $-\tfrac12$. %

It is at this transition that the contours first separate by $m_{Z_D}$, with heavier dark photons reproducing the observed abundance at systematically lower $\epsilon$ throughout the sequential branch.  This ordering reflects the mass dependence of both mediator production and the subsequent conversion $Z_DZ_D\to\chi\bar\chi$. A relevant kinematic scale is the minimum kinetic energy per mediator in the pair's center-of-mass frame $m_\chi-m_{Z_D}$, which decreases as $m_{Z_D}$ approaches $m_\chi$. When mediator depletion and reverse reactions are negligible, the subsequent production rate through $Z_DZ_D\to\chi\bar\chi$ scales as $n_{Z_D}^2\alpha_D^2$, giving $Y_\chi\propto\epsilon^4\alpha_D^2$. This accounts for the approximately parallel sequential branches, while their non-uniform separation reflects the remaining mass dependence of the production rates.

The $m_{Z_D} = 90$~GeV contour in the lower panel breaks the regular spacing, lying more than one decade in $\epsilon$ below the $74$~GeV contour. The corresponding curve in the upper panel, $m_{Z_D} = 9$~GeV at the same mass ratio, shows no such behavior. This arises from a near-degeneracy of the dark photon with the $Z$: for $m_{Z_D} \to m_Z$ the mass mixing is resonantly enhanced (see Sec.~\ref{sec:model}), so that an $\mathcal{O}(10)$ enhancement of the effective coupling to the SM at $m_{Z_D} =
90$~GeV permits a correspondingly smaller $\epsilon$ to populate the dark photon bath.

\subsubsection{Depletion and secluded freeze-out \label{sec:solutions:contours:fout}}

At sufficiently large $\alpha_D$, the reverse process $ \chi \bar{\chi} \to Z_D Z_D$ becomes fast enough to significantly deplete the $\chi$ abundance, requiring increased SM injection to replenish it. This produces the turn-over at high $\alpha_D$ (i.e. at $\alpha_D \sim 10^{-3}$ for $m_\chi = 100$ GeV). Near the turnover the contour is not single-valued in $\epsilon$: the $m_{Z_D}/m_\chi = 0.9$ curves in particular trace a pronounced nose extending to larger $\alpha_D$ than the thermal value. In this regime, the dark sector is populated efficiently by freeze-in, but $Z_D$ decays only become efficient ($\Gamma_{Z_D} \langle m_{Z_D}/E\rangle \gtrsim H$) after the $Z_D$ has become non-relativistic; the $Z_D$ population is therefore temporarily trapped above its equilibrium abundance. Because $\chi\bar\chi \leftrightarrow Z_D Z_D$ keeps the two species in chemical equilibrium, annihilation does not drive $\chi$ towards $n_\chi^{\rm eq}$ but towards
\begin{equation}
  n_\chi^{\rm target} 
  \propto n_{Z_D}\,
  e^{-(m_\chi - m_{Z_D})/T_D},
\end{equation}
so the $Z_D$ overabundance raises the target $n_\chi$. At fixed $\alpha_D$, $\chi$ then departs from this abundance at a higher yield, and a larger annihilation cross section, i.e.\ larger $\alpha_D$, is needed to reproduce the observed relic density. For smaller mass splittings between $m_{Z_D}$ and $m_\chi$, the exponential suppression of $n_\chi^{\rm target}$ is weaker, which explains why the nose is most pronounced for near-degenerate masses $(r = 0.9)$. The mechanism here is closely related to co-decaying dark matter \cite{Dror:2016rxc}, in which the relic abundance is likewise controlled by a near-degenerate partner whose abundance departs from equilibrium.

For larger $\epsilon$, the dark sector equilibrates with the SM before the DM freezes out via $\chi \bar{\chi} \to Z_D Z_D$, giving secluded freeze-out as described in Sec.~\ref{sec:dynamics}.  Here, $\alpha_D$ alone sets the relic abundance and the contours become nearly vertical. The $m_{Z_D}$ dependence is weaker than on the sequential branch, but it is not absent: the vertical branches remain ordered, with heavier dark photons freezing out at larger $\alpha_D$, since the closing phase space for $\chi\bar\chi \to Z_D Z_D$ as $m_{Z_D} \to m_\chi$ must be compensated by a larger coupling. The shift between panels tracks the expected freeze-out scaling. The relic condition fixes $\langle\sigma v\rangle \sim \alpha_D^2/m_\chi^2$, so the required coupling grows as $\alpha_D \propto m_\chi$; the decade separating the $m_\chi = 10$ and $100$ GeV branches is consistent with the corresponding factor of ten in mass. 

In principle, for higher $\epsilon$ we would recover the standard WIMP freeze-out where $\chi$ freezes out via $\chi \bar{\chi} \to f \bar{f}$ (regime~Vb of \cite{Hambye_2019}); this lies above the range of $\epsilon$ considered here. 

\subsection{\label{sec:solutions:comparison} Comparison to integrated approaches}

To assess the approximations discussed in Sec.~\ref{sec:levels}, we compare the two-moment cBE solutions (see App.~\ref{app:cBE}) with our phase-space results. We begin with two representative benchmarks, one in the freeze-in regime and one in the freeze-out regime.

The top panel of Fig.~\ref{fig:yields_benchmark_fin} compares the yield evolution obtained from the fBE and cBE at a representative freeze-in point. The cBE slightly underestimates the early production of both $\chi$ and $Z_D$, but the final abundances agree within $2\%$. This agreement does not, however, establish the validity of the thermal-shape ansatz: the dark-sector interaction rates remain below the Hubble rate throughout the evolution (bottom panel), and the phase-space distributions exhibit substantial departures from thermal shapes.

These departures are illustrated in Fig.~\ref{fig:thermality_benchmark_freezein}, which shows the distributions at several epochs, together with the effective temperatures and kurtosis ratios relative to Maxwell--Boltzmann distributions matched to the same number density and mean energy. The two species have similar effective temperatures, both remaining colder than $\sim 0.8 \ T_{\rm SM}$ throughout the evolution. Both distributions remain strongly non-thermal, with elevated kurtosis (i.e. heavier tails) relative to their matched Maxwell--Boltzmann references.

Fig.~\ref{fig:yields_benchmark_fout} shows the same comparison at a representative freeze-out point. The two methods differ slightly at very early times $(x < 1)$ but quickly converge, both freezing out around $x\sim20$ with final abundances that agree within $1\%$. In this case, the phase-space distributions shown in Fig.~\ref{fig:thermality_benchmark_freezeout} support the thermal-shape ansatz: both species approach Maxwell--Boltzmann distributions at $T_{\rm SM}$ around $x\sim3$, with the kurtosis ratios consistent with unity. Dark-sector interactions remain efficient until freeze-out (bottom panel of Fig.~\ref{fig:yields_benchmark_fout}), while rapid dark-photon decays and inverse decays maintain thermal contact with the SM bath.

To extend the comparison across parameter space, we compute cBE solutions at $(\alpha_D,\epsilon)$ pairs along the relic contour for $m_\chi = 100$~GeV and $m_{Z_D} = 26$~GeV. The top panel of Fig.~\ref{fig:production_regime} shows the ratio of the resulting relic abundances. The two treatments agree to better than $5\%$ for all $\epsilon \gtrsim 10^{-7}$, both in the direct freeze-in regime (lowest $\alpha_D$) and the freeze-out regime (highest $\alpha_D$). Along the sequential freeze-in branch (intermediate $\alpha_D$), cBE under-predicts by $\sim15$--$20\%$; the largest differences are concentrated near the turn-over from freeze-in to freeze-out ($\alpha_D\sim 3\times 10^{-3}$ and $\epsilon\lesssim10^{-7}$), where the cBE underpredicts the abundance by up to $30\%$.

The bottom panel characterizes the shape of the $\chi$ distribution at the end of the integration ($x=100$), using its total variation distance from a Maxwell--Boltzmann distribution, defined as: \begin{equation}
    \mathrm{TV} = \frac{g_\chi}{2 n_\chi} \int \frac{d^3p}{(2\pi)^3}\,\bigl\lvert f_\chi(p) - f_\chi^{\rm MB}(p) \bigr \rvert,
\end{equation}
where $f_\chi^{\rm MB}$ is the MB distribution matched to the same number density $n_\chi$ and the mean energy $\langle E \rangle$ as the evolved $f_\chi$. $\rm{TV} = 0$ indicates that the distribution coincides with its matched MB reference.

Along the relic contour, points with $\alpha_D>10^{-4}$ have total variation distances below $5\%$, whereas those on the freeze-in branch reach approximately $15$--$20\%$. The deviation is carried by the high-momentum tail, with the kurtosis ratio $K$ defined in  Fig.~\ref{fig:thermality_benchmark_freezein} exceeding one everywhere along the freeze-in contour. Thus, substantial departures from a thermal shape can persist even where the final abundances agree closely. This endpoint diagnostic describes the surviving distribution (which has potentially observable consequences, as we discuss in Sec.~\ref{sec:exp:structure-formation}); the accuracy of the relic-abundance calculation instead depends on how departures from the assumed distributions affect reaction rates throughout the evolution.

To understand why the two methods agree even for nonthermal  distributions, we distinguish processes that depend on the dark-sector momentum distributions from those that do not. In the direct freeze-in regime, $\chi$ production is dominated by $f\bar f \to \chi\bar\chi$. With negligible back-reaction the production is independent of $f_\chi$,
\begin{equation}
  \frac{\partial f_\chi}{\partial t} \simeq C_{\rm gain}[f_{\rm SM}],
\end{equation}
so the right-hand side depends only on the thermal SM distributions and integrating over momentum recovers the number-density equation exactly. Although the fBE solution for $f_\chi$ is strongly non-thermal, it does not enter the production rate directly.

In sequential freeze-in, production instead proceeds through $Z_DZ_D\to\chi\bar\chi$, making the yield sensitive to the mediator distribution. Inverse decays from the SM bath inject a nonthermal spectrum, and the resulting departures from the MB ansatz can affect the integrated production rate. The cBE includes the number and energy injected by the SM bath, but approximates the subsequent conversion rate using thermal distributions at a common dark-sector temperature. The generally good agreement in this regime shows that this approximation captures the overall production reasonably well. The discrepancy grows toward larger $\alpha_D$, as back-reactions become increasingly important and the final abundance becomes sensitive to the $\chi$ distribution. 

The largest discrepancy occurs near the transition from freeze-in to freeze-out. Around $\alpha_D \sim 3 \times 10^{-3}$, annihilation through $\chi\bar\chi \to Z_D Z_D$ becomes efficient enough to appreciably deplete the $\chi$ population, so the final abundance depends on the balance between production and depletion. The cBE then overestimates the annihilation rate relative to the depleted high-momentum tail of the true distribution, and therefore underpredicts the surviving abundance. Here, the maximum discrepancy reaches $\sim 30\%$, as shown in the lower right corner of Fig.~\ref{fig:production_regime}.

Along the secluded freeze-out branch ($\epsilon \gtrsim 10^{-7}$), the discrepancy falls below $5\%$. Here, elastic scattering is efficient enough to enforce genuinely thermal dark-sector distributions, so the cBE ansatz is accurate. Hence, the largest differences between the methods are concentrated in the transitional region, where the dark sector is neither thermalized nor decoupled from its own depletion.  

We repeat this comparison for the relic contours obtained with in-medium corrections (see App.~\ref{app:in-medium}), though we do not show the figure explicitly. As discussed in App.~\ref{app:in-medium}, the resonance contribution does generate significant non-thermality relative to the vacuum solutions, especially along the sequential freeze-in branch; however, this does not meaningfully change the results of the cBE vs fBE comparison.

\section{\label{sec:experiment} Experimental constraints}

The dark photon portal is the target of an extensive experimental program. It is instructive to place our cosmologically-compatible parameter space within this landscape. Because we consider the mass hierarchy $m_\chi > m_{Z_D}$, the dark photon decays exclusively to SM final states; the invisible channel $Z_D \to \chi\bar\chi$ is kinematically forbidden. The relevant constraints are therefore those on visibly decaying dark photons. 

\subsection{Collider and fixed-target searches}

For dark photon masses in our range of interest ($1$--$90$~GeV), the leading laboratory constraints come from resonant dilepton searches. Below $\sim 10$~GeV, $B$-factory searches at BaBar \cite{BaBar:2014zli} constrain the kinetic mixing to $\epsilon \lesssim 10^{-3}$. Above $\sim 10$~GeV, the strongest bounds come from the inclusive dimuon searches at LHCb \cite{LHCb:2017trq}. These prompt searches exclude kinetic mixings above $\epsilon \sim 10^{-3}$ across essentially our entire mass range \cite{Graham_2021, batell2022exploringdarksectorportals}. We do not explicitly evolve points with such high $\epsilon$, as we are primarily interested in cases of freeze-in and secluded freeze-out. 

\subsection{Beam-dump searches \label{sec:exp:beam-dump}}
Along the freeze-in branch, the relic abundance requires $\epsilon \sim 10^{-13}$--$10^{-5}$, placing it orders of magnitude below the reach of collider searches. At such small couplings the dark photon is long-lived, so the relevant probes become proton beam-dump and fixed-target experiments searching for displaced $Z_D \to \ell^+\ell^-$ vertices. %
Existing constraints from CHARM, $\nu$-Cal, and electron beam dumps all constrain only sub-GeV dark photons \cite{Graham_2021, batell2022exploringdarksectorportals}, outside the range considered in this work ($m_{Z_D} \geq 1$ GeV). For the multi-GeV masses that dominate our parameter space, the production rates at these facilities fall off steeply, and essentially the entire small-coupling region relevant for our relic contour lies beyond the reach of both current and projected experiments. Only the lightest end of our mass range ($m_{Z_D} \sim 1$--$2$~GeV) approaches the projected sensitivities of DarkQuest and SHiP \cite{apyan2022darkquestdarksectorupgrade, zhou2024longlivedvectorselectromagneticcascades, alenezi2026discoveryprospectsminimaldark}. For both these experiments, in our mass range of interest the relevant constraints apply to low $\epsilon$ ($\lesssim 10^{-7}$), consistent with the freeze-in regime.

\subsection{CMB constraints \label{sec:exp:cmb}}

Dark matter annihilation during recombination injects energy into the photon-baryon plasma, modifying the ionization history and leaving an imprint on the CMB temperature and polarization power spectra. %
The effect is typically parameterized by the annihilation parameter $p_{\rm ann}$, on which Planck sets the upper limit \cite{Planck:2018vyg}: 
\begin{equation}
    p_{\rm ann}
    < 3.2 \times 10^{-28}~{\rm cm}^3\,{\rm s}^{-1}\,{\rm GeV}^{-1},
\label{eq:pann_bound}
\end{equation}

This bound is quoted for self-conjugate dark matter, for which the annihilation rate density is  $\tfrac{1}{2}n_\chi^2\langle\sigma v\rangle$. Since $\chi$ is a Dirac fermion, only $\chi \bar\chi$ pairs annihilate, and for a symmetric relic $n_\chi = n_{\bar \chi} = n_{\rm DM}/2$. The pair density is then $n_\chi n_{\bar\chi} = \tfrac{1}{4}n_{\rm DM}^2$, and at fixed $\rho_{\rm DM}$ the energy injected is smaller by a factor of two than in the self-conjugate case. Hence we carry this factor explicitly:

\begin{equation}
    p_{\rm ann} \equiv \frac{1}{2}\, f_{\rm eff} \frac{S_0\langle \sigma v \rangle}{m_\chi},
\label{eq:pann}
\end{equation}

where $f_{\rm eff}$ is the fraction of the annihilation energy deposited into the plasma~\cite{Slatyer_2016} and $S_0$ is the Sommerfeld enhancement factor. 
Because the relevant annihilation $\chi\bar\chi \to Z_D Z_D$ proceeds entirely within the dark sector, $\langle\sigma v\rangle$ is controlled by $\alpha_D$ alone and is independent of $\epsilon$. To zeroth order in the DM velocity \cite{Fitzpatrick_2022},
\begin{equation}
    \langle \sigma v \rangle_0 = \frac{4\pi\alpha_D^2}{m_\chi^2}\,
    \frac{\left(1 - r^2\right)^{3/2}}{\left(2 - r^2\right)^{2}},
    \qquad r \equiv \frac{m_{Z_D}}{m_\chi}.
    \label{eq:sigmav0}
\end{equation}

Sommerfeld enhancement can become important at low velocities when $m_{Z_D}\lesssim \alpha_D m_\chi$ \cite{Feng_2010}. For the mass ratios considered here, \(m_{Z_D}/m_\chi \gtrsim 0.1\), we have verified using the Hulth\'en potential approximation \cite{Cassel_2010} that $S_0 \simeq 1$ throughout our parameter space.

The efficiency factor is obtained by weighting the per-channel deposition efficiencies by the dark photon branching fractions,
\begin{equation}
\begin{aligned}
f_{\rm eff}
={}& \sum_{\ell} \mathrm{Br}(Z_D \to \ell\bar{\ell})\,
f_{\rm eff}^{VV \to 4\ell}(m_\chi)
\\
&+ \sum_{X \neq \ell} \mathrm{Br}(Z_D \to X\bar{X})\,
f_{\rm eff}^{XX}\!\left(\frac{m_\chi}{2}\right),
\end{aligned}
\label{eq:feff}
\end{equation}
following Ref.~\cite{alenezi2026discoveryprospectsminimaldark}. We use the $f_{\rm eff}$ factors from Ref.~\cite{Slatyer_2016} and calculate the branching ratios from the decay widths given in App.~\ref{app:Adecay}.

\begin{figure}
    \centering
    \includegraphics[width=1.04\linewidth]{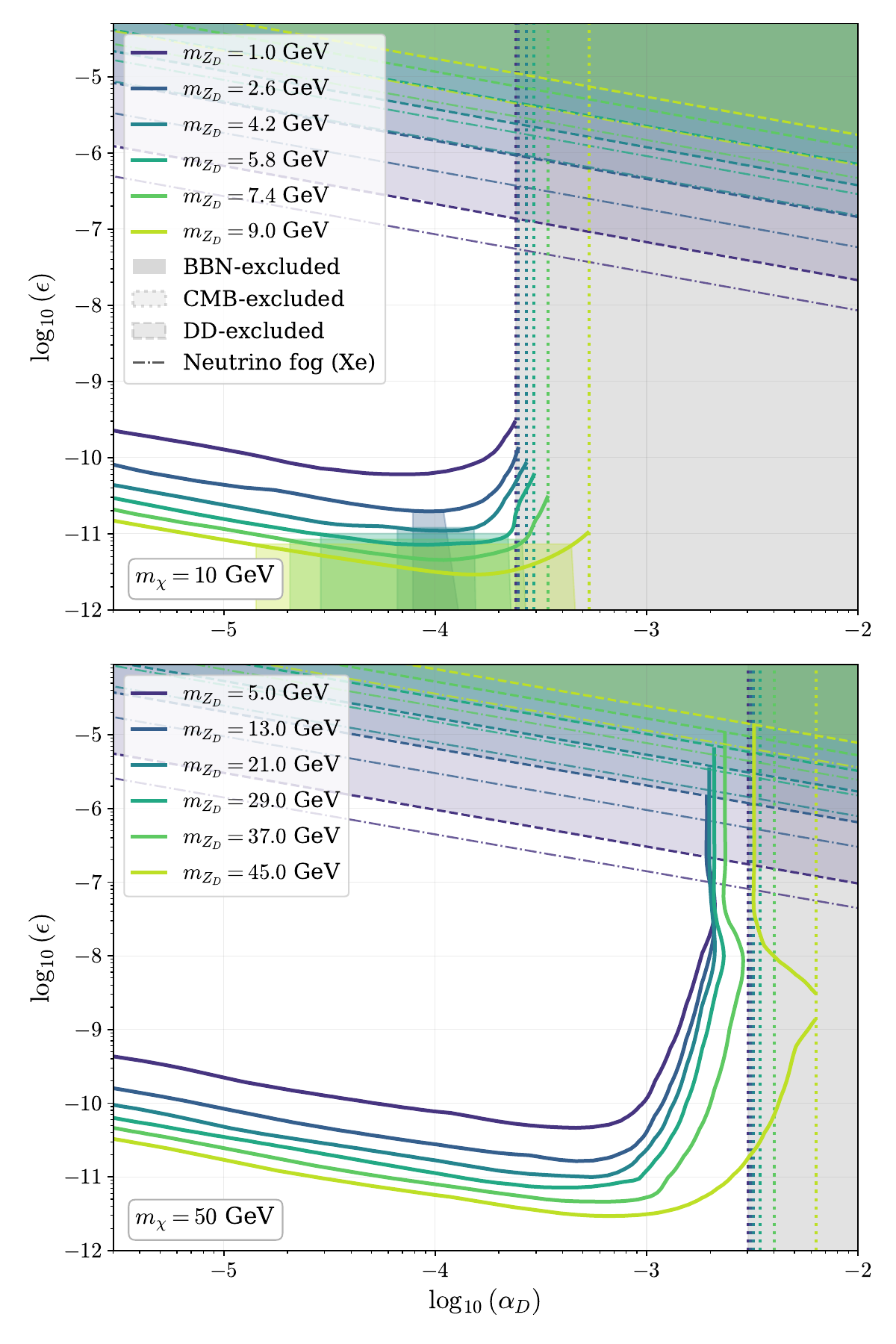}
    \caption{Constraints in the $(\alpha_D,\epsilon)$ plane for two benchmark masses: $m_\chi=10\,\mathrm{GeV}$ (top) and $m_\chi=50\,\mathrm{GeV}$ (bottom), with $m_{Z_D}/m_\chi \in \{0.1, 0.26, 0.42, 0.58, 0.74, 0.9\}$. %
    Solid colored curves show the relic-density contour $\Omega h^2=0.12$, masked in regions excluded by direct detection or CMB limits. Dashed curves and matching shaded regions show exclusion from the LZ spin-independent bound, and dotted vertical lines mark the CMB upper limit $\alpha_D^{\max}(m_{Z_D})$. %
    The gray-shaded region on the right of each panel corresponds to $\alpha_D>\min\!\left[\alpha_D^{\max}(m_{Z_D})\right]$ for the set of mediator masses shown. Dash-dotted curves indicate the neutrino-fog limit for xenon. %
    The shaded bands indicate regions excluded by BBN, with bounds taken from Ref.~\cite{Berger_2016}.
    }
\label{fig:constraints}
\end{figure}

Since the injected energy is insensitive to $\epsilon$, the exclusion is a vertical boundary in the $(\alpha_D,\epsilon)$ plane, with all $\alpha_D > \alpha_D^{\max}$ excluded. Combining Eqs.~\eqref{eq:pann} and~\eqref{eq:sigmav0}, we find that $ \alpha_D^{\max} \propto m_\chi^{3/2}$ such that the constraint weakens with increasing $m_\chi$.
We find that the freeze-out branch is excluded by the CMB bound for $m_\chi \leq 12$~GeV at all mediator masses. At $m_\chi = 20$~GeV, it survives for mass ratios larger than $r = 0.58$, and for $m_\chi \gtrsim 25$~GeV the CMB imposes no constraint on freeze-out. We note that even when pure freeze-out is allowed, the CMB can still impose some constraint on the transitional regime, which can reach $\alpha_D$ above the thermal relic value, as we discuss in Sec.~\ref{sec:solutions:contours:fout}. For instance, as shown in Fig.~\ref{fig:constraints}, the CMB excludes some of the transitional regime for  $m_{\chi} = 50$~GeV and $m_{Z_D} = 45$~GeV.
These trends (e.g., strongest constraints at low $m_\chi$, weakening as $m_{Z_D} \to m_\chi$) are consistent with previous analyses~\cite{Hu:2025thq, alenezi2026discoveryprospectsminimaldark}.

\begin{figure}
    \centering
    \includegraphics[width=1.046\linewidth]{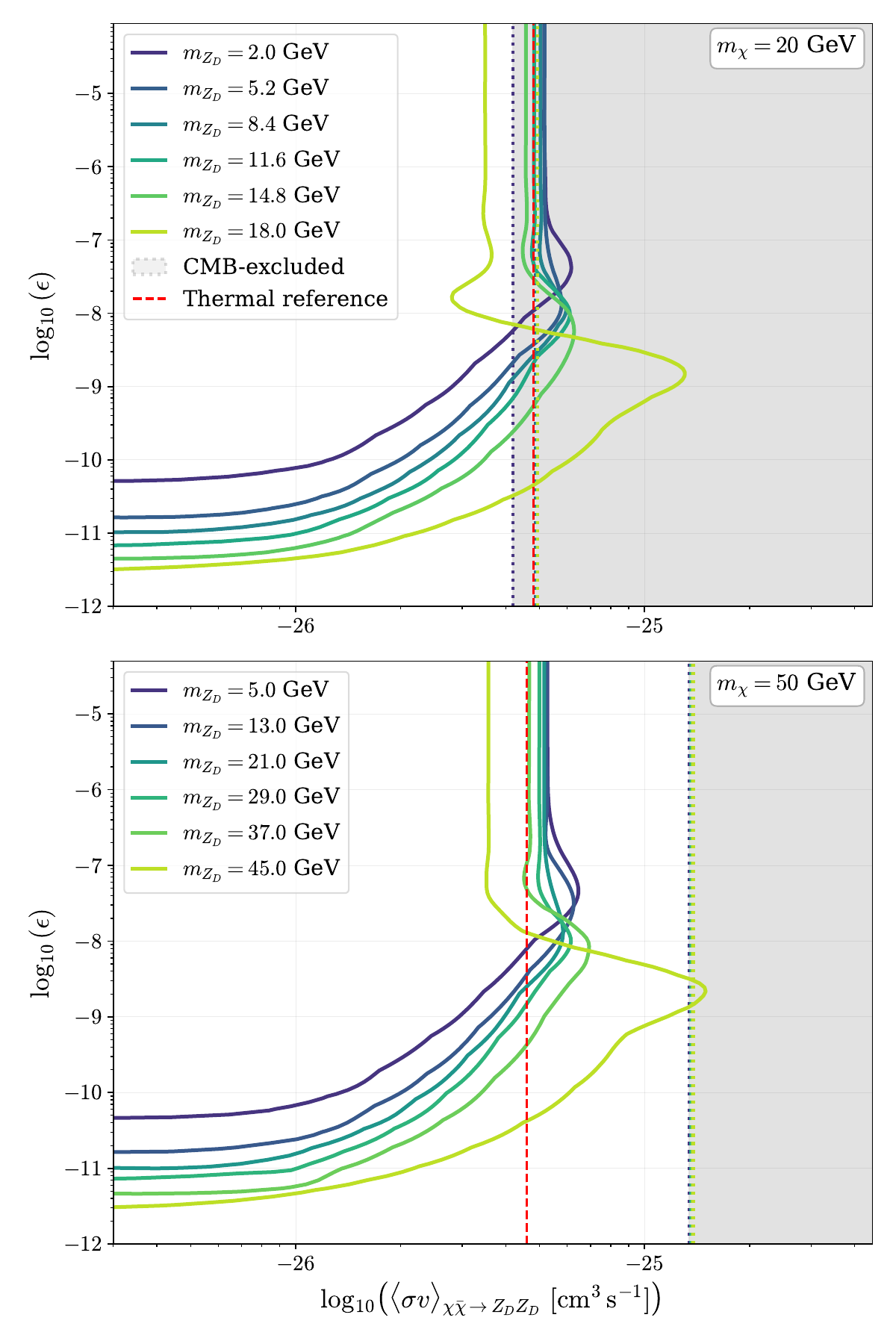}
    \caption{Constraints in the $(\langle\sigma v\rangle_{\chi\bar\chi\to Z_DZ_D},\,\epsilon)$ plane for benchmark masses $m_\chi = 20\,\mathrm{GeV}$ (top) and $m_\chi = 50\,\mathrm{GeV}$ (bottom), with $m_{Z_D}/m_\chi \in \{0.1, 0.26, 0.42, 0.58, 0.74, 0.9\}$. The annihilation cross section $\langle\sigma v\rangle_{\chi \bar\chi \to Z_D Z_D}$ is evaluated in the threshold limit ($v\to0$), appropriate since the dark-photon lifetimes considered here are all sub-second and decays are effectively prompt today. Solid curves show the relic-density contour $\Omega h^2 = 0.12$ for each $m_{Z_D}$; the correspondingly colored vertical lines mark the CMB-excluded range $\alpha_D > \alpha_D^{\max}(m_{Z_D})$ (same bounds as Fig.~\ref{fig:constraints}). The red dashed vertical line shows the canonical thermal-relic cross section from Ref.~\cite{Steigman_2012}.}

        \label{fig:sigmav_constraints}
\end{figure}

Other indirect detection bounds may also be relevant to the freeze-out branch; in particular there are limits from dwarf galaxies that are generally more constraining than the CMB in the mass range of interest for this study (e.g.~\cite{McDaniel:2023bju,Circiello:2026inp}). Previous analyses of similar vector-portal models (e.g.~\cite{Hooper:2019xss}) have shown that the dwarf limits for annihilation through dark photons are comparable to the standard thermal relic cross section, and hence comparable to our cross sections in the secluded freeze-out regime. Similarly, requiring a good fit to the GCE would also constrain our parameter space. Because there are substantial uncertainties in both the cross section required to fit the GCE (see e.g.~\cite{DiMauro:2026fnp} for a recent re-analysis and summary of variation in older analyses) and the dwarf limits (e.g.~\cite{Raman:2026zbr}), we leave a detailed analysis of these constraints and possible signals to future work. However, as a general statement, we note that along the freeze-out branch, the correct relic abundance can be obtained with present-day annihilation cross sections either modestly above or modestly below the standard thermal value, as we show in Fig.~\ref{fig:sigmav_constraints}; the latter region may help fit the GCE while accommodating limits from dwarf galaxies.

\subsection{Direct detection constraints \label{sec:exp:direct-detection}}
Dark matter scatters coherently off nuclei through $t$-channel exchange of both $Z$ and $Z_D$. In the no-recoil limit, the corresponding spin-independent per-nucleon cross section for a target with atomic number $Z_N$ and mass number $A_N$ is \cite{Hu:2025thq}: 
\begin{equation}
\begin{aligned}
\sigma_N
={}&
\frac{\mu_{\chi N}^2}{\pi}
\Bigg[
\sum_{B=Z,Z_D}
\frac{g_{B \chi}}{m_B^2}
\frac{1}{A_N}
\Bigl\{
Z_N(2V_{Bu}+V_{Bd})
\\[-2pt]
&\hspace{1.7cm}
+(A_N-Z_N)(V_{Bu}+2V_{Bd})
\Bigr\}
\Bigg]^2 .
\end{aligned}
\label{eq:sigmaN}
\end{equation}
where $\mu_{\chi N}=m_\chi m_N/(m_\chi+m_N)$ is the reduced mass, and $V_{Bq} \equiv (g_{Bq, L}+g_{Bq, R})/2$ is obtained from the couplings in 
Eq.~\eqref{eq:vector_couplings} for $q \in \{u, d \}$. For small $\epsilon$ and $m_{Z_D} \ll m_Z$, it reduces for xenon to 
\begin{equation}
\sigma_N^{\rm Xe}
\simeq
1.3\times10^{-30}~{\rm cm}^2
\left(\frac{\mu_{\chi N}}{m_N}\right)^2
g_D^2\epsilon^2
\left(\frac{\mathrm{GeV}}{m_{Z_D}}\right)^4 ,
\label{eq:sigmaN_approx}
\end{equation}
Thus to leading order in $\epsilon$, the signal scales as $\alpha_D\epsilon^2/m_{Z_D}^4$, and the LUX-ZEPLIN (LZ) bound~\cite{LZ:2024zvo} appears in the $(\alpha_D,\epsilon)$ plane as a line of slope $-1/2$ bounding the upper region, shown for several $m_{Z_D}$ in Fig.~\ref{fig:constraints} (where we use the full cross section of Eq.~\eqref{eq:sigmaN} rather than the small-mixing limit of Eq.~\eqref{eq:sigmaN_approx}).

The LZ boundary shifts toward larger couplings as $m_{Z_D}$ increases, reflecting the $m_{Z_D}^{-4}$ propagator suppression. The freeze-in branches lie far below these boundaries: for small $\alpha_D$, the predicted scattering rate falls orders of magnitude below current sensitivity. Along the secluded freeze-out branch, the relic abundance is fixed by $\alpha_D$ alone, so the vertical contour necessarily intersects the direct-detection boundary. Whether this limit is operative, however, is set by the CMB (Sec.~\ref{sec:exp:cmb}). At $m_\chi = 10$~GeV the CMB removes the freeze-out branch entirely for all mediator masses, so direct detection is redundant. At $m_\chi = 50$~GeV the CMB bound excludes almost nothing, and direct detection constrains the secluded regime by restricting the maximum allowed $\epsilon$, with $\epsilon_{\rm max}^{\rm DD} \simeq 2 \times 10^{-7}$ for $r = 0.1$ and $\epsilon_{\rm max}^{\rm DD} \simeq 2\times10^{-5}$ for $r = 0.9$. 

Future sensitivity is ultimately limited by the neutrino fog: the coherent neutrino signal indistinguishable from a WIMP recoil at small couplings. Using the $n=2$ xenon contour of Ref.~\cite{PhysRevLett.127.251802} in place of $\sigma_N^{\rm LZ}$ gives a second family of parallel lines (dash-dotted in Fig.~\ref{fig:constraints}). The relic contours lie at least two decades in $\epsilon$ below the fog at $m_\chi = 10$~GeV and comparably far at $50$~GeV, meaning that to probe the freeze-in regime via direct detection would require qualitatively new strategies.

\subsection{BBN constraints \label{sec:exp:bbn}}

Along the vacuum relic abundance contours computed in Sec.~\ref{sec:solutions}, the maximum dark photon lifetime is $\tau_{Z_D} =  0.58$~s (obtained for $m_{Z_D} = 9$ GeV at $\epsilon \sim 3 \times 10^{-12}$). Although these lifetimes are shorter than the characteristic time-scale of neutron-proton freeze-out ($\sim1$~s) and much shorter than the epoch of light-element formation ($\sim100$~s) \cite{Kolb:1990vq, Kawasaki_2005}, they do not by themselves establish compatibility with nucleosynthesis. Hadronic decays can modify the neutron-to-proton ratio and hence the primordial light element abundances even for lifetimes of order $0.1$--$1$~s, depending on the mediator abundance and decay products \cite{Kawasaki:2017bqm, Berger_2016}. 

We estimate the constraints using the exclusions in the $(m_{Z_D}, \epsilon)$ plane reported in Fig. 5 of Ref.~\cite{Berger_2016}, which are based on the overproduction of $^4$He and $^2$H. That analysis computes the dark photon abundance purely from inverse-decay production from the SM bath, without depletion from $Z_D Z_D \to \chi\bar\chi $. In the BBN-sensitive portion of our sequential freeze-in branch, we find that the pre-decay mediator abundance agrees with their prediction to within $\sim 10\%$, supporting the use of their bounds as an approximate constraint. We mark the corresponding excluded regions of our relic contours in Fig.~\ref{fig:constraints}. These exclusions primarily affect lighter dark photon masses ($m_{Z_D} < 10$~GeV) and small kinetic mixing ($\epsilon \lesssim 10^{-10}$), where the dark photon lifetime is long enough to affect BBN.

\subsection{Effects on structure formation \label{sec:exp:structure-formation}}
Although this paper focuses on the relic abundance, the momentum distribution is not merely an intermediate quantity en route to the final yield; it carries observable consequences of its own. Free-streaming erases density perturbations on scales smaller than the distance dark matter travels before structure formation, so the distribution can imprint a cutoff on the matter power spectrum whose position depends on the shape of $f_\chi(p)$ -- and in particular its  high-momentum tail -- rather than on the average momentum alone. This has been made quantitative for non-thermally produced dark matter, where treating a non-thermal relic as an equivalent thermal one can misstate the corresponding Lyman-$\alpha$ bound substantially \cite{Ballesteros:2020adh, Decant:2021mhj, DEramo:2020gpr, Dvorkin:2020xga}.
A phase-space treatment supplies exactly the quantity these analyses require, and an integrated one does not. 

At the masses we consider, the dark matter is cold and free-streaming is not directly constraining. However, a related imprint can survive on the freeze-out branch: for dark matter that reaches kinetic equilibrium with the bath, the kinetic-decoupling temperature $T_{\rm kd}$ sets the mass of the smallest protohalos, which varies by orders of magnitude across otherwise similar models and is sensitive to the details of the momentum-exchange rate \cite{Bringmann:2009vf, PhysRevLett.97.031301}. Our framework yields $T_{\rm kd}$ directly -- either from the condition $\gamma_{\rm el} = H$, or from the point at which the dark-sector temperature extracted from $f_\chi(p)$ departs from that of the bath -- so a protohalo cutoff mass could be predicted along that branch. In cases where the dark sector never reaches kinetic equilibrium with the SM, the decoupling temperature is not well-defined, and the free-streaming scale is instead fixed directly by the frozen-in $f_\chi(p)$. We leave a quantitative treatment of both cases to future work. 

\section{\label{sec:conclusion}Conclusion}

We have studied a minimal secluded dark sector consisting of a Dirac fermion dark matter candidate $\chi$ and a massive dark photon $Z_D$, with kinetic mixing $\epsilon$ providing the only connection to the Standard Model. We work in the intermediate mass-ratio regime $0.1 \leq m_{Z_D}/m_\chi < 1$ with $m_\chi$ between $10$ and $100$~GeV, a region which has received comparatively little numerical attention: the mediator is neither light enough to be treated as a relativistic thermal bath, as in the previously studied $m_{Z_D} \ll m_\chi$ limit \cite{alenezi2026discoveryprospectsminimaldark}, nor heavy enough to be integrated out into a contact interaction. Neither of the standard simplifications applies, and the cosmological evolution of the two species must be tracked together.

To address this, we solve the Boltzmann system at the phase-space level, evolving the momentum distributions of both dark-sector species on a discretized comoving grid without assuming their functional forms. We evaluate the collision operators directly in momentum space, including both number-changing and scattering processes. Tracking both distributions allows us to assess how departures from kinetic equilibrium affect dark matter production and depletion, and to test the thermal-shape assumptions underlying integrated Boltzmann treatments.

Applying this approach across the $(\alpha_D, \epsilon)$ plane, we identify the couplings reproducing the relic abundance $\Omega h^2 = 0.12$. The resulting contours span approximately $10^{-15}\lesssim\alpha_D\lesssim10^{-2}$ and
$10^{-13}\lesssim\epsilon\lesssim10^{-4}$ and exhibit several
production regimes. At the smallest $\alpha_D$, the abundance is frozen in directly from the Standard Model through $f\bar f \to \chi\bar\chi$, with the yield largely independent of the mediator mass. As $\alpha_D$ increases, production becomes a sequential process: dark photons produced from the SM bath subsequently annihilate into dark matter. For sufficiently strong interactions within the dark sector and with the SM bath, the dark sector thermalizes before undergoing freeze-out, and the abundance becomes controlled primarily by $\alpha_D$. Comparing with the cBE treatment, we find agreement at the $\sim 5\%$ level in the direct freeze-in and freeze-out limits. The largest differences, reaching $\sim 30\%$, occur in the transition between these regimes, where a balance between production and depletion controls the final abundance. 

Placing this parameter space in the experimental landscape, the small kinetic mixings along the relic contours lie well below collider and beam-dump sensitivities. Direct-detection and CMB limits primarily constrain the secluded freeze-out branch and parts of the transitional regime. They exclude the freeze-out regime for $m_\chi\leq12$~GeV and, depending on $m_{Z_D}$, up to $m_\chi\simeq25$~GeV, leaving freeze-in as the only viable production mechanism in these cases. At higher dark matter masses, freeze-out histories
remain viable for all mediator masses considered. The surviving freeze-out solutions feature large annihilation cross sections which are potentially relevant for the GCE, observations of dwarf galaxies, and other indirect searches, and part of the freeze-in region is potentially testable via its effects on BBN. However, the remaining relic parameter space, while sharply defined from the relic density calculation we have presented, will be very challenging to probe via terrestrial experiments.

We expect the methods developed here to apply directly to other dark sectors in which the mediator and dark matter have comparable masses; they could also be generalized to dark sectors with additional particles beyond a single mediator and dark matter candidate, e.g.~where a dark Higgs is included as an explicit dynamical degree of freedom.

\begin{acknowledgments}

The authors thank Cari Cesarotti, Francesco D'Eramo, Patrick Fitzpatrick, Katelin Schutz, and Jessie Shelton for very helpful conversations. CM acknowledges support from the MIT Undergraduate Research Opportunities Program (UROP) and the Barry Goldwater Scholarship and Excellence in Education Foundation. TRS' work is supported by the Simons Foundation (Grant Number 929255, T.R.S) and by the U.S. Department of Energy, Office of Science, Office of High Energy Physics of U.S. Department of Energy under grant contract Number DE-SC0012567. This research was performed in part at the Aspen Center for Physics, which is supported by National Science Foundation grant PHY-2210452; TRS thanks the Center for their hospitality. 
Portions of the code used in this analysis were developed with assistance from Claude \cite{claude_anthropic}, a large language model (LLM) created by Anthropic. The LLM was used to improve code efficiency, develop tests, and assist in debugging numerical issues. %
The authors take full responsibility for all scientific content, analysis, and conclusions presented in this work.

\end{acknowledgments}

\appendix

\section{Matrix elements and cross-sections \label{app:couplings}}

\subsection{Annihilation to fermions: $\chi \bar{\chi} \to f \bar{f}$}
\label{app:fermion_annihilation}

We retain the complete kinetic-mixing structure: after diagonalizing the $Z$--$Z_D$ system (see Sec.~\ref{sec:model}), annihilation proceeds via $s$-channel exchange of both neutral mass eigenstates.

\subsubsection{Fermion couplings}

We obtain the vector and axial couplings by evaluating the chiral couplings in
Sec.~\ref{sec:model:vector_couplings} with $T_R^3=0$ and
$Y_{L,R}=Q-T^3_{L,R}$, and forming $C_V=(g_R+g_L)/2$ and $C_A=(g_R-g_L)/2$.
The resulting couplings are

\begin{equation}
\begin{aligned}
  C_V   &= +P\big[c_\alpha c_W^2\,T_3 - (\eta s_\alpha + c_\alpha s_W)(Y_L+Y_R)s_W\big],\\
  C_A   &= -P\big[c_\alpha c_W^2\,T_3 - (\eta s_\alpha + c_\alpha s_W)(Y_L-Y_R)s_W\big],\\
  C_V'  &= +P\big[s_\alpha c_W^2\,T_3 + (\eta c_\alpha - s_\alpha s_W)(Y_L+Y_R)s_W\big],\\
  C_A'  &= -P\big[s_\alpha c_W^2\,T_3 + (\eta c_\alpha - s_\alpha s_W)(Y_L-Y_R)s_W\big],
\end{aligned}
\label{eq:CV_CA_couplings}
\end{equation}

where $P\equiv g/(2c_W)$, $c_\alpha\equiv\cos\alpha$,
$s_\alpha\equiv\sin\alpha$, and $T_3\equiv T_L^3$. The hypercharges $Y_L$ and $Y_R$ refer to the left- and
right-handed fermions, respectively, and primes denote the $Z_D$ couplings.

\subsubsection{Cross section}

To express the cross section compactly, we define the coupling
combinations 
\begin{align}
  K_V   &= C_V^2(s+2m_f^2)+C_A^2(s-4m_f^2),\\
  K_{V'}&= C_V'^2(s+2m_f^2)+C_A'^2(s-4m_f^2),\\
  K_{V'V}&= C_V'C_V(s+2m_f^2)+C_A' C_A(s-4m_f^2).
\end{align}

For $B\in\{Z,Z_D\}$, we define the Breit--Wigner denominator
\[
\mathcal D_B(s)=s-m_B^2+i m_B\Gamma_B,
\]
where $\Gamma_B$ is the total width. The squared amplitude (summed over final spins, and averaged over initial spins and the scattering angle) follows as:
\begin{equation}
\begin{aligned}
\overline{|\mathcal{M}|^2}
={}& \frac{4}{3}(s+2m_\chi^2)
\Bigl[
g_{Z_D\chi}^2
\frac{K_{V'}}{|\mathcal{D}_{Z_D}|^2}
\\
&\quad
+2g_{Z_D\chi}g_{Z\chi}
\frac{K_{V'V}G}
{|\mathcal{D}_{Z}|^2|\mathcal{D}_{Z_D}|^2}
\\
&\quad
+g_{Z\chi}^2
\frac{K_V}{|\mathcal{D}_{Z}|^2}
\Bigr],
\end{aligned}
\label{eq:ann_fermions_M2}
\end{equation}
where the couplings $g_{Z \chi}$ and $g_{Z_D \chi}$ are defined in Sec.~\ref{sec:model:vector_couplings} and
\[G \equiv (s - m_Z^2)(s - m_{Z_D}^2) + \Gamma_Z \Gamma_{Z_D}m_Z m_{Z_D}\] accounts for the interference between the two propagators. 

By retaining the finite $Z$ width in the propagator, we include the resonant contribution from
$f\bar f \to Z \to \chi\bar\chi$ whenever $2m_\chi<m_Z$.
Production through on-shell $Z$ decays is therefore already
accounted for, so we do not add a separate decay term. This differs in bookkeeping from treatments that isolate the on-shell contribution as an explicit decay term
\cite{Chu_2012}.

The single-species cross section and the total are

\begin{equation}
\begin{aligned}
\sigma_{\chi\bar\chi\to f\bar f}(s)
&=
\frac{N_c^f}{16\pi s}\,
\overline{|\mathcal{M}|^2}\,
\sqrt{\frac{s-4m_f^2}{s-4m_\chi^2}},
\\
\sigma^{\rm tot}
&=
\sum_f \,
\sigma_{\chi\bar\chi\to f\bar f},
\end{aligned}
\end{equation}

where the sum runs over all kinematically accessible SM fermions, with each channel contributing only for $s\geq4m_f^2$. Here $N_c^f=3$ for quarks and $N_c^f=1$ for leptons.

The full scattering-angle dependence in the squared matrix element (still summed over final spins and averaged over initial spins) is given by:
\begin{equation}
\begin{aligned}
\overline{|\mathcal{M}|^2}
= 2\Bigl[&
g_{Z_D\chi}^2
\frac{\mathcal{K}_{V'}}{|\mathcal{D}_{Z_D}|^2} +g_{Z\chi}^2
\frac{\mathcal{K}_V}{|\mathcal{D}_{Z}|^2}
\\
&+2g_{Z_D\chi}g_{Z\chi}
\frac{\mathcal{K}_{V'V}G}
{|\mathcal{D}_{Z}|^2|\mathcal{D}_{Z_D}|^2}
\Bigr]
\end{aligned}
\end{equation}
where:
\begin{align}
G_V & =(t - m_\chi^2 - m_f^2)^2 + (u - m_\chi^2 - m_f^2)^2 + 2 (m_\chi^2 + m_f^2) s \nonumber \\
G_A & = G_V - 4 m_f^2 (2 m_\chi^2 + s) \nonumber \\
    \mathcal{K}_V  & =  C_V^2 G_V + C_A^2 G_A \nonumber \\
     \mathcal{K}_{V^\prime}  & =  C_{V}^{\prime 2} G_V + C_{A}^{\prime 2} G_A \nonumber \\
     \mathcal{K}_{V^\prime V} & = C_V^\prime C_V G_V + C_A^\prime C_A G_A.
\end{align}
We can recover the angle-averaged result of Eq.~\eqref{eq:ann_fermions_M2} by noting that the scattering angle dependence is entirely contained in $G_V$, and in the COM frame we can write the average over angle as $\frac{1}{2} \int^1_{-1} G_V d(\cos\theta) = \frac{2}{3} (s + 2 m_\chi^2) (s + 2 m_f^2)$ (where $\theta$ is the scattering angle), so then the corresponding averaged value of $G_A \rightarrow \frac{2}{3} (2 m_\chi^2 + s) (s - 4 m_f^2)$.

\subsection{Dark photon decay: $Z_D\to f\bar f$}
\label{app:Adecay}

The dark photon couples to SM fermions through the chiral couplings induced by kinetic mixing. Evaluating the $Z_D$-$f$ coupling of Eq.~\eqref{eq:vector_couplings} for left- and right-handed fermions, with $T_R^3=0$ and $Y_{L,R}=Q-T^3_{L,R}$, gives
\begin{align}
  g_L &= \frac{g}{c_W}\Big[s_\alpha\big( T_L^3 - Q s_W^2\big)
         + \eta\, s_W c_\alpha\, Y_L\Big], \\
  g_R &= \frac{g}{c_W}\Big[-s_\alpha\, Q s_W^2
         + \eta\, s_W c_\alpha\, Y_R\Big].
\end{align}
The partial width into a fermion species with $m_{Z_D} > 2m_f$ and color multiplicity $N_c^f$ is then~\cite{Curtin_2015}: 

\begin{equation}
\begin{aligned}
  \Gamma_{Z_D\to f\bar f}
  = \frac{N_c^f}{24\pi m_{Z_D}}
    \sqrt{1 - \frac{4m_f^2}{m_{Z_D}^2}}
    \Big[&\, m_{Z_D}^2\big(g_L^2 + g_R^2\big) \\
    &- m_f^2\big( g_R^2 + g_L^2 -6 g_L g_R \big)\Big].
\end{aligned}
\label{eq:GammaZDff}
\end{equation}
We compute the total width by summing over kinematically accessible fermions, 
\begin{equation}
  \Gamma_{Z_D} = \sum_{f:\,m_{Z_D}>2m_f}\Gamma_{Z_D\to f\bar f}.
  \label{eq:GammaZDtot}
\end{equation}

In the limit $m_{Z_D}\ll m_Z$ and to leading order in
$\epsilon$, we obtain the photon-like couplings $g_L \simeq g_R \simeq \eta\, g s_W c_W Q$. Taking $\epsilon_\gamma \equiv c_W\epsilon $ to be the photon-normalized mixing parameter, Eq.~\eqref{eq:GammaZDff} reduces to the familiar form \begin{equation}
\Gamma_{Z_D\to f\bar f}
\simeq
\frac{N_c^f Q_f^2\epsilon_\gamma^2\alpha_{\rm EM}}{3}
m_{Z_D}
\left(1+\frac{2m_f^2}{m_{Z_D}^2}\right)\beta_f,
\end{equation} where $\beta_f\equiv\sqrt{1-4m_f^2/m_{Z_D}^2}$,
in agreement with Eq.~(E1) of Ref.~\cite{Cline_2017}.

We evaluate the hadronic contribution in the free-quark approximation. This approximation generally improves at higher masses, away from hadronic resonances and
thresholds, but is unreliable at our lightest benchmark,
$m_{Z_D}=1$~GeV. At this mass, the available hadronic channels and nearby resonances can substantially affect
the decay width. A treatment matched to the measured $R$-ratio would be required for quantitative accuracy in this regime. We retain the $m_{Z_D} = 1$~GeV benchmark to illustrate the qualitative behavior, while noting that the position of the relic contour there carries correspondingly larger uncertainty than at our heavier dark photon masses.

\subsection{Elastic DM-fermion scattering: $\chi f \to \chi f$
\label{app:elastic}}
DM scatters off SM fermions through $t$-channel exchange of both neutral mass eigenstates: $\chi(p_1) f(p_2) \to \chi(p_3) f(p_4)$, with $t = (p_1 - p_3)^2$. For $B \in \{Z, Z_D \}$ and fermion species $f$, we derive the matrix element as:

\begin{equation}
\begin{aligned}
\mathcal{M}^{(B)}_f
={}&
\bigl[\bar u(p_3)\, g_{B \chi}\gamma^\mu u(p_1)\bigr]
\frac{g_{\mu\nu}}{t-m_B^2}
\\
&\times
\bigl[\bar u(p_4)\gamma^\nu
\bigl(C^B_{V}+C^B_{A}\gamma^5\bigr)u(p_2)\bigr].
\end{aligned}
\end{equation}

The $Z$ and $Z_D$ contributions have the same Dirac structure and therefore add coherently. Hence, after summing over all spins and internal degrees of freedom, we find:

\begin{equation}
\begin{aligned}
|\mathcal{M}_f|^2
={}&
\sum_{B,B'}\!\!
\frac{16 N_c^f g_{B \chi}g_{B' \chi}}
     {\bigl(t-m_B^2\bigr)\bigl(t-m_{B'}^2\bigr)}
\Big[
\bigl(C_V^{B}C_V^{B'}+C_A^{B}C_A^{B'}\bigr)\mathcal{K}_1
\\
&\hspace{2.5cm}
{}+m_f^2
\bigl(C_V^{B}C_V^{B'}-C_A^{B}C_A^{B'}\bigr)\mathcal{K}_2
\Big],
\end{aligned}
\label{eq:M2elastic_full}
\end{equation}

where $N_c^f$ is the color multiplicity, the expressions for $C_V$ and $C_A$ are given in Eq.~\eqref{eq:CV_CA_couplings}, and 

\begin{equation}
\begin{aligned}
\mathcal{K}_1 &\equiv \frac{1}{2}
\Big[(s - m_\chi^2 - m_f^2)^2 + (u - m_\chi^2 - m_f^2)^2\Big]
\\
&\quad
{}+ m_\chi^2 t - 2m_\chi^2 m_f^2
\\[4pt]
\mathcal{K}_2 &\equiv 2m_\chi^2 + t
\end{aligned}
\end{equation}

The quantity that enters the per-fermion scattering rate $\gamma_f(T)$ (as defined in Sec.~\ref{sec:strat:elastic}) is the momentum-transfer-weighted amplitude $\big\langle |\mathcal{M}|^2 \big\rangle_{t,f}$, which takes the form ~\cite[Eq.~(7)]{Binder2017}:

\begin{equation}
\big\langle |\mathcal{M}|^2 \big\rangle_{t,f} (\omega)
\equiv
\frac{1}{8k_{\rm cm}^4}
\int_{-4k_{\rm cm}^2}^{0} dt\, (-t)\, |\mathcal{M}_f|^2 ,
\end{equation}
with $k_{\rm cm}^2 = \big[s-(m_\chi-m_f)^2\big]\big[s-(m_\chi+m_f)^2\big]/(4s)$ evaluated at $s = m_\chi^2 + 2\omega m_\chi + m_f^2$, where $\omega$ is the energy of the incoming fermion. Note that Ref.~\cite{Binder2017} includes the fermion sum in their definition of $\big\langle |\mathcal{M}|^2 \big\rangle_t$, whereas we take the sum over per-fermion collision rates $\gamma_f$ (see Sec.~\ref{sec:strat:elastic}). The initial-state average is supplied by the explicit $1/g_\chi$ in Eq.~\eqref{eq:gamma_T}.

\subsection{Dark Compton scattering: $\chi Z_D \to \chi Z_D$}\label{app:darkcompton}

We derive the tree-level squared amplitude for $\chi(p_1) + Z_D(p_2) \to \chi(p_3) + Z_D(p_4)$. Two tree-level diagrams contribute: $s$-channel and $u$-channel exchange of an off-shell $\chi$. The amputated amplitude reads
\begin{equation}
\begin{aligned}
\mathcal{M}^{\mu\nu}
= -g_{Z_D \chi}^2\,\bar{u}(p_3)\!\Bigg[
&\frac{
\gamma^\nu(\slashed{p}_1+\slashed{p}_2+m_\chi)\gamma^\mu
}{
s-m_\chi^2
}
\\
&+
\frac{
\gamma^\mu(\slashed{p}_1-\slashed{p}_4+m_\chi)\gamma^\nu
}{
u-m_\chi^2
}
\Bigg]\!u(p_1)
\end{aligned}
\end{equation}
with $s,t,u$ satisfying $s+t+u = 2m_\chi^2 + 2m_{Z_D}^2$.
Because the dark current $\bar\chi\gamma^\mu\chi$ is conserved, for on-shell external fermions the sum of the two diagrams satisfies the Ward identities
$p_{2\mu}\mathcal{M}^{\mu\nu}
=p_{4\nu}\mathcal{M}^{\mu\nu}=0$.
The momentum-dependent terms in the massive-vector
polarization sums therefore drop out of the full squared
amplitude. After this simplification, the spin-summed
result can be organized into $s$-channel, $u$-channel, and interference terms with the following trace coefficients:

\begin{equation}
\begin{aligned}
T_s   &= 8\left[m_\chi^4 + 3 m_\chi^2 s + m_\chi^2 u + 4 m_\chi^2 m_{Z_D}^2 + m_{Z_D}^4 - s u\right], \\
T_u   &= 8\left[m_\chi^4 + m_\chi^2 s + 3 m_\chi^2 u + 4 m_\chi^2 m_{Z_D}^2 + m_{Z_D}^4 - s u\right], \\
T_{su} &= 8\left[4 m_\chi^4 + 2 m_\chi^2 m_{Z_D}^2 - (m_\chi^2 + 2 m_{Z_D}^2)\,t\right].
\end{aligned}
\label{eq:DC_T_coefficients}
\end{equation}

The full squared amplitude (summed over final spins and polarizations and averaged over initial states) is then: 
\begin{equation}
\begin{aligned}
\overline{|\mathcal{M}|^2}
&= \frac{g_{ Z_D \chi}^4}{N_{\rm avg}}
\Bigg[
\frac{T_s}{(s-m_\chi^2)^2}
+ \frac{T_u}{(u-m_\chi^2)^2}
\\
&\qquad
+ \frac{2\,T_{su}}
{(s-m_\chi^2)(u-m_\chi^2)}
\Bigg],
\end{aligned}
\end{equation}
with $N_{\rm avg} = 6$ counting the two initial $\chi$ spin states and three $Z_D$ polarization states.

At fixed scattering energy, the longitudinal polarization decouples as $m_{Z_D}\to0$, and our cross section approaches $2/3$ of the standard Klein--Nishina result with $\alpha_{\rm EM}\to g_{Z_D\chi}^2/(4\pi)\simeq\alpha_D$
and $m_e\to m_\chi$. This factor reflects our average over three
vector polarizations rather than the two transverse polarizations of a massless photon.

\subsection{Dark sector annihilation: $\chi\bar\chi\to Z_D Z_D$}
\label{app:xxZ_DZ_D}

Defining
\begin{equation}
  \beta_\chi^2 \equiv s-4m_\chi^2, \qquad
  \beta_{Z_D}^2   \equiv s-4m_{Z_D}^2 ,
\end{equation}
the tree-level cross section, averaged over initial spins and summed over final polarizations, is~\cite{Aboubrahim:2021ycj}
\begin{equation}
  \sigma_{\chi\bar\chi\to Z_D Z_D}(s)
  = \frac{g_{ Z_D \chi}^4}{8 \pi s}\left[\,T_1 - T_2\,\right],
  \quad s>4m_\chi^2,4m_{Z_D}^2,
  \label{eq:sigmaZDZD}
\end{equation}
 
with $g_{ Z_D \chi}$ defined in Eq.~\eqref{eq:vector_couplings} and 
\begin{align}
  T_1 &= \frac{s^2 + 4m_\chi^2\,(s-2m_{Z_D}^2) + 4m_{Z_D}^4 - 8m_\chi^4}
              {(s-2m_{Z_D}^2)\,\beta_\chi^2}\;\ln B, \\[4pt]
  T_2 &= \sqrt{\frac{\beta_{Z_D}^2}{\beta_\chi^2}}\;
         \frac{m_\chi^2 s + 2m_{Z_D}^4 + 4m_\chi^4}
              {(s-4m_{Z_D}^2)\,m_\chi^2 + m_{Z_D}^4}, \\[4pt]
  B   &= \frac{(s-2m_{Z_D}^2) + \sqrt{\beta_{Z_D}^2\,\beta_\chi^2}}
              {(s-2m_{Z_D}^2) - \sqrt{\beta_{Z_D}^2\,\beta_\chi^2}} .
\end{align}

For the gain operator in Sec.~\ref{sec:strat:HS}, we also require the differential distribution, which Eq.~\eqref{eq:sigmaZDZD} has integrated out. We obtain it by crossing the dark Compton amplitude of App.~\ref{app:darkcompton}, where the spin-summed amplitudes are related by: 

\begin{equation}
\sum_{\rm spins}\big|\mathcal{M}\big|_{\chi\bar\chi\to Z_DZ_D}^2(s,t,u)
= -\,N_{\rm avg}\,
\overline{|\mathcal{M}|^2}_{\rm DC}\big(s\leftrightarrow t),
\end{equation}

Explicitly, 
\begin{equation}
\begin{aligned}
\overline{|\mathcal{M}|^2}_{\chi\bar\chi\to Z_DZ_D}
= -\frac{g_{Z_D\chi }^4}{4}\Bigg[&
\frac{\widetilde{T}_s}{(t-m_\chi^2)^2}
+ \frac{\widetilde{T}_u}{(u-m_\chi^2)^2} \\
&+ \frac{2\,\widetilde{T}_{su}}{(t-m_\chi^2)(u-m_\chi^2)}
\Bigg],
\end{aligned}
\end{equation}
where $\widetilde{T}_i(s,t,u)\equiv T_i(t,s,u)$, with $T_i$
defined in Eq.~\eqref{eq:DC_T_coefficients}. The factor of $1/4$ averages over the four initial $\chi\bar\chi$ spin states. We have verified that 

\begin{equation}
\sigma_{\chi\bar\chi\to Z_DZ_D}(s)
= \frac{1}{2}\,\frac{1}{16\pi\,\lambda(s,m_\chi^2,m_\chi^2)}
  \int_{t_-}^{t_+} dt\;\overline{|\mathcal{M}|^2}_{\chi\bar\chi\to Z_DZ_D}
\end{equation}

reproduces Eq.~\eqref{eq:sigmaZDZD} to numerical precision, with 
$t_\pm = m_\chi^2+m_{Z_D}^2-\tfrac{s}{2}\pm\tfrac12\beta_\chi\beta_{Z_D}$, 
$\lambda(s,m_\chi^2,m_\chi^2) = s\,\beta_\chi^2$, and the factor of $1/2$ avoids double counting the identical final-state dark photons when integrating over the full kinematic range.

\subsection{Processes involving $W$ bosons \label{app:W_processes}}

For sufficiently high DM masses, DM annihilation to $W^+W^-$ bosons becomes kinematically allowed; similarly, for SM temperatures exceeding the $W$ mass, production of DM from $W^+W^-$ interactions and elastic scattering between DM and $W$ bosons in the SM bath can both become relevant. Our expectation is that interactions with fermions will generally dominate over these interactions due to the larger number of degrees of freedom associated with the quark flavors and colors, but nonetheless, we check the effect of these electroweak interactions.

The coupling of $Z$ and $Z_D$ to $W$ bosons originates directly from their overlap with $W^3_\mu$ and the $SU(2)_L$ triple gauge boson vertex in the SM. Inverting Eq.~\eqref{eq:mass_eigenstates} yields:
\begin{align}
    W^3_\mu = s_W A_\mu +  \cos\theta_W  \left( \cos \alpha Z_\mu + \sin \alpha Z_{D\mu} \right).
\end{align}

The annihilation process $\chi \bar{\chi} \rightarrow W^+ W^-$ occurs through $s$-channel exchange of a $Z$ or $Z_D$ boson. The cross section (averaged over initial-state spins and summed over final-state polarizations) takes the form:
\begin{align} \sigma_{\chi\bar\chi \to W^+W^-} & = \frac{g^2 c_W^2 \sqrt{1 - 4 m_W^2/s}}{192 \pi s \sqrt{1 - 4 m_\chi^2/s}} \left|\frac{g_{Z_D \chi} \sin\alpha}{\mathcal{D}_{Z_D}} + \frac{g_{Z \chi} \cos \alpha}{\mathcal{D}_Z} \right|^2   \nonumber \\
&  \times \frac{(s - 4 m_W^2)(s + 2m_\chi^2) (12 m_W^4 + 20 s m_W^2 + s^2)}{ m_W^4 } \end{align} 
The squared matrix element (averaged over initial spins and summed over final polarizations) for this process is given by:
\begin{align}
\overline{|\mathcal{M}|^2}
&= \frac{g^2 c_W^2}{4}
\left|
\frac{g_{Z_D\chi}\sin\alpha}{\mathcal{D}_{Z_D}}
+\frac{g_{Z\chi}\cos\alpha}{\mathcal{D}_Z}
\right|^2 \nonumber\\
&\quad\times \Biggl[
\frac{8s\bigl(2m_\chi^2(s-4m_W^2)-12m_W^4\bigr)}
     {m_W^2}
\nonumber\\
&\qquad
+\frac{2(12m_W^4-4sm_W^2+s^2)}{m_W^4}
\nonumber\\
&\qquad\times \Bigl[
3sm_W^2
+(-m_W^2-m_\chi^2+t)
\nonumber\\
&\hspace{7em}\times(-m_W^2-m_\chi^2+u)
\Bigr]\Biggr]
\nonumber\\
&= g^2 c_W^2
\left|
\frac{g_{Z_D\chi}\sin\alpha}{\mathcal{D}_{Z_D}}
+\frac{g_{Z\chi}\cos\alpha}{\mathcal{D}_Z}
\right|^2 \nonumber\\
&\quad\times \Biggl[
\frac{2s(s-4m_W^2)(s+2m_\chi^2)}{m_W^2}
\nonumber\\
&\qquad
+\frac{s^2-4sm_W^2+12m_W^4}{8m_W^4}
\nonumber\\
&\qquad\times
\bigl(s(s-4m_W^2)-(u-t)^2\bigr)
\Biggr].
\end{align}

Rotating this diagram yields the elastic scattering matrix element and cross section; we will quote the result for $\chi$ scattering on $W^-$, but the result is identical if either particle is replaced with its antiparticle.

The squared matrix element for scattering can be obtained by crossing symmetry; note that the averaging factor over the initial spin/polarization becomes $1/6$ instead of $1/4$ in this case. Thus we obtain:
\begin{align} \overline{|\mathcal{M}|^2} 
& = \frac{g^2 c_W^2}{3} \left|\frac{g_{Z_D \chi} \sin\alpha}{t - m_{Z_D}^2} + \frac{g_{Z \chi} \cos \alpha}{t - m_{Z}^2}  \right|^2 \nonumber \\
& \times \left( \frac{-4 t (t - 4 m_W^2) (t + 2 m_\chi^2)}{
    m_W^2} \right. \nonumber \\
    & \left. + \frac{(t^2 - 4 t m_W^2 + 
     12 m_W^4) ((u-s)^2 - t (t - 4 m_W^2))}{4 m_W^4} \right),
\end{align}

where we omit the vacuum decay widths from the propagators because the momentum transfer is spacelike ($t \leq 0$) so neither exchanged boson can go on shell.

\section{In-medium corrections \label{app:in-medium}}

\subsection{Framework \label{app:in-medium_setup}}

The discussion in Sec.~\ref{sec:model} applies directly only to interactions occurring in vacuum. In a thermal plasma, the photon acquires a self-energy $\pi_{T,L}$, which is inherited by the off-diagonal $A$--$Z_D$ propagator. For on-shell $Z_D$ production, the kinetic mixing is therefore replaced by an effective, momentum-dependent value \cite{An:2013yfc, Caputo:2025avc, Redondo:2008ec}: 

\begin{equation}
  \epsilon_\gamma \to \epsilon_\gamma\,\frac{m_{Z_D}^2}{m_{Z_D}^2 - \pi_i},
  \qquad
  \mathcal{F}_i = \frac{m_{Z_D}^4}
    {\big(m_{Z_D}^2 - {\rm Re}\,\pi_i\big)^2 + \big({\rm Im}\,\pi_i\big)^2},
  \label{eq:F_i}
\end{equation}

where $\mathcal{F}_i$ is the ratio of the in-medium to the vacuum rate for mode $i = T, L$ \cite[Eqs.~(3)--(5)]{Caputo:2025avc}. Production is resonantly enhanced at the level crossing ${\rm Re}\,\pi_i = m_{Z_D}^2$, which occurs at $T_{\rm res}  \simeq 3m_{Z_D}$ for transverse modes. Far below the resonance it approaches its vacuum value, while at sufficiently high temperatures, $\operatorname{Re}\pi_i\gg m_{Z_D}^2$, it is suppressed.
The substitution in Eq.~\eqref{eq:F_i} applies only to on-shell production: processes with an off-shell mediator are relatively insensitive to the dark photon mass \cite{Hambye_2019}, so we apply Eq.~\eqref{eq:F_i} to the decay and inverse-decay operators (see Sec.~\ref{sec:strat:decay}) alone. We otherwise use vacuum propagators for off-shell exchanges.  

Intuitively, the resonance can be understood as photon-dark-photon conversion in the plasma. Interactions with the charged plasma give the photon an effective mass, shifting its dispersion relation. When $\operatorname{Re} \pi_i(\omega,k)=m_{Z_D}^2$, the photon excitation and dark photon have matching energies at the same momentum, allowing even a small kinetic mixing to resonantly enhance the conversion between them. Collisions in the plasma damp the photon excitation and make the resonance width finite. 

For $m_{Z_D} \ll m_\chi$, the resonance condition is met only at $T_{\rm res} \simeq 3m_{Z_D}$, long after $Z_D Z_D \to \chi \bar\chi$ has shut off near $T\sim m_\chi$. Production of dark photons from the bath is therefore suppressed throughout the window relevant for dark matter production. In this limit, direct production of $Z_D$ from the SM bath can be neglected, as is done by Ref.~\cite{alenezi2026discoveryprospectsminimaldark}. This does not apply to our mass range, where $m_{Z_D} \ge 0.1\,m_\chi$ places the crossing within the window relevant to production. 

To obtain the self-energies ${\rm Re}\,\pi_{T,L}$, we evaluate Eqs.~(A1)--(A2) of Ref.~\cite{Caputo:2025avc} with the typical plasma velocity set to $v_\star \to 1$:

\begin{align}
  {\rm Re}\,\pi_T &= \tfrac{3}{2}\omega_p^2
    \left[\frac{\omega^2}{k^2} - \frac{\omega^2-k^2}{k^2}\,
          \frac{\omega}{2k}\ln\frac{\omega+k}{\omega-k}\right], \\
  {\rm Re}\,\pi_L &= 3\omega_p^2\,\frac{\omega^2-k^2}{k^2}
    \left[\frac{\omega}{2k}\ln\frac{\omega+k}{\omega-k} - 1\right].
\end{align}

This limit of $v_\star \to 1$ affects only the velocity with which plasma components enter the angular average over their momentum directions. %
We find $v_\star > 0.97$ throughout our temperature range, so the associated error is negligible. Many treatments apply the on-shell self-energies of Ref.~\cite{Braaten:1993jw} to off-shell photons, for which they can fail in classical and degenerate plasmas~\cite{Scherer:2024uui}. For the ultrarelativistic plasma relevant here ($v_\star \to 1$), the general off-shell expressions of Ref.~\cite{Scherer:2024uui} reduce to the forms we  use. 

The plasma frequency is computed from the content of charged SM particles \cite[Eq.~(4)]{Braaten:1993jw}, 

\begin{equation}
\begin{aligned}
\omega_p^2 ={}& \frac{4\alpha_{\rm EM}}{\pi}
\Biggl[\;\sum_f N_c^f Q_f^2\!
\int_0^\infty\! dp\;\frac{p^2}{E_f}\Bigl(1-\frac{v_f^2}{3}\Bigr)2\,g_{\rm FD}(E_f)
\\
&\quad+\; \frac{3}{2}\,Q_W^2\!
\int_0^\infty\! dp\;\frac{p^2}{E_W}\Bigl(1-\frac{v_W^2}{3}\Bigr)2\,g_{\rm BE}(E_W)
\Biggr],
\end{aligned}
\end{equation}

where $E_i = \sqrt{p^2+m_i^2}$, $v_i = p/E_i$, and $g_{\rm FD}$ ($g_{\rm BE}$) is the FD (BE) occupation at the SM temperature; the factor of two accounts for the antiparticles, taking the chemical potential to be negligible. The fermion contribution reduces to $e^2T^2\sum_f N_c^fQ_f^2/9$ in the ultra-relativistic limit. The factor of $3/2$ multiplying the $W$ integral is the ratio of its three polarization states to the two spin states of each fermion. This treats the $W$ as a charged quasiparticle obeying the same kinetic-theory integral as a fermion, and therefore does not capture the $\gamma WW$ vertex structure that distinguishes a gauge-boson loop from a fermion loop. We take vacuum masses for all SM species; this breaks down at temperatures near the electroweak transition where the fermion and $W$ masses become temperature-dependent. 

In vacuum, production from an isotropic bath leaves the $Z_D$ unpolarized. 
Hence, we compute the total correction as the polarization average $\mathcal{F} = (2\mathcal{F}_T + \mathcal{F}_L)/3$. A more complete treatment would track both polarizations separately (e.g. Ref.~\cite{Caputo:2025avc}); our approximation captures the net effect without resolving the modes individually. 

At the crossing, ${\rm Im}\,\pi$ regulates the divergence. We distinguish the vacuum rest-frame width $\Gamma_{Z_D}^{\rm rest}$ from the momentum-dependent decay rate in the plasma frame,
\begin{equation}
G_{\rm dec}(\omega)
= \frac{m_{Z_D}}{\omega}\,\Gamma_{Z_D}^{\rm rest},
\end{equation}
where $\omega = \sqrt{k^2 + m_{Z_D}^2}$. For the MB collision operator used here (see Sec.~\ref{sec:strat:decay}), $G_{\rm dec}$ is the coefficient of the loss term and already includes time dilation. In our photon-like approximation, we use the classical damping prescription
\begin{equation}
\left|{\rm Im}\,\pi_i\right|
\simeq \frac{\omega\,G_{\rm dec}(\omega)}{\epsilon_\gamma^2}
= \frac{m_{Z_D}\Gamma_{Z_D}^{\rm rest}}{\epsilon_\gamma^2},
\qquad \epsilon_\gamma \equiv c_W\epsilon.
\end{equation}
In principle, the net damping rate is the difference between the absorption and thermal emission rates \cite{Caputo:2025avc}. Here, we approximate it by the absorption rate, consistent with the classical-statistics prescription used for $Z_D$. The resonance is narrower than a typical integration step, so within each step we replace $\mathcal{F}$ with its time average over a sub-grid in temperature.

Two approximations limit this treatment at large $m_{Z_D}$. First, the substitution assumes a photon-like coupling; the $Z$-mediated component is instead controlled by the splitting $m_Z^2 - m_{Z_D}^2$ and is suppressed away from $m_{Z_D}\simeq m_Z$ \cite{Heeba:2019jho}, so screening the full width introduces an additional uncertainty associated with the $Z$ admixture. Second, for $m_{Z_D} \gtrsim 50$~GeV the crossing lies above the EW crossover, where the dark photon mixes with the hypercharge rather than the photon. These two limitations are related for large $m_{Z_D}$: as $m_{Z_D}$ approaches $m_Z$, the photon-like approximation becomes less accurate, while the corresponding plasma-resonance temperature also increases. For these mediator masses, the level crossing lies above our initial temperature $T_0 = 150$~GeV and is therefore outside the range considered here.

In addition to the mixing effects discussed above, the thermal photon mass opens a further production channel: the in-medium photon excitation (the plasmon, $\gamma^*$) with effective mass $m_{\gamma^*} \simeq \omega_p$ can decay as $\gamma^* \to \chi \bar\chi$ once $m_{\gamma^*} > 2m_\chi$. This is potentially relevant in some of our parameter space, primarily for $m_\chi \lesssim 20$~GeV at high temperatures ($T \gtrsim 7 m_\chi$). Ref.~\cite{Dvorkin:2019zdi} considered this effect and found it could contribute significantly to freeze-in production and generate meaningful shifts in the phase space distributions for MeV-scale dark matter. We estimate that this channel contributes at the $\sim 5\%$ level relative to direct freeze-in for $m_\chi \leq 10$~GeV. Including this channel enhances the low-momentum population at early times, but we find the effect on the late-time distributions to be negligible. 

\subsection{Effect on relic abundance \label{app:in-medium:results}}

\begin{figure}
    \centering
    \includegraphics[width=1.0\linewidth]{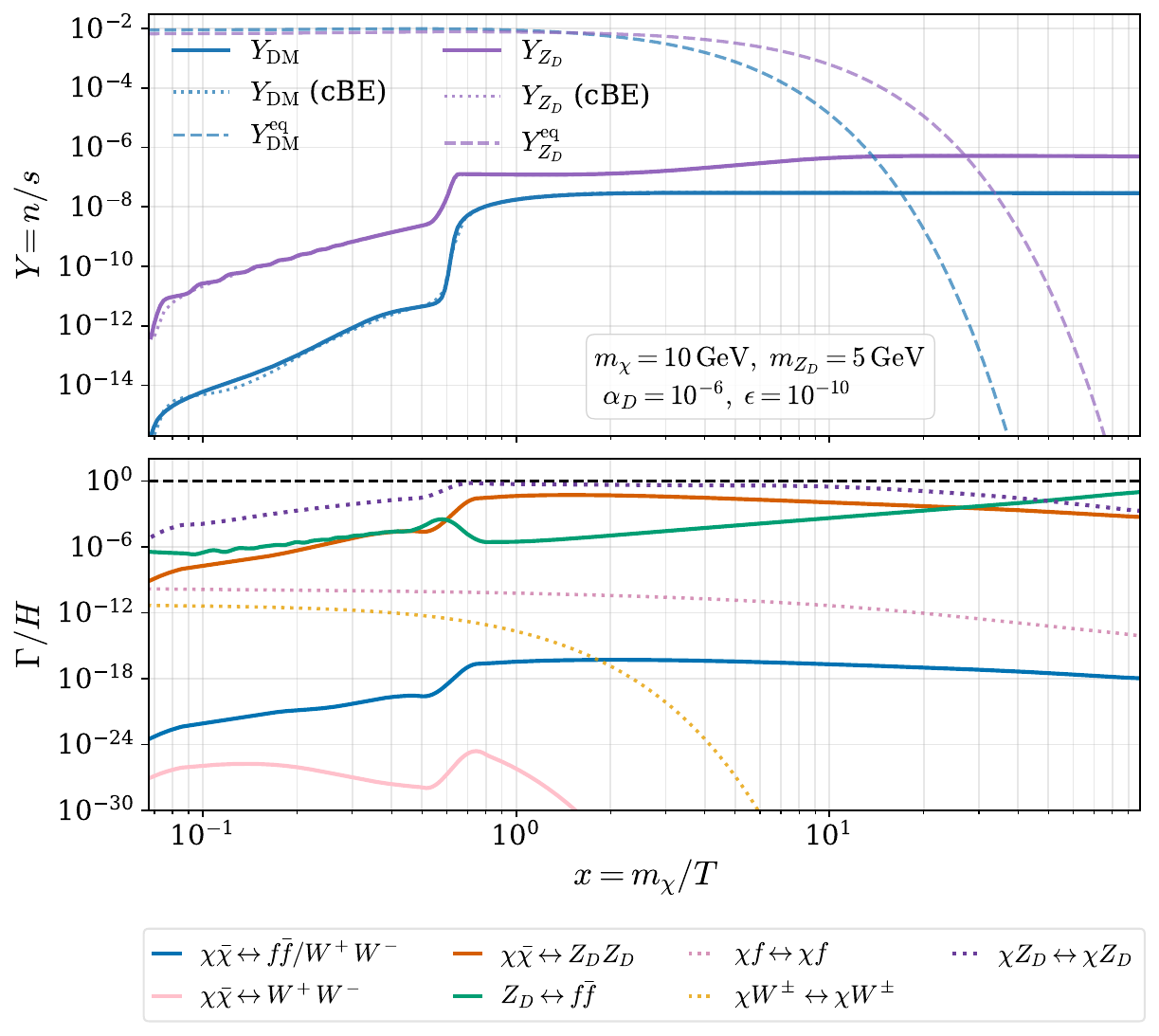}
    \caption{Same as Fig.~\ref{fig:yields_benchmark_fin}, but including in-medium corrections. The sharp increase in both yields results from the resonant enhancement of $Z_D$ production discussed in App.~\ref{app:in-medium_setup}.}
    \label{fig:yield_benchmark_medium_fin}
\end{figure}

\begin{figure}
    \centering
    \includegraphics[width=1\linewidth]{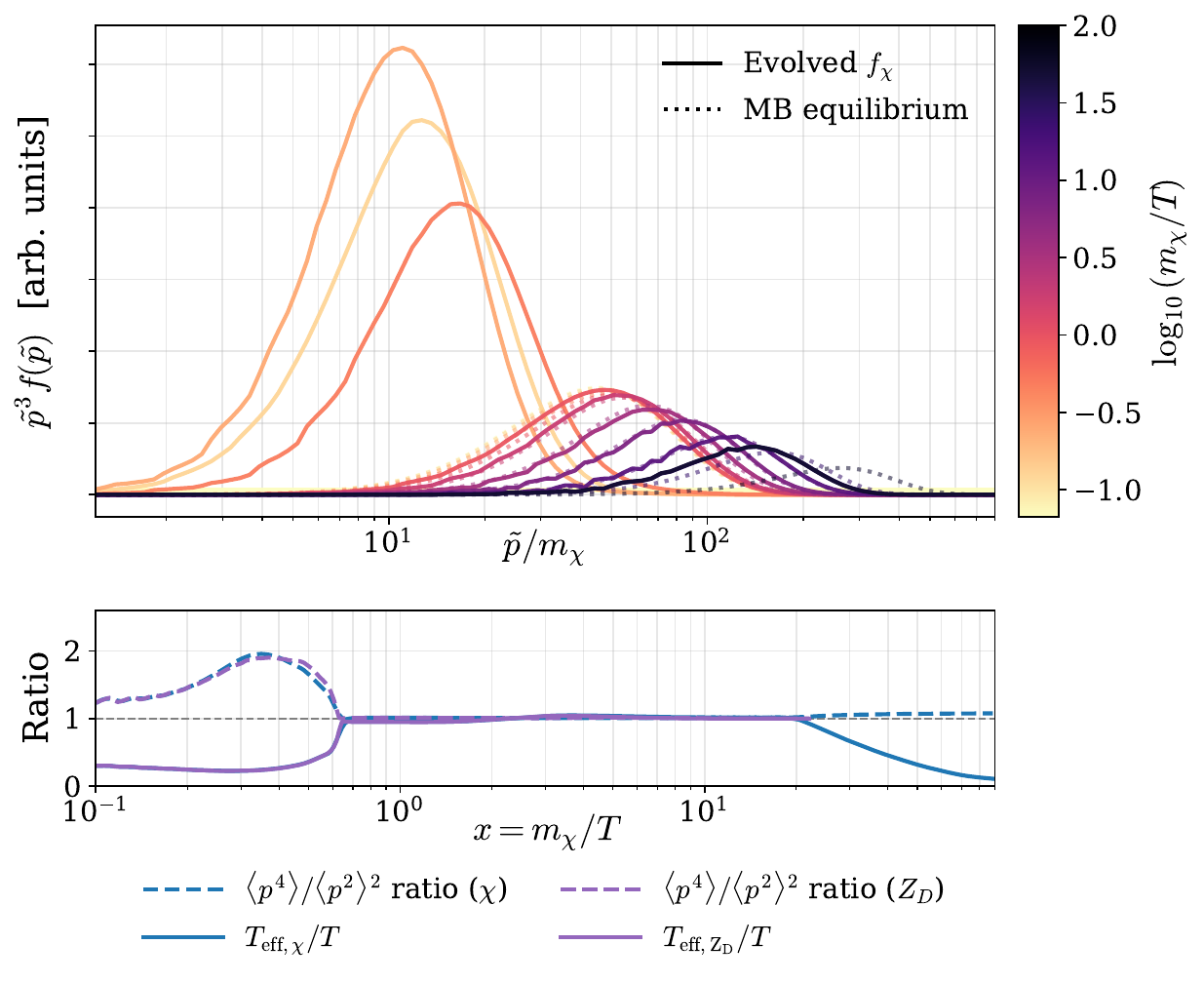}
    \caption{Same as Fig.~\ref{fig:thermality_benchmark_freezeout}, with the in-medium corrections described in App.~\ref{app:in-medium_setup} included.}
    \label{fig:thermality_benchmark_medium_freezeout}
\end{figure}

The primary effect of the in-medium corrections is to suppress the production of dark photons at early times, and resonantly enhance the production at late times. 
The resonance effect generally dominates over the early suppression, accelerating the approach towards equilibrium. This is visible in Fig.~\ref{fig:yield_benchmark_medium_fin}, where the spike in production around $x \sim 0.6$ corresponds to the sudden injection of dark photons from the thermal bath. This injection occurs at a temperature which may not align with the dark sector's internal temperature, leading to distinct non-thermal features in the spectrum at temperatures near the resonance, as shown in Fig.~\ref{fig:thermality_benchmark_medium_freezeout}. 

This accelerated $Z_D$ production primarily affects the sequential freeze-in regime, where enhanced $Z_D$ production can populate dark matter more efficiently via $Z_DZ_D \to \chi\bar\chi$. As shown in Fig.~\ref{fig:contour_shift_inmedium}, this causes the relic abundance contours for varying $m_{Z_D}$ to converge in this regime, as the resonance contribution is roughly independent of $m_{Z_D}$ in our approximation. The resonance increases the $Z_D$ population, allowing the same abundance to be reached for lower $\epsilon$. Each contour therefore shifts down in $\epsilon$, by more for lighter mediators, while retaining the slope of its vacuum counterpart. We show the comparison in Fig.~\ref{fig:contour_shift_inmedium} for $m_\chi = 20$~GeV, since our approach in App.~\ref{app:in-medium_setup} breaks down for larger mediator masses. Notice that the $m_{Z_D} = 2$~GeV contour remains somewhat higher than the others along the sequential branch; the resonance crossing occurs at $T_{\rm res} \simeq 3m_{Z_D} = 6$~GeV, by which point $Z_DZ_D \to \chi\bar\chi$, which requires $\sqrt{s} > 2m_\chi$, is Boltzmann suppressed. Most of the resonantly produced $Z_D$ therefore appear too late to convert into dark matter, and a larger $\epsilon$ is needed to reach the correct abundance. 

We note that the shift toward lower $\epsilon$ may bring our solutions into the relevant range for BBN, which primarily constrains low $\epsilon$ where the dark photon lifetimes are sufficiently long (see e.g. Fig.~\ref{fig:constraints}). 
Hence, models which evade all constraints on the freeze-in regime in vacuum (i.e. for $m_\chi = 30$~GeV at all mediator masses) could be experimentally constrained by BBN due to in-medium effects, in the regime where $\alpha_D$ is relatively large and hence the correct relic density can be obtained with a very small value of $\epsilon$. Combined with indirect detection bounds on the freeze-out branch, this could potentially set an upper bound on the viable range of $\alpha_D$ for such dark sectors (although quantifying this would require a more detailed analysis of both current indirect detection bounds and the plasma effects, especially for the case of heavier $m_{Z_D}$).

\section{Dark-sector self-scattering}\label{app:hs-self-scatterings}

Integrated Boltzmann approaches (nBE and cBE) assume thermal distributions and therefore do not resolve the redistribution of momentum by elastic self-scattering. Although these processes conserve particle number, they can indirectly affect the relic abundance by modifying the distributions that enter number-changing reaction rates. Ref.~\cite{Hryczuk_2022_selfscattering} showed that this effect can be significant in certain DM models, motivating a check of its relevance here.

To leading order, there are three potentially relevant self-scattering processes in our model: dark M$\o$ller ($\chi \chi \leftrightarrow \chi \chi$), dark Bhabha ($\chi \bar{\chi} \leftrightarrow \chi \bar{\chi}$), and dark Compton ($\chi Z_D \leftrightarrow \chi Z_D$). All three processes occur at the same order in $\alpha_D$ as dark-sector annihilation ($|\mathcal{M}|^2\propto\alpha_D^2$) but the actual relevance of these self-scattering processes depends on the overlap of two features: 

\begin{itemize}
    \item \textbf{Efficient self-scattering rates}: Only when the scattering rates are large (i.e. for large $\alpha_D$) can they significantly influence the evolution. 
    \item \textbf{Non-thermality}: If the dark sector distributions are already thermalized by rapid number-changing processes (i.e. for large $\alpha_D$ and/or $\epsilon$), then inclusion of self-scattering terms will have no meaningful effect. 
\end{itemize}

\begin{figure}
    \centering    \includegraphics[width=1.04\linewidth]{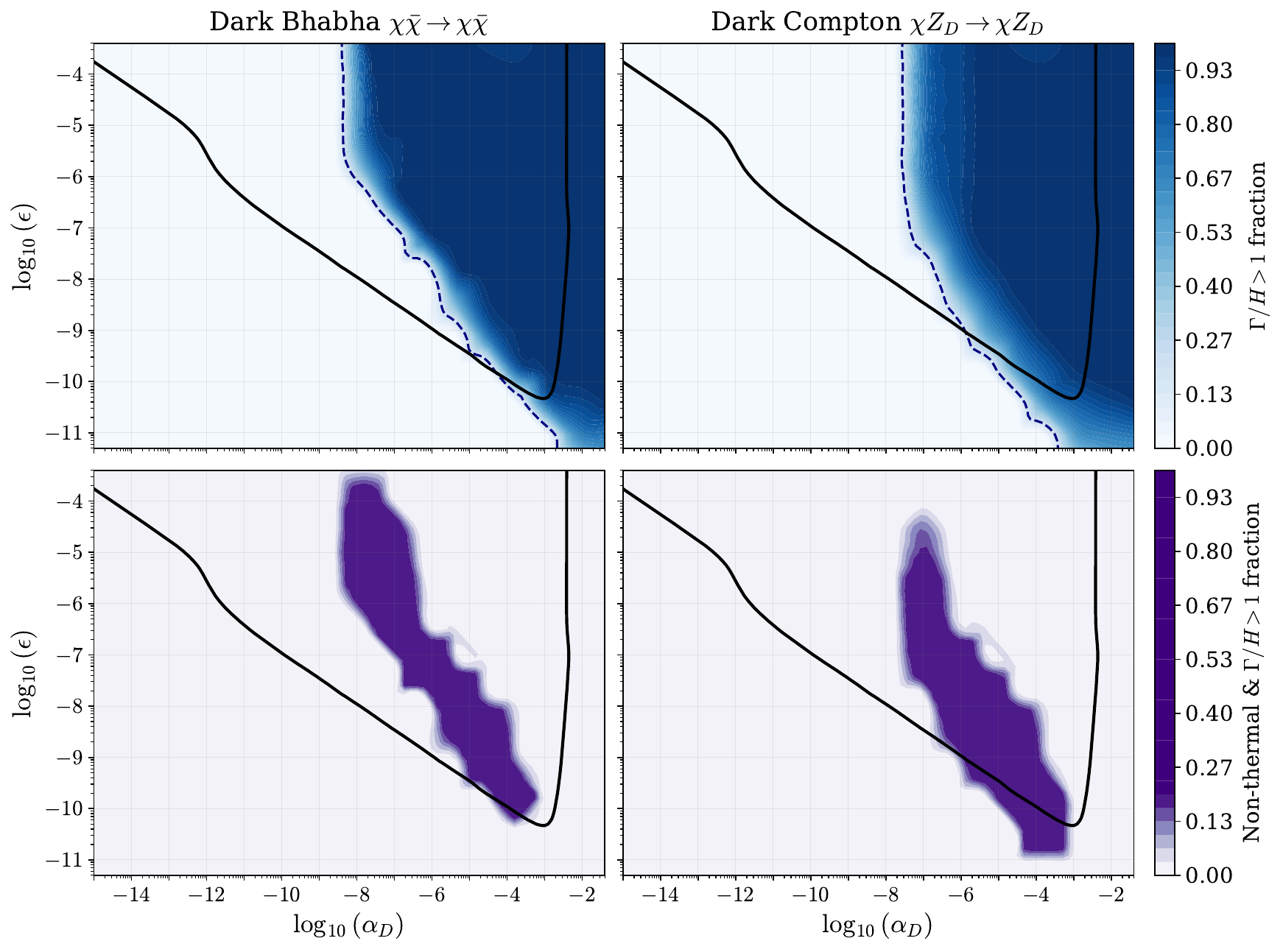}
    \caption{Diagnostic maps in the $(\alpha_D,\epsilon)$ plane, evaluated on histories evolved \textit{without} dark-sector self-scattering. Columns correspond to dark Bhabha scattering ($\chi\bar{\chi}\!\to\!\chi\bar{\chi}$) and dark Compton scattering  ($\chi Z_D\!\to\!\chi Z_D$). %
    The top row shows, for each process, the fraction of temperature snapshots with $\Gamma/H>1$, where $\Gamma$ is the per-$\chi$ interaction rate computed from the phase-space distributions and $H$ is the Hubble rate. %
    The dashed contour in the top row marks $f_{\Gamma/H>1}=0.2$. %
    The bottom row shows the fraction of snapshots that simultaneously satisfy:
    (i) non-thermality of the $\chi$ distribution, quantified by
    $|1-K|>K_{\rm th}$, where $K_{\rm th}=0.20$ and
    $K \equiv \big(\langle p^4\rangle/\langle p^2\rangle^2\big)\big/\big(\langle p^4\rangle_{\rm MB}/\langle p^2\rangle_{\rm MB}^2\big)$ is the kurtosis ratio relative to an MB reference matched to the actual snapshot number density and mean energy; and (ii) $\Gamma/H>1$ for the same process. In all panels, the solid black line is the $\Omega h^2=0.12$ relic density contour.
    }
    \label{fig:hs-self-scattering}
\end{figure}

These criteria will only be simultaneously satisfied for intermediate $\alpha_D$, and their overlap will determine where in parameter space self-scattering is relevant. In Fig.~\ref{fig:hs-self-scattering}, we present the regions of parameter space over which both criteria are satisfied for two scattering processes: dark Bhabha and dark Compton. 
We show illustrative results for our most hierarchical benchmark  ($m_\chi = 100$ GeV, $m_{Z_D} = 10 $ GeV) because light-mediator exchange enhances dark M{\o}ller and Bhabha scattering, making it a useful test of the omission of these processes. %

We find that the region of overlap for dark Compton scattering significantly intersects the obtained relic contour, whereas there is negligible overlap for dark Bhabha. We do not show dark M$\o$ller scattering explicitly in the figure, but numerical tests yield the same conclusion as for dark Bhabha scattering. These results motivate our inclusion of dark Compton scattering in the calculations presented elsewhere in this work, while suggesting a negligible role for dark Bhabha and M{\o}ller. In principle, the other self-scattering terms could be implemented by modifying the collision term developed for dark Compton (see Sec.~\ref{sec:strat:darkcompton}).  

We provide the dark Compton matrix element in App.~\ref{app:darkcompton}. For the diagnostic estimates of dark Bhabha and M{\o}ller scattering, we use the cross sections given in Appendix B of Ref.~\cite{Fernandez:2021iti}. These two expressions hold only for $m_{Z_D} \ll m_\chi$ -- satisfied by the benchmark in Fig.~\ref{fig:hs-self-scattering}, though not across our full mass range -- and so provide a reasonable estimate of the possible error from neglecting these processes, rather than a precise result.

\section{Coupled Boltzmann equations \label{app:cBE}}

The cBE treatment evolves the number densities $n_\chi$ and $n_{Z_D}$ together with a common dark-sector temperature $T_D$, obtained by taking the number and energy moments of the phase-space equations. All species are assumed to follow Maxwell--Boltzmann distributions, such that \cite{Kolb:1990vq}
\begin{equation}
    n_i^{\rm eq}(T) = \frac{g_i m_i^2 T}{2\pi^2}\,K_2(m_i/T),
\end{equation}

where $K_n$ denotes the modified Bessel function of the second kind of order $n$.

\subsection{Conventions}
Throughout, $n_\chi$ denotes the number density of $\chi$ alone, with $n_{\bar{\chi}} = n_\chi$ assumed by symmetry; the total DM number density is $2n_\chi$. For $\chi \bar\chi$ annihilation, we use the standard Gondolo--Gelmini
average ~\cite{Gondolo:1990dk} 
\begin{equation}
    \langle\sigma v\rangle(T) = \frac{1}{8m_\chi^4 T K_2^2(x)}
    \int_{4m_\chi^2}^{\infty}\!\! ds\;\sigma(s)\,(s-4m_\chi^2)\sqrt{s}\,
    K_1(\sqrt{s}/T),
\end{equation}
where $x \equiv m_\chi/T$. 

\subsection{Number densities}
For compactness, we introduce the detailed-balance factor
\begin{equation}
    \mathcal{B} \equiv
    \left(\frac{n_\chi^{\rm eq}(T_D)}{n_{Z_D}^{\rm eq}(T_D)}\right)^{2} n_{Z_D}^2.
\end{equation}
Adapting Eqs.~(14)--(15) of Ref.~\cite{Fitzpatrick_2022} to the processes retained here, the number-density equations are

\begin{align}
    \frac{dn_\chi}{dt} + 3Hn_\chi
    &= -\langle\sigma v\rangle_{\chi\bar\chi \to Z_D Z_D}(T_D)\left[n_\chi^2 - \mathcal{B}\right] \nonumber\\
    &\quad -\langle\sigma v\rangle_{\chi\bar\chi \to \rm{SM}}(T_D)\,n_\chi^2 \nonumber\\
    &\quad + \langle\sigma v\rangle_{\chi\bar\chi \to\rm{SM}}(T)\big(n_\chi^{\rm eq}(T)\big)^2, \\[4pt]
    \frac{dn_{Z_D}}{dt} + 3Hn_{Z_D}
    &= +2\,\langle\sigma v\rangle_{\chi\bar\chi \to Z_D Z_D}(T_D)\left[n_\chi^2 - \mathcal{B}\right] \nonumber\\
    &\quad -\Gamma_{Z_D}\left[n_{Z_D}\,\mathcal{L}(T_D)
            - n_{Z_D}^{\rm eq}(T)\,\mathcal{L}(T)\right],
\end{align}

where $\mathcal{L}(T) \equiv \langle m_{Z_D}/E\rangle = K_1(m_{Z_D}/T)/K_2(m_{Z_D}/T)$ is the thermally-averaged time-dilation factor for the decay. `SM' denotes the SM states $f\bar f$ and $W^+W^-$. The factors multiplying the annihilation terms reflect our convention that $n_\chi$ counts $\chi$ alone, unlike
Refs.~\cite{Fitzpatrick_2022,Cline_2017}, which include both $\chi$ and $\bar\chi$.

\subsection{Dark sector temperature}

Assuming that each dark-sector species $i$ follows a Maxwell--Boltzmann distribution at temperature $T_D$, its energy density and pressure take the form
\begin{equation}
    \rho_i = n_i\left[m_i R(z_i) + 3 T_D \right], \qquad
    P_i = n_i T_D, \qquad 
    R(z) \equiv \frac{K_1(z)}{K_2(z)},
\end{equation}
with $z_i \equiv m_i / T_D$. These are the standard Maxwell--Boltzmann results, written here in the form of Eq.~(2.15) of Ref.~\cite{alenezi2026discoveryprospectsminimaldark}. %

The total dark-sector energy density and pressure are then given by: 
\begin{equation}
   \rho_D = \sum_i \rho_i = 2 \rho_\chi + \rho_{Z_D} \qquad P_D = \sum_i P_i = 2P_\chi + P_{Z_D}
\end{equation}
where the index $i$ runs over the dark-sector species  $\{\chi, \bar\chi, Z_D\}$, with $\rho_{\bar\chi} = \rho_\chi$ and $n_\chi = n_{\bar\chi}$ by symmetry. 

Since $\rho_D$ depends on time both explicitly through the number densities and implicitly through $T_D$, the chain rule gives: 

\begin{equation}
    \dot\rho_D = \sum_i \left[
      \frac{\partial \rho_i}{\partial n_i}\,\dot n_i
      + \frac{\partial \rho_i}{\partial T_D}\, \dot T_D \right]
      = \sum_i \bar\varepsilon_i\,\dot n_i + \mathcal{C}_D\,\dot T_D
\label{eq:rho-dot-sum}
\end{equation}

where 
\begin{equation}
\bar\varepsilon_i \equiv  \frac{\partial \rho_i}{\partial n_i}  = m_i R(z_i) + 3T_D = \frac{\rho_i}{n_i}
\end{equation}
is the mean energy per particle, and 
\begin{equation}
    \mathcal{C}_D \equiv \sum_i \frac{\partial \rho_i}{\partial T_D}
    = \sum_i n_i\left[3 - z_i^2\,R'(z_i)\right]
\label{eq:Ch_heat_capacity}
\end{equation}
is the heat capacity of the dark sector at fixed composition. The second equality follows from differentiating $\rho_i = n_i\left[m_i R(z_i) + 3T_D\right]$ at fixed $n_i$: 
\begin{equation}
    \frac{\partial \rho_i}{\partial T_D}= 
    n_i \left[3 + m_i R'(z_i)\frac{\partial z_i}{\partial T_D} \right] 
    = n_i \left[3 - z_i^2 R'(z_i) \right]
\end{equation}

Energy conservation takes the form of the FRW continuity equation with a source term \cite{Kolb:1990vq}: 

\begin{equation}
    \dot \rho_D = -3H\left(\rho_D + P_D\right) + Q_h
    \label{eq:rho-dot-E-conservation}
\end{equation}
where the first term is the adiabatic cooling from expansion and $Q_h$ is the net energy exchanged with the SM bath. Hence, $T_D$ evolves according to 

\begin{equation}
    \begin{aligned}
    \frac{dT_D}{dt} &=
    \frac{Q_h - \sum_i \bar\varepsilon_i \dot n_i - 3H(\rho_D + P_D)}{\mathcal{C}_D} \\ 
    & = \frac{Q_h - 2 \bar\varepsilon_\chi \dot n_\chi - \bar\varepsilon_{Z_D}  \dot n_{Z_D} - 3H(\rho_D + P_D)}{\mathcal{C}_D} 
    \end{aligned}
\end{equation}

The three terms in the numerator describe energy exchange with the SM bath, the contribution from changes in particle number densities, and the dilution and work associated with cosmic expansion.  The source term $Q_h$ collects the contributions from the number-changing and elastic processes,

\begin{align}
    Q_{\rm ann} &=
        -\langle\sigma v E\rangle_{\chi\bar\chi\to\mathrm{SM}}(T_D)
        \,n_\chi^2
        \notag\\
    &\quad+
        \langle\sigma v E\rangle_{\chi\bar\chi\to\mathrm{SM}}(T)
        \,\big[n_\chi^{\rm eq}(T)\big]^2, \\
    Q_{\rm dec} &= -m_{Z_D}\,\Gamma_{Z_D}
        \left[n_{Z_D}-n_{Z_D}^{\rm eq}(T)\right], \\
    Q_{\rm el} &= 3\gamma(T)(T-T_D)\,n_\chi,
\end{align}

with $Q_h = Q_{\rm ann}\ + Q_{\rm dec}\  + Q_{\rm el}$. 
Here, $\langle\sigma v E\rangle_{\chi\bar\chi \to \mathrm{SM}}$ is the energy-weighted thermal average, where $E = E_\chi + E_{\bar\chi}$ is the total energy of the incoming pair. %
Note that $Q_{\rm dec}$ carries no time-dilation factor: the energy removed per decay is $E_{Z_D}$, which cancels the $m_{Z_D}/E_{Z_D}$ suppression of the lab-frame rate. 

Within the Fokker--Planck approximation, $Q_{\rm el}$ follows by taking the energy moment of the collision operator evaluated on a Maxwell--Boltzmann distribution at temperature $T_D$. Integrating the Fokker--Planck collision operator of Eq.~\eqref{eq:fp_operator} by parts gives the $\chi$ contribution as $\tfrac{\gamma}{2}(T-T_D)n_\chi\langle p^2/E\rangle/T_D$. Using $\langle p^2/E\rangle=3T_D$ and including the equal contribution from $\bar\chi$ yields $Q_{\rm el}=3\gamma(T)(T-T_D)n_\chi$.

We take $\gamma(T)=\gamma_{W}(T)+2\sum_f\gamma_f(T)$, where $\gamma_{W}$ includes both charge states and the factor of two in the fermion sum accounts for the antifermions. Thus, the cBE approach treats all retained SM scattering partners within the Fokker--Planck approximation. By contrast, the fBE treatment uses the full collision operator for heavy scattering partners, as described in Sec.~\ref{sec:strat:elastic}. To enable a consistent comparison, when we compare the fBE and cBE treatments directly (e.g. in the top panel of Fig.~\ref{fig:production_regime}), we instead use the Fokker--Planck operator for all retained SM scattering partners in both methods.

\section{Sensitivity to initial temperature \label{app:initial_temp_sensitivity}}

\begin{figure}
    \centering
    \includegraphics[width=1.02\linewidth]{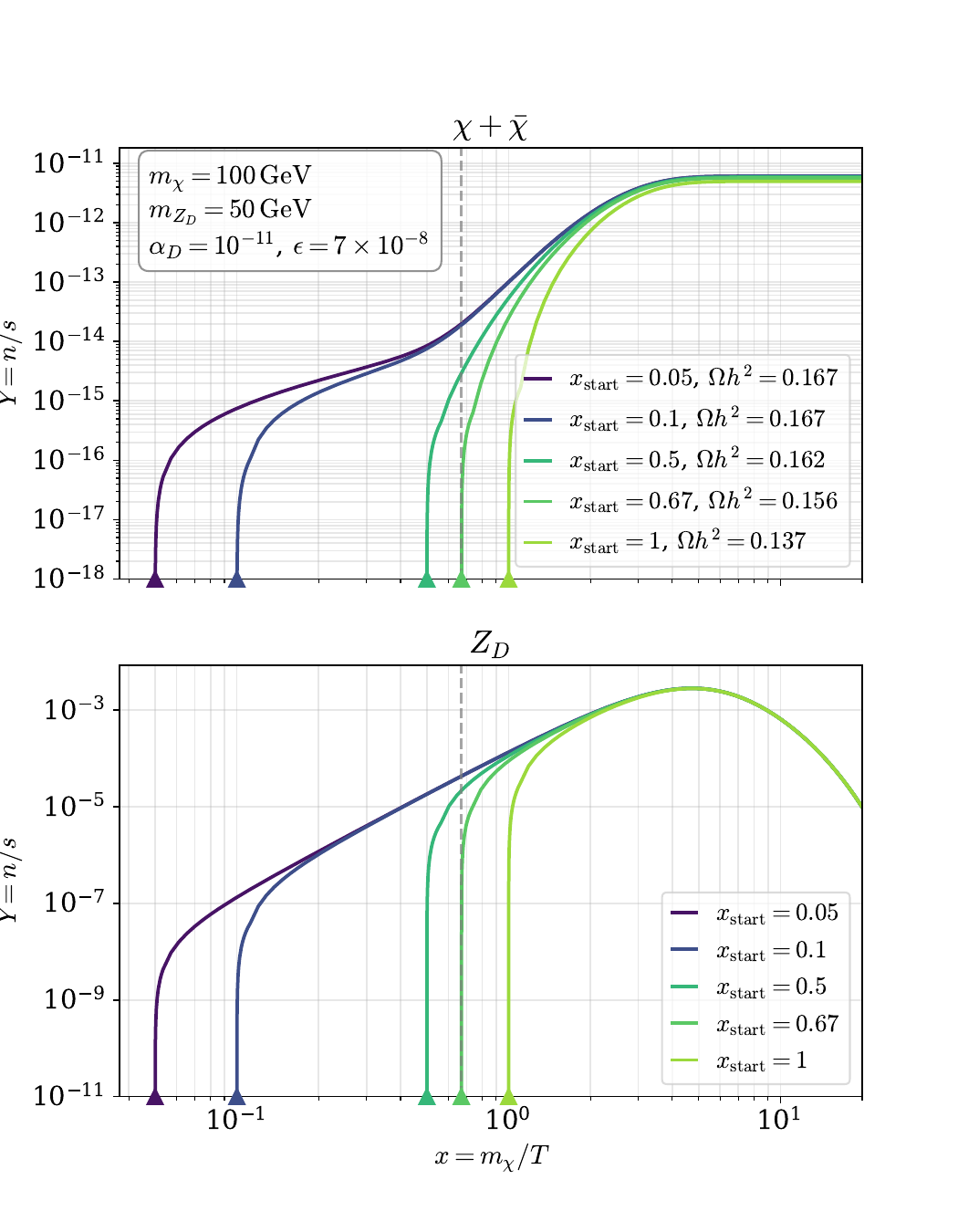}
    \caption{Dependence of the evolution on the initial temperature, for a benchmark at $m_\chi = 100$~GeV, $m_{Z_D} = 50$~GeV, $\alpha_D = 10^{-11}$, $\epsilon = 7 \times10^{-8}$, and no in-medium corrections. Each curve begins at a different $x_{\rm start} = m_\chi/T_0$, marked by the triangles on the lower axis. The dashed line indicates $x = 0.67$, corresponding to the starting temperature $T_0 = 150$~GeV used throughout this work. \textbf{Top:} The total DM yield, with the resulting abundance $\Omega h^2$ given in the legend. \textbf{Bottom:}  The dark photon yield, which peaks near $x \simeq 5$ before the $Z_D$ population decays to SM fermions.
    }
    \label{fig:vary_start_times}
\end{figure}

Throughout this work, we begin all evolutions at $T_0 = 150$~GeV, just below the electroweak crossover $T_{\rm EW} \simeq 160$~GeV, so that the broken phase treatment of Sec.~\ref{sec:model} applies throughout the evolution. In Fig.~\ref{fig:vary_start_times}, we test the effect of starting at higher temperatures for the heaviest dark matter mass in our range ($m_\chi = 100$~GeV). For lighter dark matter, the fiducial start lies at smaller $x_{\rm start}$, so the sensitivity to the choice of initial conditions is weaker. We choose couplings ($\alpha_D$, $\epsilon$) = ($10^{-11}$, $7 \times 10^{-8}$), for which the dark matter yield grows monotonically until production becomes negligible. Freeze-out solutions relax to an attractor that erases the initial conditions, whereas a freeze-in yield simply accumulates, so any production occurring before the start of the integration is never recovered; hence, this is the case in which the choice of initial conditions matters most.  

Evolutions beginning at $x_{\rm start} \le 0.1$ agree within $0.1\%$: the yield is converged with respect to the initial temperature. The fiducial start at $x_{\rm start} = 0.67$ recovers $93\%$ of that converged value. The saturation of the yield as the initial temperature is increased is consistent with infrared-dominated production. Repeating the same test for a point in the freeze-out regime with ($\alpha_D$, $\epsilon$) = ($4\times 10^{-3}$, $10^{-6}$) produces no dependence on the initial temperature at the level of our integration tolerance.

Since we do not model the symmetric phase, starting earlier is not unambiguously more accurate: above $T_{\rm EW}$ the dark photon mixes with hypercharge rather than the photon, and the SM fermions are massless. We therefore do not treat the $x_{\rm start} \le 0.1$ runs as the correct result, but as evidence that the final yield is relatively insensitive to the treatment of that epoch.

We think that this insensitivity is broadly expected on general theoretical grounds. In the high-temperature regime where all SM particles are massless (in vacuum), and where the SM temperature and plasma mass are also much larger than $m_\chi$ and $m_{Z_D}$, we would generically expect all interaction rates $\Gamma$ involving the SM particles to be controlled by the temperature $T$ as the only relevant energy scale (with factors of $\epsilon$ and $\alpha_D$). But since $H\propto T^2$ during radiation domination, this means that $\Gamma/H \propto T^{-1}$ and is suppressed at high temperatures. While we expect the details of the physics to change across the electroweak crossover, most SM degrees of freedom are still light relative to the temperature at $T=150$~GeV, and so we expect this approximate scaling to continue into the region around $x\sim 1$, leading to infrared-dominated production. Our numerical results support this argument, but a quantitative assessment of the full impact of production prior to the electroweak crossover would require careful modeling of the SM bath and in-medium effects during this epoch. Pushing to temperatures $T \gg m_\chi,m_{Z_D}$ may also break the assumption that any dark Higgs can be neglected as a dynamical field, rendering our results more model-dependent.

\bibliography{apssamp}

\end{document}